\documentclass[aps,prl,twocolumn,superscriptaddress,floatfix,nofootinbib,nobibnotes,longbibliography]{revtex4-2}
\usepackage{amsmath,amssymb,bm}
\usepackage{graphicx}
\usepackage{xcolor}
\usepackage[normalem]{ulem}
\usepackage{tikz}
\usetikzlibrary{arrows.meta,decorations.markings,decorations.pathreplacing}
\usepackage[colorlinks,linkcolor=blue!50!black,citecolor=blue!50!black,urlcolor=blue!50!black]{hyperref}

\newcommand{\bk}{\bm{k}}
\newcommand{\bq}{\bm{q}}
\newcommand{\kap}{\bm{\kappa}}
\newcommand{\kF}{k_F}
\newcommand{\Tc}{T_c}

\newcommand{\WSe}{WSe$_2$}
\newcommand{\ph}{\mathrm{ph}}
\newcommand{\pp}{\mathrm{pp}}

\begin{document}

\title{Fermi-pocket geometry and spin-fluctuation superconductivity in twisted bilayer WSe$_2$}

\author{Ziwei Wang}
\thanks{These authors contributed equally to this work.}
\author{Jing-Yu Zhao}
\thanks{These authors contributed equally to this work.}
\author{Yang-Zhi Chou}
\author{Sankar Das Sarma}
\affiliation{Condensed Matter Theory Center and Joint Quantum Institute, Department of Physics, University of Maryland, College Park, Maryland 20742, USA}

\date{\today}

\begin{abstract}
Motivated by the second superconducting dome recently observed in twisted bilayer \WSe\ near quarter filling, far from both the Mott insulator and the van Hove singularity, we investigate the origin of this superconductivity.
We consider a minimal model with two circular hole pockets per valley and a short-range repulsion between holes.
We find that spin fluctuations generated by this repulsion give rise to a dome of valley-singlet $d$-wave superconductivity close to the observed filling.
Remarkably, the dome emerges even though the density of states does not change with filling.
Instead, its position is set by the size of the pockets relative to the Brillouin zone.
A displacement field suppresses the superconductivity, in agreement with experiment.
In the absence of strain, the superconducting state is chiral and topological, with four chiral Dirac edge modes.
We further find that the same mechanism operates in the continuum model of the moir\'e band, alongside the pairing driven by the large density of states at the van Hove singularity.
When the latter is suppressed, we recover a dome at nearly the same filling.
Taken together, our results provide an explanation for the second superconducting dome of twisted bilayer \WSe.
\end{abstract}

\maketitle

\emph{Introduction.}---The emergence of superconductivity in two-dimensional van der Waals materials is among the most exciting recent discoveries in condensed matter physics~\cite{balents2020,pantaleon2023,li2026}.
Among these materials, twisted bilayer \WSe\ (t\WSe) is a tunable realization of a correlated band with spin--valley locking~\cite{wu2018,wu2019,wang2020,pan2020,devakul2021}.
In t\WSe\ superconductivity was first found near one hole per moir\'e cell, $\nu=1$: next to a correlated insulator at a twist angle $\theta\approx3.65^\circ$~\cite{xia2025} and near the van Hove singularity (vHS) at $5^\circ$~\cite{guo2025}; see also Refs.~\cite{xia2026mott,guo2026}.
Its proximity to magnetic order and to the vHS of the topmost moir\'e band has shaped the theory, most of which relies on the large density of states at the vHS or on the fluctuations of a nearby order~\cite{hsu2021,zegrodnik2023,klebl2023,wu2023pdw,schrade2024,akbar2024,guerci2024,kim2025,chubukov2025,zhu2025,xie2025,christos2025,fischer2025,qin2025,tuo2025,braz2026,braun2026}.

\begin{figure*}
\includegraphics[width=\textwidth]{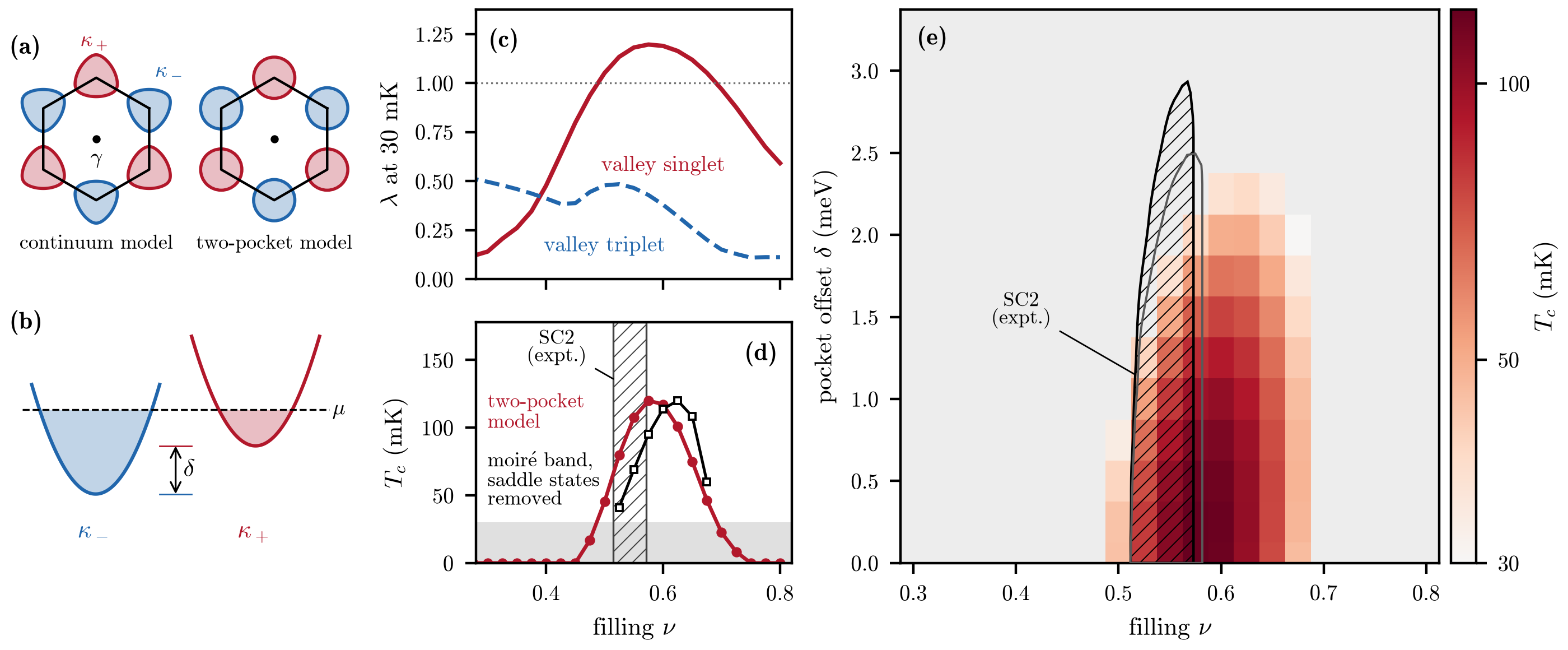}
\caption{Two-pocket model.
(a) Brillouin zone of valley $K$ with the hole pockets at the corners $\kap_+$ and $\kap_-$, at $\nu=0.55$ and zero displacement field: Fermi surface of the continuum model of $3.5^\circ$ t\WSe\ (left) and the circular pockets of the same area of the two-pocket model (right).
(b) In the model an energy offset $\delta$ between the pockets stands for the displacement field.
(c) Leading eigenvalue of the gap equation for even (valley-singlet) and odd (valley-triplet) gaps at $\delta=0$, $T=30$\,mK and $U=U^\ast\approx6.66$\,meV.
(d) Transition temperature at $\delta=0$; $U^\ast$ is chosen such that its maximum is 120\,mK (points at zero: no transition above 5\,mK).
Black squares: the same for the continuum-model band with the states near the saddle points excluded ($U=6.29$\,meV; computed down to 30\,mK; see text).
The shaded strip is the base temperature of the experiment, 30\,mK.
Hatched: fillings at which SC2 is observed at zero displacement field in the $3.5^\circ$ device of Ref.~\cite{xia2026esm}.
(e) $\Tc$ against filling and pocket offset on a logarithmic color scale (light gray: no superconductivity above 30\,mK), over the offsets at which SC2 is observed; the End Matter shows the map at larger offsets.
Hatched: region of SC2 in the $3.5^\circ$ device~\cite{xia2026esm} (gray outline: $3.65^\circ$ device), with the displacement field mapped to $\delta$ by identifying the offset $\delta=\nu/2N_0$, at which the minority pocket is empty, with the measured boundary of the layer-polarized region.
}
\label{fig:result}
\end{figure*}

A recent experiment~\cite{xia2026esm} found a second superconducting dome, SC2, near $\nu\approx0.55$ and zero displacement field for $\theta\approx3.5^\circ$--$3.7^\circ$, with an optimal transition temperature $\Tc\approx120$\,mK.
SC2 is far from the Mott insulator and from the vHS at $\nu\approx0.78$.
Instead, SC2 lies close to quarter filling, $\nu=1/2$, where a ferromagnetic insulator is observed at a slightly smaller twist angle of $3.4^\circ$.
The position of SC2 is a puzzle.
While the enhanced density of states near a vHS provides a natural starting point for weak-coupling theories of superconductivity~\cite{kohn1965,raghu2010}, no superconductivity is observed there~\cite{xia2026esm}, and there is no comparably obvious reason for pairing to be favored near quarter filling.
What, then, determines the filling at which SC2 appears, if not the density of states?

In this Letter, we propose that SC2 arises from spin--valley fluctuations enabled by the two-pocket Fermi surface geometry of t\WSe, and show that its optimal filling is determined by this geometry rather than the density of states.
Pairing by these fluctuations~\cite{berk1966,scalapino1986}, between holes of opposite valley (and hence opposite spin), produces a superconducting dome at the observed filling, away from the vHS.
At second order in the repulsion this is the Kohn--Luttinger mechanism~\cite{kohn1965,raghu2010}; here the particle-hole diagrams are summed to all orders, which extends it to strong spin fluctuations.
The two-pocket geometry is crucial: within this approximation a single circular pocket gives no pairing, because its susceptibility is the same for all scattering on the Fermi surface~\cite{chubukov1993,maiti2013}.
With two pockets per valley, as in t\WSe, the particle-hole excitations within and between the pockets overlap in momentum space at the filling of SC2, and the repulsion enhanced there favors a gap that changes sign.

To elucidate this geometric mechanism, we first study a minimal model: two circular pockets per valley with a constant density of states and a repulsive contact interaction.
This model already yields a valley-singlet superconducting dome at the filling of SC2, which a displacement field suppresses as observed.
A simple geometric argument relates the filling of the dome to the size of the pockets relative to the Brillouin zone.
We then show that the same geometric mechanism remains operative in the moir\'e band: the dome persists there and is distinct from the pairing driven by the large density of states at the vHS. 

\emph{Model.}---In the continuum model of t\WSe~\cite{wu2019,devakul2021} the first holes of valley $K$ enter the topmost valence band at the two corners $\kap_+$ and $\kap_-$ of the moir\'e Brillouin zone, which are degenerate at zero displacement field.
The Fermi surface of a valley is then a pair of trigonally warped pockets, one around each corner [Fig.~\ref{fig:result}(a), left].
They grow with filling and merge at saddle points at the midpoints $m$ of the zone edges, which is the vHS ($\nu=0.74$ at $\theta=3.5^\circ$); SC2 lies below the vHS filling, where the pockets are separate.
The states at the two corners reside predominantly in opposite layers, so that a displacement field shifts the two pockets against each other in energy [Fig.~\ref{fig:result}(b)] until one of them is empty and the holes are layer polarized.

We keep these features in their simplest form: two circular pockets with a parabolic dispersion and a pocket mass $m^\ast$ [Fig.~\ref{fig:result}(a), right; $\gamma$ denotes the zone center], and the simplest repulsion, an energy $U$ for two holes in the same moir\'e cell.
With spin locked to valley this is a Hubbard model with the valley $\tau=K,K'$ as spin~\cite{wu2018,pan2020},
\begin{equation}
\begin{aligned}
H&=\sum_{\tau,\bk}\varepsilon_\tau(\bk)\,c^\dagger_{\tau\bk}c_{\tau\bk}+U\sum_{\bm R}n_{\bm RK}n_{\bm RK'},\\
\varepsilon_K(\bk)&=\frac{\hbar^2|\bk-\kap_s|^2}{2m^\ast}+s\,\frac{\delta}{2},\qquad s=\pm.
\end{aligned}
\label{eq:band}
\end{equation}
Here $c^\dagger_{\tau\bk}$ creates a hole of valley $\tau$ at momentum $\bk$, and $n_{\bm R\tau}$ is the number of holes of valley $\tau$ in the moir\'e cell $\bm R$.
All Bloch-state form factors are set to one, so that the interaction is the constant $U$ in momentum space.
The second line holds for $\bk$ near $\kap_s$, continued periodically; where the parabolas of different corners intersect, the lower one applies.
The second valley follows from time reversal, $\varepsilon_{K'}(\bk)=\varepsilon_K(-\bk)$, and the offset $\delta$ stands for the displacement field [Fig.~\ref{fig:result}(b)].
We use $m^\ast=0.70$ electron masses, which reproduces the density of states of the continuum model of $3.5^\circ$ t\WSe\ at $\nu\approx0.35$--$0.4$.

With $\nu$ holes per moir\'e cell and $\delta=0$ the pockets have the radius $\kF$, and each contributes the density of states $N_0$ per cell.
The density of states is constant until the pockets touch at $\nu\gtrsim1.2$.
At $\delta=\nu/2N_0$ the minority pocket is empty, which we identify with the boundary of the layer-polarized region of the experiment.
Because the interaction does not depend on momentum, all momentum dependence of the pairing interaction derived below comes from the Fermi surface.

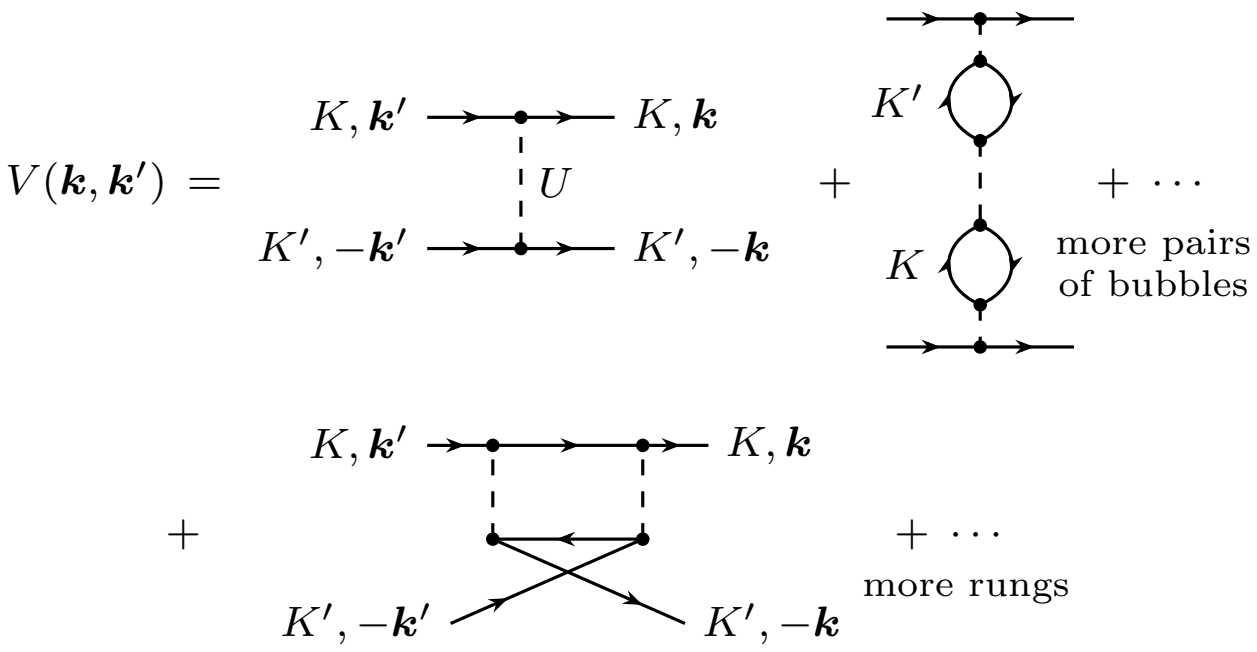
\begin{figure}
\centering
\begin{tikzpicture}[scale=0.62,font=\footnotesize,
  f/.style={semithick,postaction={decorate},decoration={markings,mark=at position 0.58 with {\arrow{Stealth[length=3.6pt]}}}},
  fa/.style={semithick,postaction={decorate},decoration={markings,mark=at position #1 with {\arrow{Stealth[length=3.6pt]}}}},
  u/.style={semithick,dashed},
  vtx/.style={circle,fill=black,inner sep=0.9pt}]
\node[anchor=east] at (-2.0,0) {$V(\bk,\bk')\,=$};
\begin{scope}
\draw[f] (0,0.7) -- (1,0.7); \draw[f] (1,0.7) -- (2,0.7);
\draw[f] (0,-0.7) -- (1,-0.7); \draw[f] (1,-0.7) -- (2,-0.7);
\draw[u] (1,-0.7) -- (1,0.7);
\node[vtx] at (1,0.7) {}; \node[vtx] at (1,-0.7) {};
\node[left] at (0,0.7) {$K,\bk'$}; \node[right] at (2,0.7) {$K,\bk$};
\node[left] at (0,-0.7) {$K',-\bk'$}; \node[right] at (2,-0.7) {$K',-\bk$};
\node[right] at (1,0) {$U$};
\end{scope}
\node at (4.35,0) {$+$};
\begin{scope}[shift={(4.9,0)}]
\draw[f] (0,1.75) -- (1,1.75); \draw[f] (1,1.75) -- (2,1.75);
\draw[f] (0,-1.75) -- (1,-1.75); \draw[f] (1,-1.75) -- (2,-1.75);
\draw[u] (1,1.75) -- (1,1.3);
\draw[f] (1,1.3) .. controls (1.45,1.1) and (1.45,0.65) .. (1,0.45);
\draw[f] (1,0.45) .. controls (0.55,0.65) and (0.55,1.1) .. (1,1.3);
\draw[u] (1,0.45) -- (1,-0.45);
\draw[f] (1,-0.45) .. controls (1.45,-0.65) and (1.45,-1.1) .. (1,-1.3);
\draw[f] (1,-1.3) .. controls (0.55,-1.1) and (0.55,-0.65) .. (1,-0.45);
\draw[u] (1,-1.3) -- (1,-1.75);
\foreach \y in {1.75,1.3,0.45,-0.45,-1.3,-1.75} \node[vtx] at (1,\y) {};
\node[left] at (0.6,0.875) {$K'$}; \node[left] at (0.6,-0.875) {$K$};
\end{scope}
\node at (7.75,0) {$+\;\cdots$};
\node[align=center,font=\scriptsize,anchor=north] at (7.75,-0.3) {more pairs\\of bubbles};
\begin{scope}[shift={(0,-3.8)}]
\node at (-2.6,0.05) {$+$};
\draw[f] (0,1.0) -- (0.7,1.0); \draw[f] (0.7,1.0) -- (2.3,1.0); \draw[f] (2.3,1.0) -- (3,1.0);
\draw[f] (2.3,0) -- (0.7,0);
\draw[fa=0.3] (0.25,-0.9) -- (2.3,0); \draw[fa=0.78] (0.7,0) -- (2.75,-0.9);
\foreach \x in {0.7,2.3} {\draw[u] (\x,0) -- (\x,1.0); \node[vtx] at (\x,1.0) {}; \node[vtx] at (\x,0) {};}
\node[left] at (0,1.0) {$K,\bk'$}; \node[right] at (3,1.0) {$K,\bk$};
\node[left] at (0.25,-0.9) {$K',-\bk'$}; \node[right] at (2.75,-0.9) {$K',-\bk$};
\node at (5.6,0.05) {$+\;\cdots$};
\node[align=center,font=\scriptsize,anchor=north] at (5.75,-0.25) {more rungs};
\end{scope}
\end{tikzpicture}
\caption{Diagrams of the pairing vertex of Eq.~\eqref{eq:vertex}.
Solid lines: holes; dashed lines: the interaction $U$.
Each diagram stands for its contribution to $V$, including the signs from the Feynman rules.
First row: the bare interaction and the chains with an even number of bubbles, which give the first term.
Second row: the particle-hole ladders, drawn as in Ref.~\cite{berk1966} with the external lines kept in place, so that the line of valley $K'$ crosses itself; with the bare interaction they give the second term.
}
\label{fig:diagrams}
\end{figure}

\emph{Spin-fluctuation pairing.}---Motivated by the experimentally observed ferromagnetic insulator at $\nu=1/2$ in the $3.4^\circ$ device~\cite{xia2026esm}, we consider a spin-fluctuation-mediated pairing mechanism for SC2.
We adopt the spin-fluctuation vertex of Berk and Schrieffer~\cite{berk1966}, i.e.\ the sum of all bubble and particle-hole ladder diagrams of $U$ (the random-phase approximation with exchange).
It was introduced for nearly ferromagnetic metals and later applied to the Hubbard model~\cite{scalapino1986,romer2015,scalapino2012}.
For a hole of valley $K$ scattered from $\bk'$ to $\bk$ and a hole of valley $K'$ scattered from $-\bk'$ to $-\bk$ the vertex is (Fig.~\ref{fig:diagrams})
\begin{equation}
V(\bk,\bk')=\frac{U}{1-U^2\chi_\parallel^2(\bk-\bk')}+\frac{U}{1-U\chi_\perp(\bk+\bk')}-U .
\label{eq:vertex}
\end{equation}
Here $\chi_\parallel$ and $\chi_\perp$ are the static particle-hole susceptibilities for moving a hole within a valley and between the valleys, respectively (Supplemental Material, SM~\cite{sm}).
The first term sums the chains of bubbles, which carry longitudinal (density and valley-polarization) fluctuations, and the second the particle-hole ladders, which carry transverse (intervalley) fluctuations.
Both series start with the bare interaction $U$, and the last term removes this double counting.
Other diagrams, among them those that mix bubbles and ladders, are not included, nor are the self-energy of the holes and the frequency dependence of the vertex.

\emph{Superconducting dome.}---We consider intervalley pairs, a hole at $\bk$ in valley $K$ and a hole at $-\bk$ in valley $K'$.
Their gap function $\Delta(\bk)$ obeys the linearized gap equation
\begin{equation}
\lambda\,\Delta(\bk)=-\frac1N\sum_{\bk'}V(\bk,\bk')\,P_{\bk'}\,\Delta(\bk'),
\label{eq:gap}
\end{equation}
with the pair propagator $P_{\bk}=\tanh(\xi_{\bk}/2T)/2\xi_{\bk}$, $\xi_{\bk}=\varepsilon_K(\bk)-\mu$ and $N$ the number of $\bk$ points in the Brillouin zone.
The superconducting transition temperature $\Tc$ is determined by the temperature at which the largest eigenvalue $\lambda$ reaches one.

At $\delta=0$, that is, at zero displacement field, the band is even in $\bk$ and $\chi_\parallel=\chi_\perp\equiv\chi$.
Gaps that are even in $\bk$ (valley singlet) and odd in $\bk$ (valley triplet) then decouple, and each feels an interaction that depends on momentum only through $\chi(\bq)$, with $\bq=\bk-\bk'$ (SM~\cite{sm}).
The singlet interaction $V_{\rm s}(\bq)$ is repulsive everywhere and increases monotonically with $\chi(\bq)$.

\begin{figure*}
\includegraphics[width=\textwidth]{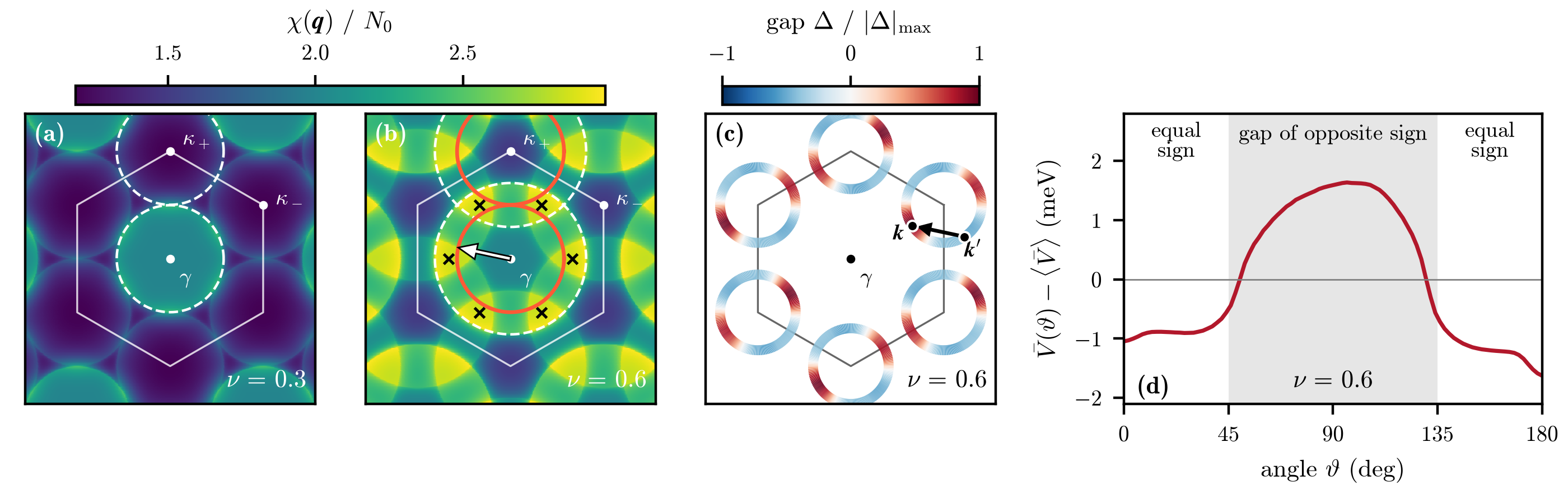}
\caption{Origin of the dome ($\delta=0$, $T=120$\,mK).
(a,b) Susceptibility $\chi(\bq)$ at two fillings: a lattice of discs of radius $2\kF$ (dashed, drawn at $\gamma$ and $\kap_+$) which overlap for $\nu>0.30$.
Red circles in (b): the momenta $\bk-\bk'$ and $\bk+\bk'$ for scattering through $90^\circ$ on a pocket; the arrow is $\bk-\bk'$ for the two points marked in (c).
Crosses in (b): centers of the regions in which three discs overlap.
(c) One member of the leading, twofold-degenerate singlet gap on the Fermi surfaces ($U=6$\,meV), with two points $\bk$ and $\bk'$ that are $90^\circ$ apart on a pocket.
(d) Singlet interaction $V_{\rm s}$ between two points of a pocket against the angle $\vartheta$ between them (averaged over the pocket as described in the SM~\cite{sm}), relative to its average over $\vartheta$, at $\nu=0.6$ ($U=6$\,meV).
Shaded: angles at which the $d$-wave gap has, on average over the pocket, opposite signs at the two points ($\cos2\vartheta<0$).}
\label{fig:mechanism}
\end{figure*}

Figure~\ref{fig:result}(c) shows the leading eigenvalues for valley-singlet and valley-triplet gaps at $\delta=0$.
As a function of filling, the singlet eigenvalue forms a dome with its maximum at $\nu=0.58$--$0.60$, and this position hardly changes with the interaction strength or the temperature (SM~\cite{sm}).
This is our central result: the dome lies close to the filling of SC2, $\nu\approx0.55$, and no parameter of the model was adjusted to place it there.
The gap on the dome is $d$-wave [Fig.~\ref{fig:mechanism}(c)]. 
Unlike its position, the height of the dome depends strongly on $U$: a change of $U$ by 7\,\% changes the largest $\Tc$ by an order of magnitude without moving the maximum (SM~\cite{sm}).
This is the exponential sensitivity of $\Tc$ to the pairing strength, steeper still here because $U\chi$ is not far from one.
$U$ is an effective low-energy coupling, much smaller than the bare on-site repulsion~\cite{kanamori1963}.
We do not attempt to compute it and treat it as a fit parameter: $U^\ast\approx6.66$\,meV gives the dome the optimal $\Tc$ of SC2, 120\,mK [Fig.~\ref{fig:result}(d)], with a largest $U\chi$ of 0.79.
The static screened Coulomb interaction of the holes has the same scale, 4--7\,meV (SM~\cite{sm}).

With $U$ fixed at $U^\ast$, we compare the shape of the superconducting region with the experimental SC2 in the $3.5^\circ$ and $3.65^\circ$ devices of Ref.~\cite{xia2026esm}.
(i) \emph{Twist angle.}
The position of the dome in $\nu$ is set by the pocket radius relative to the reciprocal lattice, and hence does not depend on $m^\ast$ or on the twist angle; SC2 is indeed found at the same filling in the two devices. 
It disappears at $\theta\gtrsim3.8^\circ$~\cite{xia2026esm}, however, which within the model could come from the strong dependence of $\Tc$ on $U$ (SM~\cite{sm}).
(ii) \emph{Displacement field.}
In both the experiment and the model, the critical displacement field increases with filling over the range of SC2: the field shrinks the superconducting region from the low-filling side, while its high-filling edge stays in place [Fig.~\ref{fig:result}(e)] (SM~\cite{sm}).
SC2 survives up to 0.3--0.4 of the field that polarizes the holes into one layer, and the calculated dome up to 0.25--0.3 of it.
At still larger offsets the model superconducts in two further regions; over most of them the paramagnetic two-pocket metal assumed here is not realized in the experiment, and we do not read their $\Tc$ as a prediction (End Matter).
(iii) \emph{Range of fillings.}
The calculated dome contains the whole range of SC2 and begins at nearly the same filling.
It is wider on the high-filling side: above 30\,mK, the base temperature of the experiment, it covers $0.49<\nu<0.69$ at $\delta=0$, against $0.52\lesssim\nu\lesssim0.57$ for SC2~\cite{xia2026esm} [hatched in Fig.~\ref{fig:result}(d)] (SM~\cite{sm}).

The triplet eigenvalue in Fig.~\ref{fig:result}(c) exceeds the singlet one only below $\nu=0.4$, where the gap is the $f$-wave state known from pockets at the zone corners of lattice models~\cite{kuroki2001,raghu2010,nandkishore2014}.
At $U^\ast$ its transition temperature is more than two orders of magnitude below that of the dome.
The same holds for pairs of two holes of the same valley, which at $\delta=0$ are degenerate with the valley triplet and are strongly suppressed by a displacement field (SM~\cite{sm}).
The singlet eigenvalue has its maximum at the same filling already at second order in $U$, but there the triplet at low filling has the larger eigenvalue; the full vertex raises the singlet about eightfold at $U^\ast$ and makes the dome the leading instability (SM~\cite{sm}).
The superconductor of the model is therefore the $d$-wave valley singlet of the dome.

\emph{Geometric origin.}---Two questions arise: why a repulsive interaction pairs at all, and why the gap is $d$-wave with a dome in filling (Fig.~\ref{fig:mechanism}).

A repulsive interaction pairs here because the susceptibility of two pockets consists of overlapping discs.
The repulsion is strongest where the discs overlap, which favors a gap that changes sign across these momenta~\cite{kohn1965,scalapino1986,maiti2013}.
A single circular pocket has no such structure: its $\chi(\bq)$ is constant for $q\le2\kF$, and the vertex in Eq.~\eqref{eq:vertex} gives no pairing~\cite{chubukov1993,maiti2013}.
For two pockets there are two kinds of transfer.
A transfer within a pocket is at most $2\kF$, which gives a disc of radius $2\kF$ and height $2N_0$ around $\gamma$.
A transfer between the pockets gives discs of the same radius and of height close to $N_0$ around the zone corners [Fig.~\ref{fig:mechanism}(a)].
The discs grow with filling: two of them overlap for $\nu>0.30$ and three for $\nu>0.40$.
The susceptibility, and with it the repulsion, is then largest where three discs overlap, two thirds of the way from $\gamma$ to $m$ [crosses in Fig.~\ref{fig:mechanism}(b)].

The interaction $V_{\rm s}(\bk-\bk')$ couples the gap at any two points $\bk$ and $\bk'$ of the Fermi surface, whether on the same pocket or on different ones.
Being repulsive, it favors a gap with opposite signs at the points that it couples most strongly~\cite{scalapino1986,maiti2013}.
Since an even gap is the same at $-\bk'$ as at $\bk'$, it suffices to consider one pocket: the gap at $\bk$ is coupled to the gap at $\bk'$ on the same pocket by $V_{\rm s}(\bk-\bk')+V_{\rm s}(\bk+\bk')$.
Figure~\ref{fig:mechanism}(d) shows this interaction against the angle between the two points at the filling of the dome: the repulsion is strongest between points about $90^\circ$ apart and weakest between points $0^\circ$ or $180^\circ$ apart.
The two transfers between points $90^\circ$ apart on a pocket lie on the red circles in Fig.~\ref{fig:mechanism}(b) [the arrow is $\bk-\bk'$ for the two points marked in Fig.~\ref{fig:mechanism}(c)], which at this filling pass through the regions in which the discs overlap: the strong repulsion between such points arises from this overlap.
The $d$-wave gap, whose sign reverses between points $90^\circ$ apart [Fig.~\ref{fig:mechanism}(c)], is therefore favored.

At other fillings the overlap of the discs covers other transfers: as the filling increases from low values, it spreads inward from the disc edges (SM~\cite{sm}).
The edges are momenta that connect points of equal sign, so that at first the overlap opposes the gap.
At $\nu=0.41$ it reaches the red circles, the transfers between points of opposite sign, and begins to favor the gap.
Beyond $\nu=0.63$ it extends to momenta that again connect points of equal sign, and further overlap opposes the gap.
The computed interaction follows this sequence (SM~\cite{sm}).
The window $0.41<\nu<0.63$ contains the onset and the maximum of the dome but not its full extent, which at $U^\ast$ reaches $\nu=0.69$.
It does not fix the maximum: the argument holds for the simplest $d$-wave form, and where in the window the pairing is strongest depends on how the actual gap deviates from it (SM~\cite{sm}).
The window involves no energy scale, and the maximum depends on the interaction strength and the temperature only weakly: the dome reflects a matching between the pocket size and the reciprocal lattice.

The $d$-wave gap is a doublet: its two members transform as $d_{x^2-y^2}$ and $d_{xy}$, the two-dimensional even representation ($E_2$) of the hexagonal point group, and are degenerate at $\Tc$. 
Which combination forms below $\Tc$ is decided beyond the linearized gap equation.
Weak coupling favors the chiral combination $d\pm id$, which gaps the pockets completely and breaks time-reversal symmetry~\cite{sigrist1991,nandkishore2012}; we confirm this for the two-pocket model by solving the gap equation below $\Tc$ (SM~\cite{sm}).
The chiral state is topological: its phase winds twice around each of the two pockets, which gives Chern number $\pm4$ (SM~\cite{sm}).
It therefore has four chiral Dirac edge modes~\cite{wu2023pdw}, twice as many as the $d\pm id$ states of Refs.~\cite{senthil1999,moroz2017,tuo2025}.
Within the model it belongs to class C of the tenfold way~\cite{schnyder2008} (SM~\cite{sm}).
Strain, which splits the two partners, favors a real combination with four nodes on each pocket.

\begin{figure}
\includegraphics[width=\columnwidth]{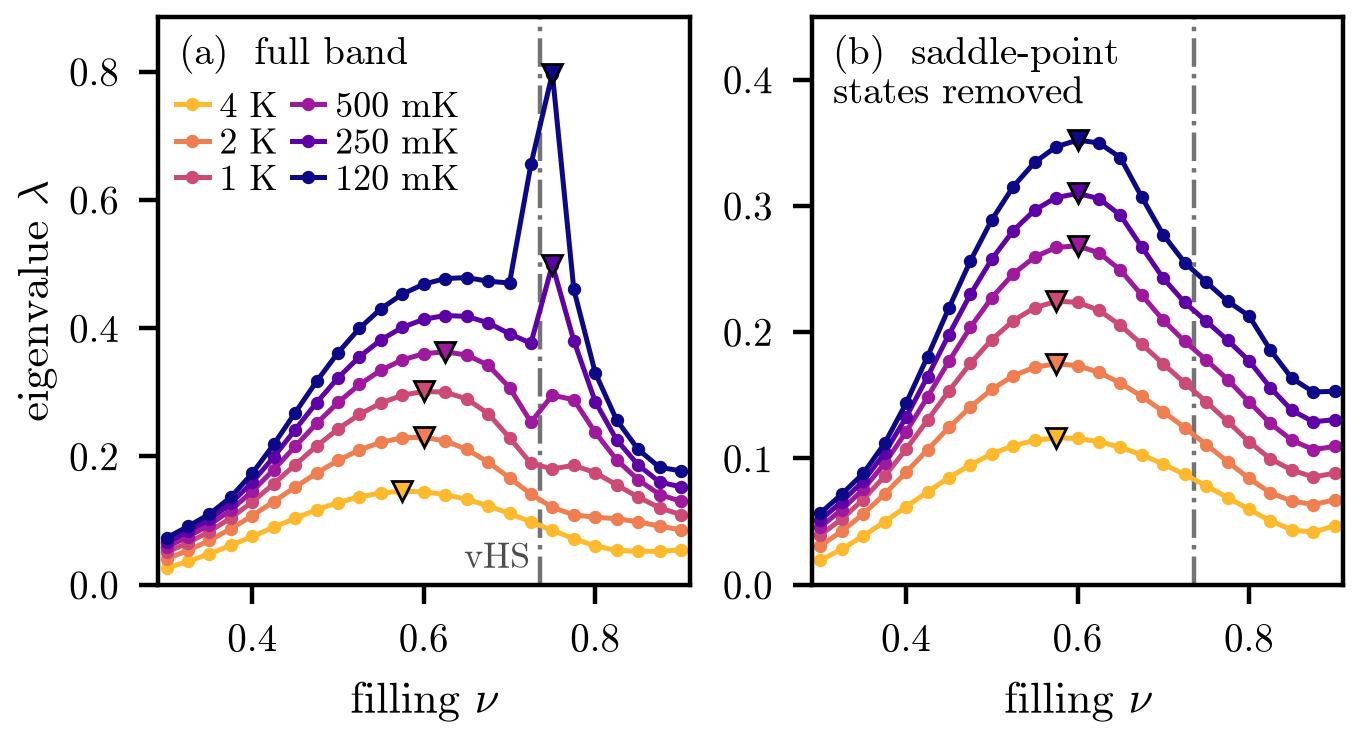}
\caption{Continuum-model band of $3.5^\circ$ t\WSe\ at zero displacement field: leading singlet eigenvalue against filling at six temperatures ($U=5$\,meV; triangles mark the maxima; dash-dotted: vHS at $\nu=0.74$).
(a) Full band.
(b) With the states within $r=0.04\,b$ of the saddle points removed (note the different scale).}
\label{fig:moire_lambda}
\end{figure}

\emph{Moir\'e band.}---We now solve Eqs.~\eqref{eq:vertex} and \eqref{eq:gap} for the topmost valence band of the continuum model of t\WSe~\cite{wu2019,devakul2021} at $\theta=3.5^\circ$.
At 1\,K and above the singlet eigenvalue has the dome of the two-pocket model, with its maximum at $\nu\approx0.6$.
On cooling a peak grows at the vHS and overtakes the dome [Fig.~\ref{fig:moire_lambda}(a)], so that $\Tc$ rises monotonically with filling up to the vHS (End Matter).
This is the behavior that Ref.~\cite{xia2026esm} contrasts with the data.

At the vHS, however, the calculation is least reliable: it assumes that pairing is the only instability of a paramagnetic metal with an ideal band, whereas a competing order, heterostrain or disorder can each weaken or remove the pairing of the saddle-point states (End Matter).
We therefore ask whether the dome relies on these states, and repeat the calculation without the states within a distance $r=0.04\,b$ of the saddle points ($b$ is the length of the shortest reciprocal lattice vector), less than 2\,\% of the zone.
The peak is then gone and the dome remains [Fig.~\ref{fig:moire_lambda}(b)]: with $U$ chosen such that the largest $\Tc$ is again 120\,mK, superconductivity occupies $0.53\lesssim\nu\lesssim0.68$ [Fig.~\ref{fig:result}(d)], close to the dome of the two-pocket model and with an onset near the measured one.
The removal is not a model of any of these effects; it represents what they have in common, and shows that the dome does not rely on the vHS.

\emph{Discussion.}---
We propose that SC2, the superconductor observed in t\WSe~\cite{xia2026esm}, arises from pairing by spin fluctuations, at a filling selected by the size of the hole pockets relative to the Brillouin zone.
Two circular pockets with a constant density of states are enough: they produce a superconducting region close to SC2 in filling and in displacement field.
The dome therefore does not track the density of states, and the moir\'e band keeps it when the states near the vHS are left out.
The filling alone fixes the size of the pockets, so the dome lies at the same filling at every twist angle, as SC2 does in the two devices, at $\nu\approx0.55$.
The same should hold for any band with two equal pockets at the zone corners.
Twisted trilayer \WSe\ is a case in point: its two pockets are degenerate not at zero displacement field but at a finite one, and it is at this field, near the same filling, that a superconducting-like state was recently found~\cite{jeong2026}.
Our calculation for the trilayer band at that field gives a similar superconducting region, at the same fillings as in the bilayer (SM~\cite{sm}).

Because geometry sets the filling, the approximations made here affect it little.
They act mainly on energies: the static vertex neglects retardation and the self-energy, which lower $\Tc$, and the treatment of the saddle-point states decides whether the dome or the peak at the vHS is seen, not where the dome lies.
The form factors of the Bloch states and the lower symmetry of the material, both left out here, weaken the coupling between the pockets and admix a triplet component to the gap (SM~\cite{sm}); how strongly is left for future work.
The value of $\Tc$ is fitted through $U$ and is not a result of this work.
Instead, our results are the filling of SC2, its independence of the twist angle and its suppression by a displacement field, which the minimal model reproduces with this one parameter, and the $d$-wave pairing state, chiral and topological in the absence of strain, which it predicts.
They require only two pockets per valley and a repulsion that grows with the susceptibility.

Two properties of the predicted pairing state can in principle be tested.
The first is the variation of the phase of the gap around each pocket, which distinguishes a $d$-wave gap from an $s$-wave gap; phase-sensitive junctions, which established the $d$-wave gap of the cuprates~\cite{vanharlingen1995,tsuei2000}, would measure it.
The second is the presence of nodes: the chiral combination of the doublet, favored without strain, is fully gapped, whereas the combination favored by strain has nodes.
The two differ in the low-energy density of states, seen in tunneling or in the temperature dependence of the superfluid stiffness, which has been measured in gated twisted graphene~\cite{tanaka2025,banerjee2025}.
The chiral state would in addition have a quantized thermal Hall conductance, $4\,(\pi^2k_B^2/3h)\,T$, carried by its edge modes~\cite{senthil1999,read2000}.
Disorder gives a further, indirect test: unlike an $s$-wave gap, a gap that averages to zero around each pocket is not protected against nonmagnetic disorder~\cite{balatsky2006}, so that $\Tc$ should depend strongly on the mean free path, and SC2 should be absent where the mean free path is of the order of the coherence length.

\emph{Acknowledgments.}---This work is supported by the Laboratory for Physical Sciences through its support of the Condensed Matter Theory Center at the University of Maryland.

\emph{AI use disclosure.}---The numerical code of this work was written and run, and the figures were produced, with the AI coding assistant Claude Code (Anthropic; models including Claude Opus 5.5, Fable 5.1 and Fable 5.2), under the direction of the authors.
The assistant was also used in the analysis of the results, in searching and checking the literature, and in drafting and revising the text of the paper and of the Supplemental Material.
Other AI models, including ChatGPT (OpenAI) and Gemini (Google), were used to audit the code and the manuscript independently.
The authors directed the work, reviewed the results and the text, and take full responsibility for the content.

\let\savedaddcontentsline\addcontentsline
\renewcommand{\addcontentsline}[3]{}
\bibliography{references}

\begin{thebibliography}{67}%
\makeatletter
\providecommand \@ifxundefined [1]{%
 \@ifx{#1\undefined}
}%
\providecommand \@ifnum [1]{%
 \ifnum #1\expandafter \@firstoftwo
 \else \expandafter \@secondoftwo
 \fi
}%
\providecommand \@ifx [1]{%
 \ifx #1\expandafter \@firstoftwo
 \else \expandafter \@secondoftwo
 \fi
}%
\providecommand \natexlab [1]{#1}%
\providecommand \enquote  [1]{``#1''}%
\providecommand \bibnamefont  [1]{#1}%
\providecommand \bibfnamefont [1]{#1}%
\providecommand \citenamefont [1]{#1}%
\providecommand \href@noop [0]{\@secondoftwo}%
\providecommand \href [0]{\begingroup \@sanitize@url \@href}%
\providecommand \@href[1]{\@@startlink{#1}\@@href}%
\providecommand \@@href[1]{\endgroup#1\@@endlink}%
\providecommand \@sanitize@url [0]{\catcode `\\12\catcode `\$12\catcode
  `\&12\catcode `\#12\catcode `\^12\catcode `\_12\catcode `\%12\relax}%
\providecommand \@@startlink[1]{}%
\providecommand \@@endlink[0]{}%
\providecommand \url  [0]{\begingroup\@sanitize@url \@url }%
\providecommand \@url [1]{\endgroup\@href {#1}{\urlprefix }}%
\providecommand \urlprefix  [0]{URL }%
\providecommand \Eprint [0]{\href }%
\providecommand \doibase [0]{https://doi.org/}%
\providecommand \selectlanguage [0]{\@gobble}%
\providecommand \bibinfo  [0]{\@secondoftwo}%
\providecommand \bibfield  [0]{\@secondoftwo}%
\providecommand \translation [1]{[#1]}%
\providecommand \BibitemOpen [0]{}%
\providecommand \bibitemStop [0]{}%
\providecommand \bibitemNoStop [0]{.\EOS\space}%
\providecommand \EOS [0]{\spacefactor3000\relax}%
\providecommand \BibitemShut  [1]{\csname bibitem#1\endcsname}%
\let\auto@bib@innerbib\@empty
\bibitem [{\citenamefont {Balents}\ \emph {et~al.}(2020)\citenamefont
  {Balents}, \citenamefont {Dean}, \citenamefont {Efetov},\ and\ \citenamefont
  {Young}}]{balents2020}%
  \BibitemOpen
  \bibfield  {author} {\bibinfo {author} {\bibfnamefont {L.}~\bibnamefont
  {Balents}}, \bibinfo {author} {\bibfnamefont {C.~R.}\ \bibnamefont {Dean}},
  \bibinfo {author} {\bibfnamefont {D.~K.}\ \bibnamefont {Efetov}},\ and\
  \bibinfo {author} {\bibfnamefont {A.~F.}\ \bibnamefont {Young}},\ }\bibfield
  {title} {\bibinfo {title} {{Superconductivity and strong correlations in
  moir\'e flat bands}},\ }\href {https://doi.org/10.1038/s41567-020-0906-9}
  {\bibfield  {journal} {\bibinfo  {journal} {Nat. Phys.}\ }\textbf {\bibinfo
  {volume} {16}},\ \bibinfo {pages} {725} (\bibinfo {year} {2020})}\BibitemShut
  {NoStop}%
\bibitem [{\citenamefont {Pantale{\'o}n}\ \emph {et~al.}(2023)\citenamefont
  {Pantale{\'o}n}, \citenamefont {Jimeno-Pozo}, \citenamefont {Sainz-Cruz},
  \citenamefont {Phong}, \citenamefont {Cea},\ and\ \citenamefont
  {Guinea}}]{pantaleon2023}%
  \BibitemOpen
  \bibfield  {author} {\bibinfo {author} {\bibfnamefont {P.~A.}\ \bibnamefont
  {Pantale{\'o}n}}, \bibinfo {author} {\bibfnamefont {A.}~\bibnamefont
  {Jimeno-Pozo}}, \bibinfo {author} {\bibfnamefont {H.}~\bibnamefont
  {Sainz-Cruz}}, \bibinfo {author} {\bibfnamefont {V.~T.}\ \bibnamefont
  {Phong}}, \bibinfo {author} {\bibfnamefont {T.}~\bibnamefont {Cea}},\ and\
  \bibinfo {author} {\bibfnamefont {F.}~\bibnamefont {Guinea}},\ }\bibfield
  {title} {\bibinfo {title} {{Superconductivity and correlated phases in
  non-twisted bilayer and trilayer graphene}},\ }\href
  {https://doi.org/10.1038/s42254-023-00575-2} {\bibfield  {journal} {\bibinfo
  {journal} {Nat. Rev. Phys.}\ }\textbf {\bibinfo {volume} {5}},\ \bibinfo
  {pages} {304} (\bibinfo {year} {2023})}\BibitemShut {NoStop}%
\bibitem [{\citenamefont {Li}\ \emph {et~al.}(2026)\citenamefont {Li},
  \citenamefont {Qiu}, \citenamefont {Wu},\ and\ \citenamefont
  {MacDonald}}]{li2026}%
  \BibitemOpen
  \bibfield  {author} {\bibinfo {author} {\bibfnamefont {B.}~\bibnamefont
  {Li}}, \bibinfo {author} {\bibfnamefont {W.-X.}\ \bibnamefont {Qiu}},
  \bibinfo {author} {\bibfnamefont {F.}~\bibnamefont {Wu}},\ and\ \bibinfo
  {author} {\bibfnamefont {A.~H.}\ \bibnamefont {MacDonald}},\ }\bibfield
  {title} {\bibinfo {title} {{Quantum phases in twisted homobilayer transition
  metal dichalcogenides}},\ }\href {https://doi.org/10.1093/nsr/nwaf570}
  {\bibfield  {journal} {\bibinfo  {journal} {Natl. Sci. Rev.}\ }\textbf
  {\bibinfo {volume} {13}},\ \bibinfo {pages} {nwaf570} (\bibinfo {year}
  {2026})}\BibitemShut {NoStop}%
\bibitem [{\citenamefont {Wu}\ \emph {et~al.}(2018)\citenamefont {Wu},
  \citenamefont {Lovorn}, \citenamefont {Tutuc},\ and\ \citenamefont
  {MacDonald}}]{wu2018}%
  \BibitemOpen
  \bibfield  {author} {\bibinfo {author} {\bibfnamefont {F.}~\bibnamefont
  {Wu}}, \bibinfo {author} {\bibfnamefont {T.}~\bibnamefont {Lovorn}}, \bibinfo
  {author} {\bibfnamefont {E.}~\bibnamefont {Tutuc}},\ and\ \bibinfo {author}
  {\bibfnamefont {A.~H.}\ \bibnamefont {MacDonald}},\ }\bibfield  {title}
  {\bibinfo {title} {{Hubbard model physics in transition metal dichalcogenide
  moir\'e bands}},\ }\href {https://doi.org/10.1103/physrevlett.121.026402}
  {\bibfield  {journal} {\bibinfo  {journal} {Phys. Rev. Lett.}\ }\textbf
  {\bibinfo {volume} {121}},\ \bibinfo {pages} {026402} (\bibinfo {year}
  {2018})}\BibitemShut {NoStop}%
\bibitem [{\citenamefont {Wu}\ \emph {et~al.}(2019)\citenamefont {Wu},
  \citenamefont {Lovorn}, \citenamefont {Tutuc}, \citenamefont {Martin},\ and\
  \citenamefont {MacDonald}}]{wu2019}%
  \BibitemOpen
  \bibfield  {author} {\bibinfo {author} {\bibfnamefont {F.}~\bibnamefont
  {Wu}}, \bibinfo {author} {\bibfnamefont {T.}~\bibnamefont {Lovorn}}, \bibinfo
  {author} {\bibfnamefont {E.}~\bibnamefont {Tutuc}}, \bibinfo {author}
  {\bibfnamefont {I.}~\bibnamefont {Martin}},\ and\ \bibinfo {author}
  {\bibfnamefont {A.~H.}\ \bibnamefont {MacDonald}},\ }\bibfield  {title}
  {\bibinfo {title} {{Topological insulators in twisted transition metal
  dichalcogenide homobilayers}},\ }\href
  {https://doi.org/10.1103/physrevlett.122.086402} {\bibfield  {journal}
  {\bibinfo  {journal} {Phys. Rev. Lett.}\ }\textbf {\bibinfo {volume} {122}},\
  \bibinfo {pages} {086402} (\bibinfo {year} {2019})}\BibitemShut {NoStop}%
\bibitem [{\citenamefont {Wang}\ \emph {et~al.}(2020)\citenamefont {Wang} \emph
  {et~al.}}]{wang2020}%
  \BibitemOpen
  \bibfield  {author} {\bibinfo {author} {\bibfnamefont {L.}~\bibnamefont
  {Wang}} \emph {et~al.},\ }\bibfield  {title} {\bibinfo {title} {{Correlated
  electronic phases in twisted bilayer transition metal dichalcogenides}},\
  }\href {https://doi.org/10.1038/s41563-020-0708-6} {\bibfield  {journal}
  {\bibinfo  {journal} {Nat. Mater.}\ }\textbf {\bibinfo {volume} {19}},\
  \bibinfo {pages} {861} (\bibinfo {year} {2020})}\BibitemShut {NoStop}%
\bibitem [{\citenamefont {Pan}\ \emph {et~al.}(2020)\citenamefont {Pan},
  \citenamefont {Wu},\ and\ \citenamefont {Das~Sarma}}]{pan2020}%
  \BibitemOpen
  \bibfield  {author} {\bibinfo {author} {\bibfnamefont {H.}~\bibnamefont
  {Pan}}, \bibinfo {author} {\bibfnamefont {F.}~\bibnamefont {Wu}},\ and\
  \bibinfo {author} {\bibfnamefont {S.}~\bibnamefont {Das~Sarma}},\ }\bibfield
  {title} {\bibinfo {title} {{Band topology, Hubbard model, Heisenberg model,
  and Dzyaloshinskii-Moriya interaction in twisted bilayer WSe$_2$}},\ }\href
  {https://doi.org/10.1103/physrevresearch.2.033087} {\bibfield  {journal}
  {\bibinfo  {journal} {Phys. Rev. Res.}\ }\textbf {\bibinfo {volume} {2}},\
  \bibinfo {pages} {033087} (\bibinfo {year} {2020})}\BibitemShut {NoStop}%
\bibitem [{\citenamefont {Devakul}\ \emph {et~al.}(2021)\citenamefont
  {Devakul}, \citenamefont {Cr{\'e}pel}, \citenamefont {Zhang},\ and\
  \citenamefont {Fu}}]{devakul2021}%
  \BibitemOpen
  \bibfield  {author} {\bibinfo {author} {\bibfnamefont {T.}~\bibnamefont
  {Devakul}}, \bibinfo {author} {\bibfnamefont {V.}~\bibnamefont {Cr{\'e}pel}},
  \bibinfo {author} {\bibfnamefont {Y.}~\bibnamefont {Zhang}},\ and\ \bibinfo
  {author} {\bibfnamefont {L.}~\bibnamefont {Fu}},\ }\bibfield  {title}
  {\bibinfo {title} {{Magic in twisted transition metal dichalcogenide
  bilayers}},\ }\href {https://doi.org/10.1038/s41467-021-27042-9} {\bibfield
  {journal} {\bibinfo  {journal} {Nat. Commun.}\ }\textbf {\bibinfo {volume}
  {12}},\ \bibinfo {pages} {6730} (\bibinfo {year} {2021})}\BibitemShut
  {NoStop}%
\bibitem [{\citenamefont {Xia}\ \emph {et~al.}(2025)\citenamefont {Xia},
  \citenamefont {Han}, \citenamefont {Watanabe}, \citenamefont {Taniguchi},
  \citenamefont {Shan},\ and\ \citenamefont {Mak}}]{xia2025}%
  \BibitemOpen
  \bibfield  {author} {\bibinfo {author} {\bibfnamefont {Y.}~\bibnamefont
  {Xia}}, \bibinfo {author} {\bibfnamefont {Z.}~\bibnamefont {Han}}, \bibinfo
  {author} {\bibfnamefont {K.}~\bibnamefont {Watanabe}}, \bibinfo {author}
  {\bibfnamefont {T.}~\bibnamefont {Taniguchi}}, \bibinfo {author}
  {\bibfnamefont {J.}~\bibnamefont {Shan}},\ and\ \bibinfo {author}
  {\bibfnamefont {K.~F.}\ \bibnamefont {Mak}},\ }\bibfield  {title} {\bibinfo
  {title} {{Superconductivity in twisted bilayer WSe$_2$}},\ }\href
  {https://doi.org/10.1038/s41586-024-08116-2} {\bibfield  {journal} {\bibinfo
  {journal} {Nature}\ }\textbf {\bibinfo {volume} {637}},\ \bibinfo {pages}
  {833} (\bibinfo {year} {2025})}\BibitemShut {NoStop}%
\bibitem [{\citenamefont {Guo}\ \emph {et~al.}(2025)\citenamefont {Guo} \emph
  {et~al.}}]{guo2025}%
  \BibitemOpen
  \bibfield  {author} {\bibinfo {author} {\bibfnamefont {Y.}~\bibnamefont
  {Guo}} \emph {et~al.},\ }\bibfield  {title} {\bibinfo {title}
  {{Superconductivity in 5.0$^\circ$ twisted bilayer WSe$_2$}},\ }\href
  {https://doi.org/10.1038/s41586-024-08381-1} {\bibfield  {journal} {\bibinfo
  {journal} {Nature}\ }\textbf {\bibinfo {volume} {637}},\ \bibinfo {pages}
  {839} (\bibinfo {year} {2025})}\BibitemShut {NoStop}%
\bibitem [{\citenamefont {Xia}\ \emph {et~al.}(2026{\natexlab{a}})\citenamefont
  {Xia} \emph {et~al.}}]{xia2026mott}%
  \BibitemOpen
  \bibfield  {author} {\bibinfo {author} {\bibfnamefont {Y.}~\bibnamefont
  {Xia}} \emph {et~al.},\ }\bibfield  {title} {\bibinfo {title}
  {{Bandwidth-tuned Mott transition and superconductivity in moir\'e
  WSe$_2$}},\ }\href {https://doi.org/10.1038/s41586-025-10049-3} {\bibfield
  {journal} {\bibinfo  {journal} {Nature}\ }\textbf {\bibinfo {volume} {650}},\
  \bibinfo {pages} {585} (\bibinfo {year} {2026}{\natexlab{a}})}\BibitemShut
  {NoStop}%
\bibitem [{\citenamefont {Guo}\ \emph {et~al.}(2026)\citenamefont {Guo} \emph
  {et~al.}}]{guo2026}%
  \BibitemOpen
  \bibfield  {author} {\bibinfo {author} {\bibfnamefont {Y.}~\bibnamefont
  {Guo}} \emph {et~al.},\ }\bibfield  {title} {\bibinfo {title} {{Angle
  evolution of the superconducting phase diagram in twisted bilayer WSe$_2$}},\
  }\href {https://doi.org/10.1038/s41586-026-10357-2} {\bibfield  {journal}
  {\bibinfo  {journal} {Nature}\ }\textbf {\bibinfo {volume} {652}},\ \bibinfo
  {pages} {622} (\bibinfo {year} {2026})}\BibitemShut {NoStop}%
\bibitem [{\citenamefont {Hsu}\ \emph {et~al.}(2021)\citenamefont {Hsu},
  \citenamefont {Wu},\ and\ \citenamefont {Das~Sarma}}]{hsu2021}%
  \BibitemOpen
  \bibfield  {author} {\bibinfo {author} {\bibfnamefont {Y.-T.}\ \bibnamefont
  {Hsu}}, \bibinfo {author} {\bibfnamefont {F.}~\bibnamefont {Wu}},\ and\
  \bibinfo {author} {\bibfnamefont {S.}~\bibnamefont {Das~Sarma}},\ }\bibfield
  {title} {\bibinfo {title} {{Spin-valley locked instabilities in moir\'e
  transition metal dichalcogenides with conventional and higher-order Van Hove
  singularities}},\ }\href {https://doi.org/10.1103/physrevb.104.195134}
  {\bibfield  {journal} {\bibinfo  {journal} {Phys. Rev. B}\ }\textbf {\bibinfo
  {volume} {104}},\ \bibinfo {pages} {195134} (\bibinfo {year}
  {2021})}\BibitemShut {NoStop}%
\bibitem [{\citenamefont {Zegrodnik}\ and\ \citenamefont
  {Biborski}(2023)}]{zegrodnik2023}%
  \BibitemOpen
  \bibfield  {author} {\bibinfo {author} {\bibfnamefont {M.}~\bibnamefont
  {Zegrodnik}}\ and\ \bibinfo {author} {\bibfnamefont {A.}~\bibnamefont
  {Biborski}},\ }\bibfield  {title} {\bibinfo {title} {{Mixed singlet-triplet
  superconducting state within the moir\'e $t$-$J$-$U$ model applied to twisted
  bilayer WSe$_2$}},\ }\href {https://doi.org/10.1103/physrevb.108.064506}
  {\bibfield  {journal} {\bibinfo  {journal} {Phys. Rev. B}\ }\textbf {\bibinfo
  {volume} {108}},\ \bibinfo {pages} {064506} (\bibinfo {year}
  {2023})}\BibitemShut {NoStop}%
\bibitem [{\citenamefont {Klebl}\ \emph {et~al.}(2023)\citenamefont {Klebl},
  \citenamefont {Fischer}, \citenamefont {Classen}, \citenamefont {Scherer},\
  and\ \citenamefont {Kennes}}]{klebl2023}%
  \BibitemOpen
  \bibfield  {author} {\bibinfo {author} {\bibfnamefont {L.}~\bibnamefont
  {Klebl}}, \bibinfo {author} {\bibfnamefont {A.}~\bibnamefont {Fischer}},
  \bibinfo {author} {\bibfnamefont {L.}~\bibnamefont {Classen}}, \bibinfo
  {author} {\bibfnamefont {M.~M.}\ \bibnamefont {Scherer}},\ and\ \bibinfo
  {author} {\bibfnamefont {D.~M.}\ \bibnamefont {Kennes}},\ }\bibfield  {title}
  {\bibinfo {title} {{Competition of density waves and superconductivity in
  twisted tungsten diselenide}},\ }\href
  {https://doi.org/10.1103/physrevresearch.5.l012034} {\bibfield  {journal}
  {\bibinfo  {journal} {Phys. Rev. Res.}\ }\textbf {\bibinfo {volume} {5}},\
  \bibinfo {pages} {L012034} (\bibinfo {year} {2023})}\BibitemShut {NoStop}%
\bibitem [{\citenamefont {Wu}\ \emph {et~al.}(2023)\citenamefont {Wu},
  \citenamefont {Wu},\ and\ \citenamefont {Yao}}]{wu2023pdw}%
  \BibitemOpen
  \bibfield  {author} {\bibinfo {author} {\bibfnamefont {Y.-M.}\ \bibnamefont
  {Wu}}, \bibinfo {author} {\bibfnamefont {Z.}~\bibnamefont {Wu}},\ and\
  \bibinfo {author} {\bibfnamefont {H.}~\bibnamefont {Yao}},\ }\bibfield
  {title} {\bibinfo {title} {{Pair-density-wave and chiral superconductivity in
  twisted bilayer transition metal dichalcogenides}},\ }\href
  {https://doi.org/10.1103/physrevlett.130.126001} {\bibfield  {journal}
  {\bibinfo  {journal} {Phys. Rev. Lett.}\ }\textbf {\bibinfo {volume} {130}},\
  \bibinfo {pages} {126001} (\bibinfo {year} {2023})}\BibitemShut {NoStop}%
\bibitem [{\citenamefont {Schrade}\ and\ \citenamefont
  {Fu}(2024)}]{schrade2024}%
  \BibitemOpen
  \bibfield  {author} {\bibinfo {author} {\bibfnamefont {C.}~\bibnamefont
  {Schrade}}\ and\ \bibinfo {author} {\bibfnamefont {L.}~\bibnamefont {Fu}},\
  }\bibfield  {title} {\bibinfo {title} {{Nematic, chiral, and topological
  superconductivity in twisted transition metal dichalcogenides}},\ }\href
  {https://doi.org/10.1103/physrevb.110.035143} {\bibfield  {journal} {\bibinfo
   {journal} {Phys. Rev. B}\ }\textbf {\bibinfo {volume} {110}},\ \bibinfo
  {pages} {035143} (\bibinfo {year} {2024})}\BibitemShut {NoStop}%
\bibitem [{\citenamefont {Akbar}\ \emph {et~al.}(2024)\citenamefont {Akbar},
  \citenamefont {Biborski}, \citenamefont {Rademaker},\ and\ \citenamefont
  {Zegrodnik}}]{akbar2024}%
  \BibitemOpen
  \bibfield  {author} {\bibinfo {author} {\bibfnamefont {W.}~\bibnamefont
  {Akbar}}, \bibinfo {author} {\bibfnamefont {A.}~\bibnamefont {Biborski}},
  \bibinfo {author} {\bibfnamefont {L.}~\bibnamefont {Rademaker}},\ and\
  \bibinfo {author} {\bibfnamefont {M.}~\bibnamefont {Zegrodnik}},\ }\bibfield
  {title} {\bibinfo {title} {{Topological superconductivity with mixed
  singlet-triplet pairing in moir\'e transition metal dichalcogenide
  bilayers}},\ }\href {https://doi.org/10.1103/physrevb.110.064516} {\bibfield
  {journal} {\bibinfo  {journal} {Phys. Rev. B}\ }\textbf {\bibinfo {volume}
  {110}},\ \bibinfo {pages} {064516} (\bibinfo {year} {2024})}\BibitemShut
  {NoStop}%
\bibitem [{\citenamefont {Guerci}\ \emph {et~al.}(2024)\citenamefont {Guerci},
  \citenamefont {Kaplan}, \citenamefont {Ingham}, \citenamefont {Pixley},\ and\
  \citenamefont {Millis}}]{guerci2024}%
  \BibitemOpen
  \bibfield  {author} {\bibinfo {author} {\bibfnamefont {D.}~\bibnamefont
  {Guerci}}, \bibinfo {author} {\bibfnamefont {D.}~\bibnamefont {Kaplan}},
  \bibinfo {author} {\bibfnamefont {J.}~\bibnamefont {Ingham}}, \bibinfo
  {author} {\bibfnamefont {J.~H.}\ \bibnamefont {Pixley}},\ and\ \bibinfo
  {author} {\bibfnamefont {A.~J.}\ \bibnamefont {Millis}},\ }\href@noop {}
  {\bibinfo {title} {{Topological superconductivity from repulsive interactions
  in twisted WSe$_2$}}} (\bibinfo {year} {2024}),\ \Eprint
  {https://arxiv.org/abs/2408.16075} {arXiv:2408.16075} \BibitemShut {NoStop}%
\bibitem [{\citenamefont {Kim}\ \emph {et~al.}(2025)\citenamefont {Kim},
  \citenamefont {Mendez-Valderrama}, \citenamefont {Wang},\ and\ \citenamefont
  {Chowdhury}}]{kim2025}%
  \BibitemOpen
  \bibfield  {author} {\bibinfo {author} {\bibfnamefont {S.}~\bibnamefont
  {Kim}}, \bibinfo {author} {\bibfnamefont {J.~F.}\ \bibnamefont
  {Mendez-Valderrama}}, \bibinfo {author} {\bibfnamefont {X.}~\bibnamefont
  {Wang}},\ and\ \bibinfo {author} {\bibfnamefont {D.}~\bibnamefont
  {Chowdhury}},\ }\bibfield  {title} {\bibinfo {title} {{Theory of correlated
  insulators and superconductor at $\nu=1$ in twisted WSe$_2$}},\ }\href
  {https://doi.org/10.1038/s41467-025-56816-8} {\bibfield  {journal} {\bibinfo
  {journal} {Nat. Commun.}\ }\textbf {\bibinfo {volume} {16}},\ \bibinfo
  {pages} {1701} (\bibinfo {year} {2025})}\BibitemShut {NoStop}%
\bibitem [{\citenamefont {Chubukov}\ and\ \citenamefont
  {Varma}(2025)}]{chubukov2025}%
  \BibitemOpen
  \bibfield  {author} {\bibinfo {author} {\bibfnamefont {A.~V.}\ \bibnamefont
  {Chubukov}}\ and\ \bibinfo {author} {\bibfnamefont {C.~M.}\ \bibnamefont
  {Varma}},\ }\bibfield  {title} {\bibinfo {title} {{Quantum criticality and
  superconductivity in twisted transition metal dichalcogenides}},\ }\href
  {https://doi.org/10.1103/physrevb.111.014507} {\bibfield  {journal} {\bibinfo
   {journal} {Phys. Rev. B}\ }\textbf {\bibinfo {volume} {111}},\ \bibinfo
  {pages} {014507} (\bibinfo {year} {2025})}\BibitemShut {NoStop}%
\bibitem [{\citenamefont {Zhu}\ \emph {et~al.}(2025)\citenamefont {Zhu},
  \citenamefont {Chou}, \citenamefont {Xie},\ and\ \citenamefont
  {Das~Sarma}}]{zhu2025}%
  \BibitemOpen
  \bibfield  {author} {\bibinfo {author} {\bibfnamefont {J.}~\bibnamefont
  {Zhu}}, \bibinfo {author} {\bibfnamefont {Y.-Z.}\ \bibnamefont {Chou}},
  \bibinfo {author} {\bibfnamefont {M.}~\bibnamefont {Xie}},\ and\ \bibinfo
  {author} {\bibfnamefont {S.}~\bibnamefont {Das~Sarma}},\ }\bibfield  {title}
  {\bibinfo {title} {{Superconductivity in twisted transition metal
  dichalcogenide homobilayers}},\ }\href
  {https://doi.org/10.1103/physrevb.111.l060501} {\bibfield  {journal}
  {\bibinfo  {journal} {Phys. Rev. B}\ }\textbf {\bibinfo {volume} {111}},\
  \bibinfo {pages} {L060501} (\bibinfo {year} {2025})}\BibitemShut {NoStop}%
\bibitem [{\citenamefont {Xie}\ \emph {et~al.}(2025)\citenamefont {Xie} \emph
  {et~al.}}]{xie2025}%
  \BibitemOpen
  \bibfield  {author} {\bibinfo {author} {\bibfnamefont {F.}~\bibnamefont
  {Xie}} \emph {et~al.},\ }\bibfield  {title} {\bibinfo {title}
  {{Superconductivity in twisted WSe$_2$ from topology-induced quantum
  fluctuations}},\ }\href {https://doi.org/10.1103/physrevlett.134.136503}
  {\bibfield  {journal} {\bibinfo  {journal} {Phys. Rev. Lett.}\ }\textbf
  {\bibinfo {volume} {134}},\ \bibinfo {pages} {136503} (\bibinfo {year}
  {2025})}\BibitemShut {NoStop}%
\bibitem [{\citenamefont {Christos}\ \emph {et~al.}(2025)\citenamefont
  {Christos}, \citenamefont {Bonetti},\ and\ \citenamefont
  {Scheurer}}]{christos2025}%
  \BibitemOpen
  \bibfield  {author} {\bibinfo {author} {\bibfnamefont {M.}~\bibnamefont
  {Christos}}, \bibinfo {author} {\bibfnamefont {P.~M.}\ \bibnamefont
  {Bonetti}},\ and\ \bibinfo {author} {\bibfnamefont {M.~S.}\ \bibnamefont
  {Scheurer}},\ }\bibfield  {title} {\bibinfo {title} {{Approximate symmetries,
  insulators, and superconductivity in the continuum-model description of
  twisted WSe$_2$}},\ }\href {https://doi.org/10.1103/7z4z-vlj8} {\bibfield
  {journal} {\bibinfo  {journal} {Phys. Rev. Lett.}\ }\textbf {\bibinfo
  {volume} {135}},\ \bibinfo {pages} {046503} (\bibinfo {year}
  {2025})}\BibitemShut {NoStop}%
\bibitem [{\citenamefont {Fischer}\ \emph {et~al.}(2025)\citenamefont {Fischer}
  \emph {et~al.}}]{fischer2025}%
  \BibitemOpen
  \bibfield  {author} {\bibinfo {author} {\bibfnamefont {A.}~\bibnamefont
  {Fischer}} \emph {et~al.},\ }\bibfield  {title} {\bibinfo {title} {{Theory of
  intervalley-coherent AFM order and topological superconductivity in
  tWSe$_2$}},\ }\href {https://doi.org/10.1103/gfzx-rrcr} {\bibfield  {journal}
  {\bibinfo  {journal} {Phys. Rev. X}\ }\textbf {\bibinfo {volume} {15}},\
  \bibinfo {pages} {041055} (\bibinfo {year} {2025})}\BibitemShut {NoStop}%
\bibitem [{\citenamefont {Qin}\ \emph {et~al.}(2025)\citenamefont {Qin},
  \citenamefont {Qiu},\ and\ \citenamefont {Wu}}]{qin2025}%
  \BibitemOpen
  \bibfield  {author} {\bibinfo {author} {\bibfnamefont {W.}~\bibnamefont
  {Qin}}, \bibinfo {author} {\bibfnamefont {W.-X.}\ \bibnamefont {Qiu}},\ and\
  \bibinfo {author} {\bibfnamefont {F.}~\bibnamefont {Wu}},\ }\bibfield
  {title} {\bibinfo {title} {{Topological chiral superconductivity mediated by
  intervalley antiferromagnetic fluctuations in twisted bilayer WSe$_2$}},\
  }\href {https://doi.org/10.1103/kf2b-r9g5} {\bibfield  {journal} {\bibinfo
  {journal} {Phys. Rev. Lett.}\ }\textbf {\bibinfo {volume} {135}},\ \bibinfo
  {pages} {246002} (\bibinfo {year} {2025})}\BibitemShut {NoStop}%
\bibitem [{\citenamefont {Tuo}\ \emph {et~al.}(2025)\citenamefont {Tuo},
  \citenamefont {Li}, \citenamefont {Wu}, \citenamefont {Sun},\ and\
  \citenamefont {Yao}}]{tuo2025}%
  \BibitemOpen
  \bibfield  {author} {\bibinfo {author} {\bibfnamefont {C.}~\bibnamefont
  {Tuo}}, \bibinfo {author} {\bibfnamefont {M.-R.}\ \bibnamefont {Li}},
  \bibinfo {author} {\bibfnamefont {Z.}~\bibnamefont {Wu}}, \bibinfo {author}
  {\bibfnamefont {W.}~\bibnamefont {Sun}},\ and\ \bibinfo {author}
  {\bibfnamefont {H.}~\bibnamefont {Yao}},\ }\bibfield  {title} {\bibinfo
  {title} {{Theory of topological superconductivity and antiferromagnetic
  correlated insulators in twisted bilayer WSe$_2$}},\ }\href
  {https://doi.org/10.1038/s41467-025-64519-3} {\bibfield  {journal} {\bibinfo
  {journal} {Nat. Commun.}\ }\textbf {\bibinfo {volume} {16}},\ \bibinfo
  {pages} {9525} (\bibinfo {year} {2025})}\BibitemShut {NoStop}%
\bibitem [{\citenamefont {Braz}\ and\ \citenamefont {Dias~da
  Silva}(2026)}]{braz2026}%
  \BibitemOpen
  \bibfield  {author} {\bibinfo {author} {\bibfnamefont {L.~B.}\ \bibnamefont
  {Braz}}\ and\ \bibinfo {author} {\bibfnamefont {L.~G. G.~V.}\ \bibnamefont
  {Dias~da Silva}},\ }\bibfield  {title} {\bibinfo {title} {{Onset of
  spin-valley order and Stoner boundaries in twisted WSe$_2$}},\ }\href
  {https://doi.org/10.1103/pppy-tmlw} {\bibfield  {journal} {\bibinfo
  {journal} {Phys. Rev. B}\ }\textbf {\bibinfo {volume} {114}},\ \bibinfo
  {pages} {055109} (\bibinfo {year} {2026})}\BibitemShut {NoStop}%
\bibitem [{\citenamefont {Braun}\ \emph {et~al.}(2026)\citenamefont {Braun}
  \emph {et~al.}}]{braun2026}%
  \BibitemOpen
  \bibfield  {author} {\bibinfo {author} {\bibfnamefont {H.}~\bibnamefont
  {Braun}} \emph {et~al.},\ }\href@noop {} {\bibinfo {title} {{Pairing from
  repulsive interactions in twisted WSe$_2$ from functional renormalization}}}
  (\bibinfo {year} {2026}),\ \Eprint {https://arxiv.org/abs/2610.17222}
  {arXiv:2610.17222} \BibitemShut {NoStop}%
\bibitem [{\citenamefont {Xia}\ \emph {et~al.}(2026{\natexlab{b}})\citenamefont
  {Xia}, \citenamefont {Zhang}, \citenamefont {Han}, \citenamefont {Li},
  \citenamefont {Bauer}, \citenamefont {Watanabe}, \citenamefont {Taniguchi},
  \citenamefont {Zhao}, \citenamefont {Shan},\ and\ \citenamefont
  {Mak}}]{xia2026esm}%
  \BibitemOpen
  \bibfield  {author} {\bibinfo {author} {\bibfnamefont {Y.}~\bibnamefont
  {Xia}}, \bibinfo {author} {\bibfnamefont {Y.}~\bibnamefont {Zhang}}, \bibinfo
  {author} {\bibfnamefont {Z.}~\bibnamefont {Han}}, \bibinfo {author}
  {\bibfnamefont {H.}~\bibnamefont {Li}}, \bibinfo {author} {\bibfnamefont
  {B.}~\bibnamefont {Bauer}}, \bibinfo {author} {\bibfnamefont
  {K.}~\bibnamefont {Watanabe}}, \bibinfo {author} {\bibfnamefont
  {T.}~\bibnamefont {Taniguchi}}, \bibinfo {author} {\bibfnamefont
  {W.}~\bibnamefont {Zhao}}, \bibinfo {author} {\bibfnamefont {J.}~\bibnamefont
  {Shan}},\ and\ \bibinfo {author} {\bibfnamefont {K.~F.}\ \bibnamefont
  {Mak}},\ }\href@noop {} {\bibinfo {title} {{Extended strange metal and
  superconductivity in partially filled moir\'e Hubbard bands}}} (\bibinfo
  {year} {2026}{\natexlab{b}}),\ \Eprint {https://arxiv.org/abs/2610.22307}
  {arXiv:2610.22307} \BibitemShut {NoStop}%
\bibitem [{\citenamefont {Kohn}\ and\ \citenamefont
  {Luttinger}(1965)}]{kohn1965}%
  \BibitemOpen
  \bibfield  {author} {\bibinfo {author} {\bibfnamefont {W.}~\bibnamefont
  {Kohn}}\ and\ \bibinfo {author} {\bibfnamefont {J.~M.}\ \bibnamefont
  {Luttinger}},\ }\bibfield  {title} {\bibinfo {title} {{New mechanism for
  superconductivity}},\ }\href {https://doi.org/10.1103/physrevlett.15.524}
  {\bibfield  {journal} {\bibinfo  {journal} {Phys. Rev. Lett.}\ }\textbf
  {\bibinfo {volume} {15}},\ \bibinfo {pages} {524} (\bibinfo {year}
  {1965})}\BibitemShut {NoStop}%
\bibitem [{\citenamefont {Raghu}\ \emph {et~al.}(2010)\citenamefont {Raghu},
  \citenamefont {Kivelson},\ and\ \citenamefont {Scalapino}}]{raghu2010}%
  \BibitemOpen
  \bibfield  {author} {\bibinfo {author} {\bibfnamefont {S.}~\bibnamefont
  {Raghu}}, \bibinfo {author} {\bibfnamefont {S.~A.}\ \bibnamefont
  {Kivelson}},\ and\ \bibinfo {author} {\bibfnamefont {D.~J.}\ \bibnamefont
  {Scalapino}},\ }\bibfield  {title} {\bibinfo {title} {{Superconductivity in
  the repulsive Hubbard model: An asymptotically exact weak-coupling
  solution}},\ }\href {https://doi.org/10.1103/physrevb.81.224505} {\bibfield
  {journal} {\bibinfo  {journal} {Phys. Rev. B}\ }\textbf {\bibinfo {volume}
  {81}},\ \bibinfo {pages} {224505} (\bibinfo {year} {2010})}\BibitemShut
  {NoStop}%
\bibitem [{\citenamefont {Berk}\ and\ \citenamefont
  {Schrieffer}(1966)}]{berk1966}%
  \BibitemOpen
  \bibfield  {author} {\bibinfo {author} {\bibfnamefont {N.~F.}\ \bibnamefont
  {Berk}}\ and\ \bibinfo {author} {\bibfnamefont {J.~R.}\ \bibnamefont
  {Schrieffer}},\ }\bibfield  {title} {\bibinfo {title} {{Effect of
  ferromagnetic spin correlations on superconductivity}},\ }\href
  {https://doi.org/10.1103/physrevlett.17.433} {\bibfield  {journal} {\bibinfo
  {journal} {Phys. Rev. Lett.}\ }\textbf {\bibinfo {volume} {17}},\ \bibinfo
  {pages} {433} (\bibinfo {year} {1966})}\BibitemShut {NoStop}%
\bibitem [{\citenamefont {Scalapino}\ \emph {et~al.}(1986)\citenamefont
  {Scalapino}, \citenamefont {Loh},\ and\ \citenamefont
  {Hirsch}}]{scalapino1986}%
  \BibitemOpen
  \bibfield  {author} {\bibinfo {author} {\bibfnamefont {D.~J.}\ \bibnamefont
  {Scalapino}}, \bibinfo {author} {\bibfnamefont {E.}~\bibnamefont {Loh},
  \bibfnamefont {Jr.}},\ and\ \bibinfo {author} {\bibfnamefont {J.~E.}\
  \bibnamefont {Hirsch}},\ }\bibfield  {title} {\bibinfo {title} {{$d$-wave
  pairing near a spin-density-wave instability}},\ }\href
  {https://doi.org/10.1103/physrevb.34.8190} {\bibfield  {journal} {\bibinfo
  {journal} {Phys. Rev. B}\ }\textbf {\bibinfo {volume} {34}},\ \bibinfo
  {pages} {8190} (\bibinfo {year} {1986})}\BibitemShut {NoStop}%
\bibitem [{\citenamefont {Chubukov}(1993)}]{chubukov1993}%
  \BibitemOpen
  \bibfield  {author} {\bibinfo {author} {\bibfnamefont {A.~V.}\ \bibnamefont
  {Chubukov}},\ }\bibfield  {title} {\bibinfo {title} {{Kohn-Luttinger effect
  and the instability of a two-dimensional repulsive Fermi liquid at $T=0$}},\
  }\href {https://doi.org/10.1103/physrevb.48.1097} {\bibfield  {journal}
  {\bibinfo  {journal} {Phys. Rev. B}\ }\textbf {\bibinfo {volume} {48}},\
  \bibinfo {pages} {1097} (\bibinfo {year} {1993})}\BibitemShut {NoStop}%
\bibitem [{\citenamefont {Maiti}\ and\ \citenamefont
  {Chubukov}(2013)}]{maiti2013}%
  \BibitemOpen
  \bibfield  {author} {\bibinfo {author} {\bibfnamefont {S.}~\bibnamefont
  {Maiti}}\ and\ \bibinfo {author} {\bibfnamefont {A.~V.}\ \bibnamefont
  {Chubukov}},\ }\bibfield  {title} {\bibinfo {title} {{Superconductivity from
  repulsive interaction}},\ }\href {https://doi.org/10.1063/1.4818400}
  {\bibfield  {journal} {\bibinfo  {journal} {AIP Conf. Proc.}\ }\textbf
  {\bibinfo {volume} {1550}},\ \bibinfo {pages} {3} (\bibinfo {year}
  {2013})}\BibitemShut {NoStop}%
\bibitem [{\citenamefont {R{\o}mer}\ \emph {et~al.}(2015)\citenamefont
  {R{\o}mer} \emph {et~al.}}]{romer2015}%
  \BibitemOpen
  \bibfield  {author} {\bibinfo {author} {\bibfnamefont {A.~T.}\ \bibnamefont
  {R{\o}mer}} \emph {et~al.},\ }\bibfield  {title} {\bibinfo {title} {{Pairing
  symmetry of the one-band Hubbard model in the paramagnetic weak-coupling
  limit: A numerical RPA study}},\ }\href
  {https://doi.org/10.1103/physrevb.92.104505} {\bibfield  {journal} {\bibinfo
  {journal} {Phys. Rev. B}\ }\textbf {\bibinfo {volume} {92}},\ \bibinfo
  {pages} {104505} (\bibinfo {year} {2015})}\BibitemShut {NoStop}%
\bibitem [{\citenamefont {Scalapino}(2012)}]{scalapino2012}%
  \BibitemOpen
  \bibfield  {author} {\bibinfo {author} {\bibfnamefont {D.~J.}\ \bibnamefont
  {Scalapino}},\ }\bibfield  {title} {\bibinfo {title} {{A common thread: The
  pairing interaction for unconventional superconductors}},\ }\href
  {https://doi.org/10.1103/RevModPhys.84.1383} {\bibfield  {journal} {\bibinfo
  {journal} {Rev. Mod. Phys.}\ }\textbf {\bibinfo {volume} {84}},\ \bibinfo
  {pages} {1383} (\bibinfo {year} {2012})}\BibitemShut {NoStop}%
\bibitem [{sm()}]{sm}%
  \BibitemOpen
  \href@noop {} {}\bibinfo {note} {See Supplemental Material, which contains,
  as physical results, the analytic treatment of the geometric window, the
  pairing state and its relation to earlier work, the symmetries and
  approximations of the model, the dependence on $U$, the pocket-offset maps,
  and, for the moir\'e band, the removal of the saddle-point states, the
  superconducting region at large displacement field, the effects that can keep
  the saddle-point states from pairing with the experimental evidence on the
  van Hove singularity, a calculation with nonmagnetic disorder and a
  renormalization-group analysis at the van Hove singularity; and, as methods,
  the derivation of the vertex, the numerical solution, the reading of the
  experimental data and the checks of convergence}\BibitemShut {NoStop}%
\bibitem [{\citenamefont {Kanamori}(1963)}]{kanamori1963}%
  \BibitemOpen
  \bibfield  {author} {\bibinfo {author} {\bibfnamefont {J.}~\bibnamefont
  {Kanamori}},\ }\bibfield  {title} {\bibinfo {title} {{Electron correlation
  and ferromagnetism of transition metals}},\ }\href
  {https://doi.org/10.1143/ptp.30.275} {\bibfield  {journal} {\bibinfo
  {journal} {Prog. Theor. Phys.}\ }\textbf {\bibinfo {volume} {30}},\ \bibinfo
  {pages} {275} (\bibinfo {year} {1963})}\BibitemShut {NoStop}%
\bibitem [{\citenamefont {Kuroki}\ and\ \citenamefont
  {Arita}(2001)}]{kuroki2001}%
  \BibitemOpen
  \bibfield  {author} {\bibinfo {author} {\bibfnamefont {K.}~\bibnamefont
  {Kuroki}}\ and\ \bibinfo {author} {\bibfnamefont {R.}~\bibnamefont {Arita}},\
  }\bibfield  {title} {\bibinfo {title} {{Spin-triplet superconductivity in
  repulsive Hubbard models with disconnected Fermi surfaces: A case study on
  triangular and honeycomb lattices}},\ }\href
  {https://doi.org/10.1103/physrevb.63.174507} {\bibfield  {journal} {\bibinfo
  {journal} {Phys. Rev. B}\ }\textbf {\bibinfo {volume} {63}},\ \bibinfo
  {pages} {174507} (\bibinfo {year} {2001})}\BibitemShut {NoStop}%
\bibitem [{\citenamefont {Nandkishore}\ \emph {et~al.}(2014)\citenamefont
  {Nandkishore}, \citenamefont {Thomale},\ and\ \citenamefont
  {Chubukov}}]{nandkishore2014}%
  \BibitemOpen
  \bibfield  {author} {\bibinfo {author} {\bibfnamefont {R.}~\bibnamefont
  {Nandkishore}}, \bibinfo {author} {\bibfnamefont {R.}~\bibnamefont
  {Thomale}},\ and\ \bibinfo {author} {\bibfnamefont {A.~V.}\ \bibnamefont
  {Chubukov}},\ }\bibfield  {title} {\bibinfo {title} {{Superconductivity from
  weak repulsion in hexagonal lattice systems}},\ }\href
  {https://doi.org/10.1103/physrevb.89.144501} {\bibfield  {journal} {\bibinfo
  {journal} {Phys. Rev. B}\ }\textbf {\bibinfo {volume} {89}},\ \bibinfo
  {pages} {144501} (\bibinfo {year} {2014})}\BibitemShut {NoStop}%
\bibitem [{\citenamefont {Sigrist}\ and\ \citenamefont
  {Ueda}(1991)}]{sigrist1991}%
  \BibitemOpen
  \bibfield  {author} {\bibinfo {author} {\bibfnamefont {M.}~\bibnamefont
  {Sigrist}}\ and\ \bibinfo {author} {\bibfnamefont {K.}~\bibnamefont {Ueda}},\
  }\bibfield  {title} {\bibinfo {title} {{Phenomenological theory of
  unconventional superconductivity}},\ }\href
  {https://doi.org/10.1103/RevModPhys.63.239} {\bibfield  {journal} {\bibinfo
  {journal} {Rev. Mod. Phys.}\ }\textbf {\bibinfo {volume} {63}},\ \bibinfo
  {pages} {239} (\bibinfo {year} {1991})}\BibitemShut {NoStop}%
\bibitem [{\citenamefont {Nandkishore}\ \emph {et~al.}(2012)\citenamefont
  {Nandkishore}, \citenamefont {Levitov},\ and\ \citenamefont
  {Chubukov}}]{nandkishore2012}%
  \BibitemOpen
  \bibfield  {author} {\bibinfo {author} {\bibfnamefont {R.}~\bibnamefont
  {Nandkishore}}, \bibinfo {author} {\bibfnamefont {L.~S.}\ \bibnamefont
  {Levitov}},\ and\ \bibinfo {author} {\bibfnamefont {A.~V.}\ \bibnamefont
  {Chubukov}},\ }\bibfield  {title} {\bibinfo {title} {{Chiral
  superconductivity from repulsive interactions in doped graphene}},\ }\href
  {https://doi.org/10.1038/nphys2208} {\bibfield  {journal} {\bibinfo
  {journal} {Nat. Phys.}\ }\textbf {\bibinfo {volume} {8}},\ \bibinfo {pages}
  {158} (\bibinfo {year} {2012})}\BibitemShut {NoStop}%
\bibitem [{\citenamefont {Senthil}\ \emph {et~al.}(1999)\citenamefont
  {Senthil}, \citenamefont {Marston},\ and\ \citenamefont
  {Fisher}}]{senthil1999}%
  \BibitemOpen
  \bibfield  {author} {\bibinfo {author} {\bibfnamefont {T.}~\bibnamefont
  {Senthil}}, \bibinfo {author} {\bibfnamefont {J.~B.}\ \bibnamefont
  {Marston}},\ and\ \bibinfo {author} {\bibfnamefont {M.~P.~A.}\ \bibnamefont
  {Fisher}},\ }\bibfield  {title} {\bibinfo {title} {{Spin quantum Hall effect
  in unconventional superconductors}},\ }\href
  {https://doi.org/10.1103/PhysRevB.60.4245} {\bibfield  {journal} {\bibinfo
  {journal} {Phys. Rev. B}\ }\textbf {\bibinfo {volume} {60}},\ \bibinfo
  {pages} {4245} (\bibinfo {year} {1999})}\BibitemShut {NoStop}%
\bibitem [{\citenamefont {Moroz}\ \emph {et~al.}(2017)\citenamefont {Moroz},
  \citenamefont {Prem}, \citenamefont {Gurarie},\ and\ \citenamefont
  {Radzihovsky}}]{moroz2017}%
  \BibitemOpen
  \bibfield  {author} {\bibinfo {author} {\bibfnamefont {S.}~\bibnamefont
  {Moroz}}, \bibinfo {author} {\bibfnamefont {A.}~\bibnamefont {Prem}},
  \bibinfo {author} {\bibfnamefont {V.}~\bibnamefont {Gurarie}},\ and\ \bibinfo
  {author} {\bibfnamefont {L.}~\bibnamefont {Radzihovsky}},\ }\bibfield
  {title} {\bibinfo {title} {{Topological order, symmetry, and Hall response of
  two-dimensional spin-singlet superconductors}},\ }\href
  {https://doi.org/10.1103/PhysRevB.95.014508} {\bibfield  {journal} {\bibinfo
  {journal} {Phys. Rev. B}\ }\textbf {\bibinfo {volume} {95}},\ \bibinfo
  {pages} {014508} (\bibinfo {year} {2017})}\BibitemShut {NoStop}%
\bibitem [{\citenamefont {Schnyder}\ \emph {et~al.}(2008)\citenamefont
  {Schnyder}, \citenamefont {Ryu}, \citenamefont {Furusaki},\ and\
  \citenamefont {Ludwig}}]{schnyder2008}%
  \BibitemOpen
  \bibfield  {author} {\bibinfo {author} {\bibfnamefont {A.~P.}\ \bibnamefont
  {Schnyder}}, \bibinfo {author} {\bibfnamefont {S.}~\bibnamefont {Ryu}},
  \bibinfo {author} {\bibfnamefont {A.}~\bibnamefont {Furusaki}},\ and\
  \bibinfo {author} {\bibfnamefont {A.~W.~W.}\ \bibnamefont {Ludwig}},\
  }\bibfield  {title} {\bibinfo {title} {{Classification of topological
  insulators and superconductors in three spatial dimensions}},\ }\href
  {https://doi.org/10.1103/PhysRevB.78.195125} {\bibfield  {journal} {\bibinfo
  {journal} {Phys. Rev. B}\ }\textbf {\bibinfo {volume} {78}},\ \bibinfo
  {pages} {195125} (\bibinfo {year} {2008})}\BibitemShut {NoStop}%
\bibitem [{\citenamefont {Jeong}\ \emph {et~al.}(2026)\citenamefont {Jeong},
  \citenamefont {Watanabe}, \citenamefont {Taniguchi},\ and\ \citenamefont
  {Jang}}]{jeong2026}%
  \BibitemOpen
  \bibfield  {author} {\bibinfo {author} {\bibfnamefont {Y.}~\bibnamefont
  {Jeong}}, \bibinfo {author} {\bibfnamefont {K.}~\bibnamefont {Watanabe}},
  \bibinfo {author} {\bibfnamefont {T.}~\bibnamefont {Taniguchi}},\ and\
  \bibinfo {author} {\bibfnamefont {J.}~\bibnamefont {Jang}},\ }\href@noop {}
  {\bibinfo {title} {{Superconductivity near quarter and half filling of a
  strongly correlated triangular Hubbard band in twisted trilayer WSe$_2$}}}
  (\bibinfo {year} {2026}),\ \Eprint {https://arxiv.org/abs/2606.11495}
  {arXiv:2606.11495} \BibitemShut {NoStop}%
\bibitem [{\citenamefont {Van~Harlingen}(1995)}]{vanharlingen1995}%
  \BibitemOpen
  \bibfield  {author} {\bibinfo {author} {\bibfnamefont {D.~J.}\ \bibnamefont
  {Van~Harlingen}},\ }\bibfield  {title} {\bibinfo {title} {{Phase-sensitive
  tests of the symmetry of the pairing state in the high-temperature
  superconductors---Evidence for $d_{x^2-y^2}$ symmetry}},\ }\href
  {https://doi.org/10.1103/RevModPhys.67.515} {\bibfield  {journal} {\bibinfo
  {journal} {Rev. Mod. Phys.}\ }\textbf {\bibinfo {volume} {67}},\ \bibinfo
  {pages} {515} (\bibinfo {year} {1995})}\BibitemShut {NoStop}%
\bibitem [{\citenamefont {Tsuei}\ and\ \citenamefont
  {Kirtley}(2000)}]{tsuei2000}%
  \BibitemOpen
  \bibfield  {author} {\bibinfo {author} {\bibfnamefont {C.~C.}\ \bibnamefont
  {Tsuei}}\ and\ \bibinfo {author} {\bibfnamefont {J.~R.}\ \bibnamefont
  {Kirtley}},\ }\bibfield  {title} {\bibinfo {title} {{Pairing symmetry in
  cuprate superconductors}},\ }\href
  {https://doi.org/10.1103/RevModPhys.72.969} {\bibfield  {journal} {\bibinfo
  {journal} {Rev. Mod. Phys.}\ }\textbf {\bibinfo {volume} {72}},\ \bibinfo
  {pages} {969} (\bibinfo {year} {2000})}\BibitemShut {NoStop}%
\bibitem [{\citenamefont {Tanaka}\ \emph {et~al.}(2025)\citenamefont {Tanaka}
  \emph {et~al.}}]{tanaka2025}%
  \BibitemOpen
  \bibfield  {author} {\bibinfo {author} {\bibfnamefont {M.}~\bibnamefont
  {Tanaka}} \emph {et~al.},\ }\bibfield  {title} {\bibinfo {title} {{Superfluid
  stiffness of magic-angle twisted bilayer graphene}},\ }\href
  {https://doi.org/10.1038/s41586-024-08494-7} {\bibfield  {journal} {\bibinfo
  {journal} {Nature}\ }\textbf {\bibinfo {volume} {638}},\ \bibinfo {pages}
  {99} (\bibinfo {year} {2025})}\BibitemShut {NoStop}%
\bibitem [{\citenamefont {Banerjee}\ \emph {et~al.}(2025)\citenamefont
  {Banerjee} \emph {et~al.}}]{banerjee2025}%
  \BibitemOpen
  \bibfield  {author} {\bibinfo {author} {\bibfnamefont {A.}~\bibnamefont
  {Banerjee}} \emph {et~al.},\ }\bibfield  {title} {\bibinfo {title}
  {{Superfluid stiffness of twisted trilayer graphene superconductors}},\
  }\href {https://doi.org/10.1038/s41586-024-08444-3} {\bibfield  {journal}
  {\bibinfo  {journal} {Nature}\ }\textbf {\bibinfo {volume} {638}},\ \bibinfo
  {pages} {93} (\bibinfo {year} {2025})}\BibitemShut {NoStop}%
\bibitem [{\citenamefont {Read}\ and\ \citenamefont {Green}(2000)}]{read2000}%
  \BibitemOpen
  \bibfield  {author} {\bibinfo {author} {\bibfnamefont {N.}~\bibnamefont
  {Read}}\ and\ \bibinfo {author} {\bibfnamefont {D.}~\bibnamefont {Green}},\
  }\bibfield  {title} {\bibinfo {title} {{Paired states of fermions in two
  dimensions with breaking of parity and time-reversal symmetries and the
  fractional quantum Hall effect}},\ }\href
  {https://doi.org/10.1103/PhysRevB.61.10267} {\bibfield  {journal} {\bibinfo
  {journal} {Phys. Rev. B}\ }\textbf {\bibinfo {volume} {61}},\ \bibinfo
  {pages} {10267} (\bibinfo {year} {2000})}\BibitemShut {NoStop}%
\bibitem [{\citenamefont {Balatsky}\ \emph {et~al.}(2006)\citenamefont
  {Balatsky}, \citenamefont {Vekhter},\ and\ \citenamefont
  {Zhu}}]{balatsky2006}%
  \BibitemOpen
  \bibfield  {author} {\bibinfo {author} {\bibfnamefont {A.~V.}\ \bibnamefont
  {Balatsky}}, \bibinfo {author} {\bibfnamefont {I.}~\bibnamefont {Vekhter}},\
  and\ \bibinfo {author} {\bibfnamefont {J.-X.}\ \bibnamefont {Zhu}},\
  }\bibfield  {title} {\bibinfo {title} {{Impurity-induced states in
  conventional and unconventional superconductors}},\ }\href
  {https://doi.org/10.1103/RevModPhys.78.373} {\bibfield  {journal} {\bibinfo
  {journal} {Rev. Mod. Phys.}\ }\textbf {\bibinfo {volume} {78}},\ \bibinfo
  {pages} {373} (\bibinfo {year} {2006})}\BibitemShut {NoStop}%
\bibitem [{\citenamefont {Furukawa}\ \emph {et~al.}(1998)\citenamefont
  {Furukawa}, \citenamefont {Rice},\ and\ \citenamefont
  {Salmhofer}}]{furukawa1998}%
  \BibitemOpen
  \bibfield  {author} {\bibinfo {author} {\bibfnamefont {N.}~\bibnamefont
  {Furukawa}}, \bibinfo {author} {\bibfnamefont {T.~M.}\ \bibnamefont {Rice}},\
  and\ \bibinfo {author} {\bibfnamefont {M.}~\bibnamefont {Salmhofer}},\
  }\bibfield  {title} {\bibinfo {title} {{Truncation of a two-dimensional Fermi
  surface due to quasiparticle gap formation at the saddle points}},\ }\href
  {https://doi.org/10.1103/physrevlett.81.3195} {\bibfield  {journal} {\bibinfo
   {journal} {Phys. Rev. Lett.}\ }\textbf {\bibinfo {volume} {81}},\ \bibinfo
  {pages} {3195} (\bibinfo {year} {1998})}\BibitemShut {NoStop}%
\bibitem [{\citenamefont {Honerkamp}\ and\ \citenamefont
  {Salmhofer}(2001)}]{honerkamp2001}%
  \BibitemOpen
  \bibfield  {author} {\bibinfo {author} {\bibfnamefont {C.}~\bibnamefont
  {Honerkamp}}\ and\ \bibinfo {author} {\bibfnamefont {M.}~\bibnamefont
  {Salmhofer}},\ }\bibfield  {title} {\bibinfo {title} {{Magnetic and
  superconducting instabilities of the Hubbard model at the van Hove
  filling}},\ }\href {https://doi.org/10.1103/physrevlett.87.187004} {\bibfield
   {journal} {\bibinfo  {journal} {Phys. Rev. Lett.}\ }\textbf {\bibinfo
  {volume} {87}},\ \bibinfo {pages} {187004} (\bibinfo {year}
  {2001})}\BibitemShut {NoStop}%
\bibitem [{\citenamefont {Zhang}\ \emph {et~al.}(2020)\citenamefont {Zhang},
  \citenamefont {Wang}, \citenamefont {Watanabe}, \citenamefont {Taniguchi},
  \citenamefont {Ueno}, \citenamefont {Tutuc},\ and\ \citenamefont
  {LeRoy}}]{zhang2020}%
  \BibitemOpen
  \bibfield  {author} {\bibinfo {author} {\bibfnamefont {Z.}~\bibnamefont
  {Zhang}}, \bibinfo {author} {\bibfnamefont {Y.}~\bibnamefont {Wang}},
  \bibinfo {author} {\bibfnamefont {K.}~\bibnamefont {Watanabe}}, \bibinfo
  {author} {\bibfnamefont {T.}~\bibnamefont {Taniguchi}}, \bibinfo {author}
  {\bibfnamefont {K.}~\bibnamefont {Ueno}}, \bibinfo {author} {\bibfnamefont
  {E.}~\bibnamefont {Tutuc}},\ and\ \bibinfo {author} {\bibfnamefont {B.~J.}\
  \bibnamefont {LeRoy}},\ }\bibfield  {title} {\bibinfo {title} {{Flat bands in
  twisted bilayer transition metal dichalcogenides}},\ }\href
  {https://doi.org/10.1038/s41567-020-0958-x} {\bibfield  {journal} {\bibinfo
  {journal} {Nat. Phys.}\ }\textbf {\bibinfo {volume} {16}},\ \bibinfo {pages}
  {1093} (\bibinfo {year} {2020})}\BibitemShut {NoStop}%
\bibitem [{\citenamefont {Thompson}\ \emph {et~al.}(2025)\citenamefont
  {Thompson} \emph {et~al.}}]{thompson2025}%
  \BibitemOpen
  \bibfield  {author} {\bibinfo {author} {\bibfnamefont {E.}~\bibnamefont
  {Thompson}} \emph {et~al.},\ }\bibfield  {title} {\bibinfo {title}
  {{Microscopic signatures of topology in twisted MoTe$_2$}},\ }\href
  {https://doi.org/10.1038/s41567-025-02877-x} {\bibfield  {journal} {\bibinfo
  {journal} {Nat. Phys.}\ }\textbf {\bibinfo {volume} {21}},\ \bibinfo {pages}
  {1224} (\bibinfo {year} {2025})}\BibitemShut {NoStop}%
\bibitem [{\citenamefont {Black-Schaffer}\ and\ \citenamefont
  {Honerkamp}(2014)}]{blackschaffer2014}%
  \BibitemOpen
  \bibfield  {author} {\bibinfo {author} {\bibfnamefont {A.~M.}\ \bibnamefont
  {Black-Schaffer}}\ and\ \bibinfo {author} {\bibfnamefont {C.}~\bibnamefont
  {Honerkamp}},\ }\bibfield  {title} {\bibinfo {title} {{Chiral $d$-wave
  superconductivity in doped graphene}},\ }\href
  {https://doi.org/10.1088/0953-8984/26/42/423201} {\bibfield  {journal}
  {\bibinfo  {journal} {J. Phys.: Condens. Matter}\ }\textbf {\bibinfo {volume}
  {26}},\ \bibinfo {pages} {423201} (\bibinfo {year} {2014})}\BibitemShut
  {NoStop}%
\bibitem [{\citenamefont {Volovik}(1997)}]{volovik1997}%
  \BibitemOpen
  \bibfield  {author} {\bibinfo {author} {\bibfnamefont {G.~E.}\ \bibnamefont
  {Volovik}},\ }\bibfield  {title} {\bibinfo {title} {{On edge states in
  superconductors with time inversion symmetry breaking}},\ }\href
  {https://doi.org/10.1134/1.567563} {\bibfield  {journal} {\bibinfo  {journal}
  {JETP Lett.}\ }\textbf {\bibinfo {volume} {66}},\ \bibinfo {pages} {522}
  (\bibinfo {year} {1997})}\BibitemShut {NoStop}%
\bibitem [{\citenamefont {Gruzberg}\ \emph {et~al.}(1999)\citenamefont
  {Gruzberg}, \citenamefont {Ludwig},\ and\ \citenamefont
  {Read}}]{gruzberg1999}%
  \BibitemOpen
  \bibfield  {author} {\bibinfo {author} {\bibfnamefont {I.~A.}\ \bibnamefont
  {Gruzberg}}, \bibinfo {author} {\bibfnamefont {A.~W.~W.}\ \bibnamefont
  {Ludwig}},\ and\ \bibinfo {author} {\bibfnamefont {N.}~\bibnamefont {Read}},\
  }\bibfield  {title} {\bibinfo {title} {{Exact exponents for the spin quantum
  Hall transition}},\ }\href {https://doi.org/10.1103/PhysRevLett.82.4524}
  {\bibfield  {journal} {\bibinfo  {journal} {Phys. Rev. Lett.}\ }\textbf
  {\bibinfo {volume} {82}},\ \bibinfo {pages} {4524} (\bibinfo {year}
  {1999})}\BibitemShut {NoStop}%
\bibitem [{\citenamefont {Kallin}\ and\ \citenamefont
  {Berlinsky}(2016)}]{kallin2016}%
  \BibitemOpen
  \bibfield  {author} {\bibinfo {author} {\bibfnamefont {C.}~\bibnamefont
  {Kallin}}\ and\ \bibinfo {author} {\bibfnamefont {J.}~\bibnamefont
  {Berlinsky}},\ }\bibfield  {title} {\bibinfo {title} {{Chiral
  superconductors}},\ }\href {https://doi.org/10.1088/0034-4885/79/5/054502}
  {\bibfield  {journal} {\bibinfo  {journal} {Rep. Prog. Phys.}\ }\textbf
  {\bibinfo {volume} {79}},\ \bibinfo {pages} {054502} (\bibinfo {year}
  {2016})}\BibitemShut {NoStop}%
\bibitem [{\citenamefont {Ando}\ \emph {et~al.}(1982)\citenamefont {Ando},
  \citenamefont {Fowler},\ and\ \citenamefont {Stern}}]{ando1982}%
  \BibitemOpen
  \bibfield  {author} {\bibinfo {author} {\bibfnamefont {T.}~\bibnamefont
  {Ando}}, \bibinfo {author} {\bibfnamefont {A.~B.}\ \bibnamefont {Fowler}},\
  and\ \bibinfo {author} {\bibfnamefont {F.}~\bibnamefont {Stern}},\ }\bibfield
   {title} {\bibinfo {title} {{Electronic properties of two-dimensional
  systems}},\ }\href {https://doi.org/10.1103/revmodphys.54.437} {\bibfield
  {journal} {\bibinfo  {journal} {Rev. Mod. Phys.}\ }\textbf {\bibinfo {volume}
  {54}},\ \bibinfo {pages} {437} (\bibinfo {year} {1982})}\BibitemShut
  {NoStop}%
\bibitem [{\citenamefont {Bi}\ \emph {et~al.}(2019)\citenamefont {Bi},
  \citenamefont {Yuan},\ and\ \citenamefont {Fu}}]{bi2019}%
  \BibitemOpen
  \bibfield  {author} {\bibinfo {author} {\bibfnamefont {Z.}~\bibnamefont
  {Bi}}, \bibinfo {author} {\bibfnamefont {N.~F.~Q.}\ \bibnamefont {Yuan}},\
  and\ \bibinfo {author} {\bibfnamefont {L.}~\bibnamefont {Fu}},\ }\bibfield
  {title} {\bibinfo {title} {{Designing flat bands by strain}},\ }\href
  {https://doi.org/10.1103/physrevb.100.035448} {\bibfield  {journal} {\bibinfo
   {journal} {Phys. Rev. B}\ }\textbf {\bibinfo {volume} {100}},\ \bibinfo
  {pages} {035448} (\bibinfo {year} {2019})}\BibitemShut {NoStop}%
\bibitem [{\citenamefont {Fang}\ \emph {et~al.}(2018)\citenamefont {Fang},
  \citenamefont {Carr}, \citenamefont {Cazalilla},\ and\ \citenamefont
  {Kaxiras}}]{fang2018}%
  \BibitemOpen
  \bibfield  {author} {\bibinfo {author} {\bibfnamefont {S.}~\bibnamefont
  {Fang}}, \bibinfo {author} {\bibfnamefont {S.}~\bibnamefont {Carr}}, \bibinfo
  {author} {\bibfnamefont {M.~A.}\ \bibnamefont {Cazalilla}},\ and\ \bibinfo
  {author} {\bibfnamefont {E.}~\bibnamefont {Kaxiras}},\ }\bibfield  {title}
  {\bibinfo {title} {{Electronic structure theory of strained two-dimensional
  materials with hexagonal symmetry}},\ }\href
  {https://doi.org/10.1103/physrevb.98.075106} {\bibfield  {journal} {\bibinfo
  {journal} {Phys. Rev. B}\ }\textbf {\bibinfo {volume} {98}},\ \bibinfo
  {pages} {075106} (\bibinfo {year} {2018})}\BibitemShut {NoStop}%
\bibitem [{\citenamefont {Anderson}(1959)}]{anderson1959}%
  \BibitemOpen
  \bibfield  {author} {\bibinfo {author} {\bibfnamefont {P.~W.}\ \bibnamefont
  {Anderson}},\ }\bibfield  {title} {\bibinfo {title} {{Theory of dirty
  superconductors}},\ }\href {https://doi.org/10.1016/0022-3697(59)90036-8}
  {\bibfield  {journal} {\bibinfo  {journal} {J. Phys. Chem. Solids}\ }\textbf
  {\bibinfo {volume} {11}},\ \bibinfo {pages} {26} (\bibinfo {year}
  {1959})}\BibitemShut {NoStop}%
\bibitem [{\citenamefont {Abrikosov}\ and\ \citenamefont
  {Gor'kov}(1960)}]{ag1960}%
  \BibitemOpen
  \bibfield  {author} {\bibinfo {author} {\bibfnamefont {A.~A.}\ \bibnamefont
  {Abrikosov}}\ and\ \bibinfo {author} {\bibfnamefont {L.~P.}\ \bibnamefont
  {Gor'kov}},\ }\bibfield  {title} {\bibinfo {title} {{Contribution to the
  theory of superconducting alloys with paramagnetic impurities}},\ }\href@noop
  {} {\bibfield  {journal} {\bibinfo  {journal} {Zh. Eksp. Teor. Fiz.}\
  }\textbf {\bibinfo {volume} {39}},\ \bibinfo {pages} {1781} (\bibinfo {year}
  {1960})},\ \bibinfo {note} {[Sov. Phys. JETP \textbf{12}, 1243
  (1961)]}\BibitemShut {NoStop}%
\end{thebibliography}%
\let\addcontentsline\savedaddcontentsline

\onecolumngrid
\vspace{0.5em}
\begin{center}\textbf{End Matter}\end{center}
\vspace{0.2em}
\twocolumngrid

\begin{figure}[!h]
\includegraphics[width=\columnwidth]{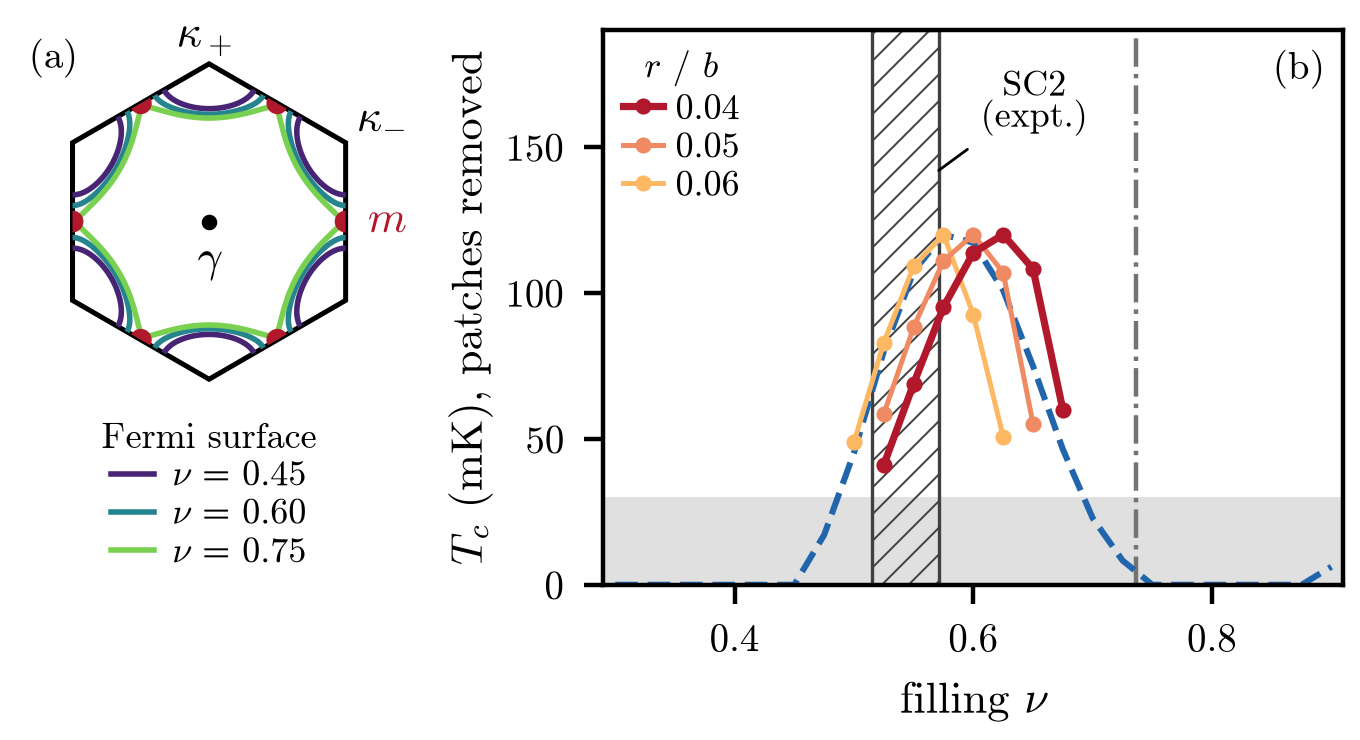}
\caption{Removal of the saddle-point states in the continuum-model band of $3.5^\circ$ t\WSe\ at zero displacement field.
(a) Brillouin zone of valley $K$ with the Fermi surfaces at three fillings and the patches of radius $r=0.04\,b$ around the saddle points $m$ (red).
(b) Transition temperature with the patches removed for three radii, with $U$ chosen such that the maximum is 120\,mK ($U=6.29$, 6.57 and 6.92\,meV; computed down to 30\,mK), and that of the two-pocket model [dashed; Fig.~\ref{fig:result}(d)].
Dash-dotted: vHS; hatched band and shading as in Fig.~\ref{fig:result}(d).}
\label{fig:moire_radii}
\end{figure}

\emph{Appendix A: Moir\'e band and van Hove singularity.}---Figures~\ref{fig:moire_lambda} and \ref{fig:moire_radii} show the solution of Eqs.~\eqref{eq:vertex} and \eqref{eq:gap} for the topmost valence band of the continuum model at $\theta=3.5^\circ$ and zero displacement field.
Its pockets merge at the saddle points $m$ [Fig.~\ref{fig:moire_radii}(a)], which gives the vHS at $\nu=0.74$ ($\nu\approx0.78$ in the experiment).
At 1\,K and above the singlet eigenvalue has the dome of the two-pocket model, with its maximum at $\nu\approx0.6$ [Fig.~\ref{fig:moire_lambda}(a)].
On cooling a peak grows at the vHS and overtakes the dome: with $U$ adjusted to give 120\,mK at $\nu=0.55$, $\Tc$ rises monotonically with filling to about 0.8\,K next to the vHS (SM~\cite{sm}).

The dome and the peak come from different parts of the Brillouin zone.
To show this we discard every diagram of the gap equation in which a fermion line carries a momentum within a distance $r$ of a saddle point.
That is, we omit these states from the momentum sum of Eq.~\eqref{eq:gap} and as intermediate states of the susceptibility, where a particle-hole term is dropped if either of its two states is among them (SM~\cite{sm}).
The chemical potential is that of the full band.
We denote the largest eigenvalue obtained in this way by $\lambda_0$.

Patches of radius $r=0.04\,b$, less than 2\,\% of the zone, suffice to remove the peak [Fig.~\ref{fig:moire_lambda}(b)].
What remains is the dome: $\lambda_0$ has its maximum at $\nu\approx0.6$ at every temperature and interaction strength we studied (SM~\cite{sm}).
The full band shows the same separation in its own gap.
At 120\,mK, between 70 and 90\,\% of the weight $P_{\bk}\Delta_{\bk}^2$ of its leading gap lies within the patches next to the vHS, against 6\,\% at the maximum of the dome (SM~\cite{sm}).
The dome thus resides on the pockets, and the peak on a small neighborhood of the saddle points.
With the patches removed, and $U$ chosen such that the largest $\Tc$ is again 120\,mK, superconductivity occupies $0.53\lesssim\nu\lesssim0.68$ [Fig.~\ref{fig:moire_radii}(b)].

The radius $r$ is a free parameter.
From $r=0.04\,b$, below which part of the peak survives at low temperature, to $0.06\,b$, where the patches begin to cut into the Fermi surface at the fillings of the dome, the maximum of $\lambda_0$ stays at $\nu=0.55$--$0.63$, whereas its magnitude and the high-filling edge of the dome depend on $r$ [Fig.~\ref{fig:moire_radii}(b); SM~\cite{sm}].

Is it legitimate to discount the saddle-point states?
Within the calculation they pair best, but the calculation assumes that pairing is the only instability of a paramagnetic metal with an ideal band, and at the vHS this is least safe.
The peak of Fig.~\ref{fig:moire_lambda}(a) comes from the saddle-point states alone, a small part of the zone, and several effects can prevent these states from pairing (SM~\cite{sm}).

One is a competing order.
At a vHS the tendencies toward pairing and toward particle-hole order grow together and influence each other, which requires a different calculation, such as a renormalization-group treatment~\cite{furukawa1998,honerkamp2001,nandkishore2012,hsu2021}, and is beyond the vertex used here; this vertex approaches a Stoner instability at the vHS.
Using realistic band parameters and a contact interaction, we perform a patch renormalization-group analysis of the saddle points and identify valley polarization as the leading instability (SM~\cite{sm}).
An accidental SU(2) symmetry emerges at zero displacement field due to the contact approximation, yet the same valley-polarized fixed point is recovered once weak SU(2) symmetry breaking is introduced.
In the experiment a non-superconducting symmetry-breaking state forms at the vHS below about 150\,mK; its nature is not yet established, though the response to a small magnetic field is strong there~\cite{xia2026esm}.

Another is heterostrain, which at the few tenths of a percent found by tunneling microscopy in twisted WSe$_2$ and MoTe$_2$~\cite{zhang2020,thompson2025} splits the saddle points by about 1\,meV; the peak is then absent unless the strain direction leaves two of them degenerate (SM~\cite{sm}).
Disorder acts in the same direction without displacing the saddle points: for weak impurities the scattering rate follows the density of states, and since the gap changes sign it breaks pairs, most strongly at the vHS.
With such a rate in the calculation the interaction needed for pairing rises two to three times as much at the vHS as on the dome, and beyond a certain rate, roughly comparable to our estimate for the devices of Ref.~\cite{xia2026esm}, the peak is gone and a dome remains (SM~\cite{sm}).

The removal of the saddle-point states is not a model of any of these effects; it represents what they have in common, the loss of the saddle-point states for pairing, and shows that the dome does not rely on them: it remains at the same filling when they are removed.
The main open question is therefore what happens at the vHS, which also decides the range between it and the dome (SM~\cite{sm}).
Further experiments can address it: a valley-polarized state at $\nu\approx0.78$ would show magnetic hysteresis or an anomalous Hall effect, strain would split the resistive feature of the vHS into as many as three, and if disorder removes the peak, cleaner devices would superconduct at the vHS as well (SM~\cite{sm}).

\begin{figure}[t]
\includegraphics[width=\columnwidth]{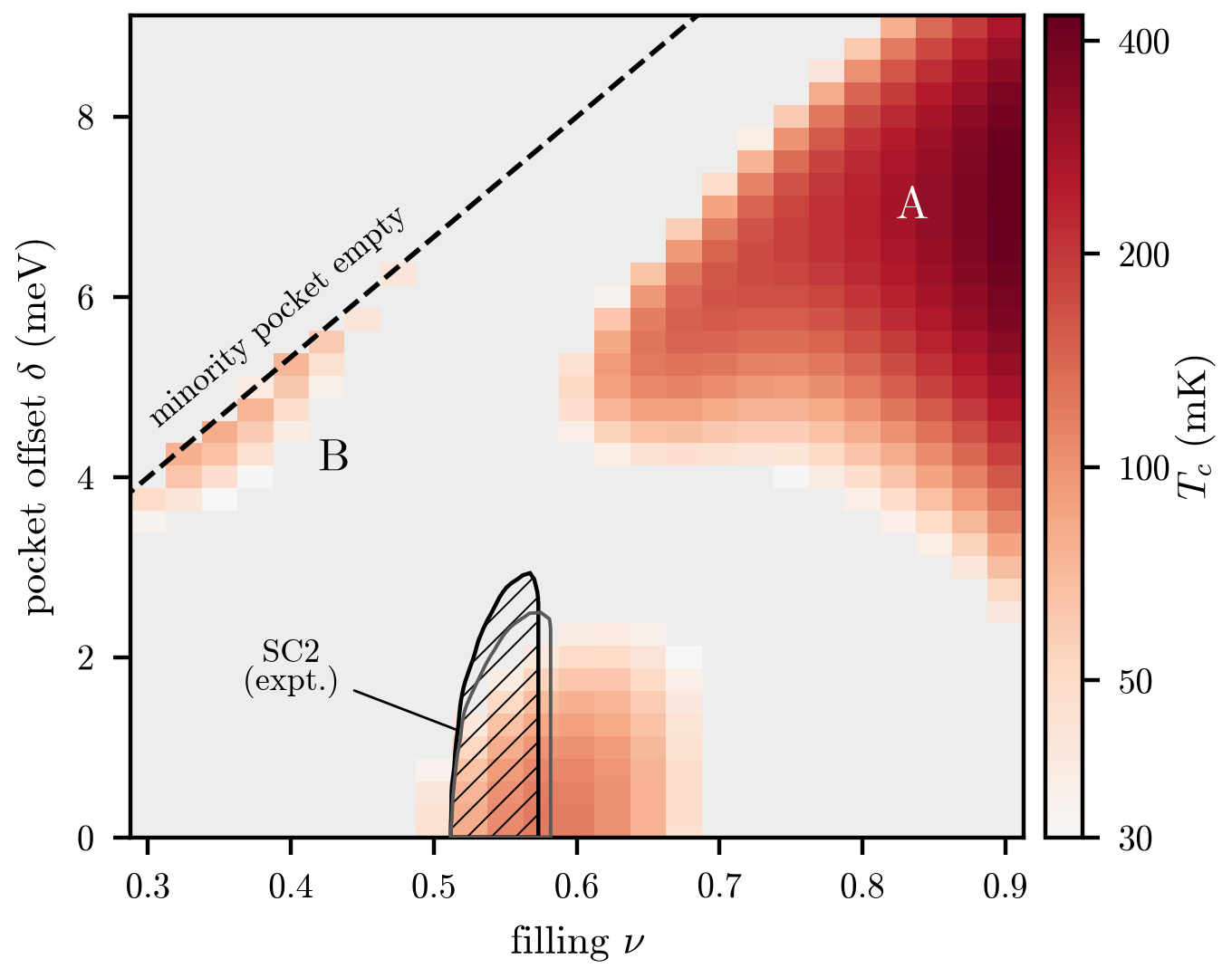}
\caption{$\Tc$ of the two-pocket model against filling and pocket offset over the whole range of the calculation, on a logarithmic color scale (light gray: no superconductivity above 30\,mK); Fig.~\ref{fig:result}(e) shows the part around the superconducting region at small offsets.
The minority pocket is empty above the dashed line.
A and B: the two further superconducting regions.
Hatched and gray outline: SC2 as in Fig.~\ref{fig:result}(e).}
\label{fig:offset_tc}
\end{figure}

\emph{Appendix B: Regions A and B.}---Beyond the superconducting region at small offsets, the model superconducts in two further regions, marked A and B in Fig.~\ref{fig:offset_tc}.
Region A, at $\nu\gtrsim0.6$, continues beyond the range shown, reaches a higher $\Tc$ than the dome, and is also found in the moir\'e band (SM~\cite{sm}).
Its origin differs from that of the dome: in region A the model is close to an intervalley order, with $U\chi_\perp=0.82$--$0.89$, and the vertex of Eq.~\eqref{eq:vertex} grows as $1/(1-U\chi_\perp)$.
Its gap differs as well: on the dome it is predominantly the $d$-wave valley singlet, also at nonzero offset, whereas in region A the singlet and triplet parts are of comparable weight and the gap on the minority pocket acquires a $p$-wave form, with two sign changes (SM~\cite{sm}).
The two states belong to the same representation of the point group and are not distinguished by symmetry.
Their chiral combinations, however, have different Chern numbers in the two-pocket model: 4 on the dome and 1 over most of region A (SM~\cite{sm}).
We do not read the $\Tc$ of region A as a prediction: the vertex is least reliable this close to an instability, and the form factors neglected here would weaken the coupling between the pockets, which at these offsets lie predominantly on opposite layers (SM~\cite{sm}).
In the devices this part of the phase diagram holds the Mott insulator at $\nu=1$ and the doped Mott insulator around it~\cite{xia2026esm}.
The superconductor at the border of these states, near $\nu=1$, lies outside region A in our maps, but pairing of the same origin, by intervalley fluctuations, has been proposed for it~\cite{qin2025,braun2026}.

Region B is a narrow strip below the line on which the minority pocket empties; in the devices it coincides, at least in part, with the Wigner--Mott insulators found at these fillings~\cite{xia2026esm}.
Over most of both regions, therefore, the paramagnetic two-pocket metal assumed here is not realized in the experiment.
In the $3.4^\circ$ device, where a ferromagnetic insulator occupies $\nu=1/2$ at small fields, SC2 appears only at finite displacement field~\cite{xia2026esm}, in two regions that lie just below region A in filling in the map of Fig.~\ref{fig:offset_tc}, where the model is close to pairing but does not superconduct (SM~\cite{sm}). 

\clearpage
\onecolumngrid
\begin{center}
\textbf{\large Supplemental Material: Fermi-pocket geometry and spin-fluctuation superconductivity in twisted bilayer WSe$_2$}
\end{center}
\setcounter{equation}{0}\setcounter{figure}{0}\setcounter{table}{0}\setcounter{section}{0}
\renewcommand{\theequation}{S\arabic{equation}}\renewcommand{\thefigure}{S\arabic{figure}}\renewcommand{\thetable}{S\arabic{table}}
\renewcommand{\thesection}{S\arabic{section}}
\setcounter{secnumdepth}{2}
\makeatletter\renewcommand{\theHequation}{S\arabic{equation}}\renewcommand{\theHfigure}{S\arabic{figure}}\renewcommand{\theHsection}{S\arabic{section}}\makeatother

\makeatletter
\providecommand{\toclevel@smpart}{0}
\def\l@smpart#1#2{%
 \addpenalty{\@secpenalty}\addvspace{1.6em plus\p@}%
 \@ifundefined{smtoc@section}{\let\smtoc@section\tocleft@section}{}%
 \def\tocleft@{1.5em}%
 \edef\tocleft@section{\the\dimexpr\smtoc@section+1.5em\relax}%
 \begingroup
  \set@tocdim@pagenum\@tempboxa{#2}%
  \parindent\z@
  \rightskip\tocleft@pagenum plus 1fil\relax
  \skip@\parfillskip\parfillskip\z@
  \bfseries
  \leavevmode\ignorespaces#1\unskip\nobreak\hskip\skip@
  \hb@xt@\rightskip{\hfil\unhbox\@tempboxa}\hskip-\rightskip\hskip\z@skip
  \par\nobreak
 \endgroup
}
\begingroup
\let\l@subsection\@gobbletwo
\tableofcontents
\endgroup
\makeatother

\providecommand{\smpart}[1]{\bigskip\begin{center}\textbf{\large #1}\end{center}\addcontentsline{toc}{smpart}{#1}\medskip}

\section{Overview}
\label{sec:overview}

The Supplemental Material has two parts.
Part~I (Secs.~\ref{sec:window}--\ref{sec:trilayer}) contains the physical results and arguments behind the statements of the main text.
Part~II (Secs.~\ref{sec:model}--\ref{sec:disordermethod}) contains the definitions, the numerical methods and the checks of convergence.
Part~I can be read with the definitions of the main text alone.

The results of Part~I are the following.
\begin{itemize}
\item The dome follows from the size of the pockets relative to the reciprocal lattice. A construction on the Fermi surface gives a window of fillings, $0.41<\nu<0.63$, that contains its onset and its maximum, and the dome is not caused by the approach to a Stoner instability (Sec.~\ref{sec:window}).
\item The leading gap is a valley-singlet doublet with four sign changes around each pocket, and below $\Tc$ its chiral combination has the lowest free energy. A valley-triplet gap leads only at low filling, as in earlier work on lattice models, and the singlet has its maximum at the same filling already at second order in $U$ (Sec.~\ref{sec:state}).
\item The model has more symmetry than the material; Sec.~\ref{sec:limits} states what this implies for the gap.
\item The interaction strength sets the height of the dome and not its position (Sec.~\ref{sec:U}).
\item A pocket offset suppresses the dome from the low-filling side (Sec.~\ref{sec:offset}).
\item In the moir\'e band the dome resides on the pockets and the peak at the vHS on the saddle-point states (Sec.~\ref{sec:patch}).
\item Several effects can weaken the pairing at the vHS (Sec.~\ref{sec:fates}). Disorder is treated quantitatively in Sec.~\ref{sec:disorder}, and the competition between pairing and other orders in Sec.~\ref{sec:rg}.
\item At larger pocket offsets the two-pocket model superconducts in two further regions. The larger one, region A, is also found in the moir\'e band and lies next to an intervalley instability (Sec.~\ref{sec:regionA}).
\item The band of twisted trilayer \WSe\ has the same dome at the displacement field at which its two pockets are degenerate; at other fields it agrees less well with the experiment (Sec.~\ref{sec:trilayer}).
\end{itemize}

Part~I uses five quantities that are defined in Part~II: the interactions $V_{\rm s}$ and $V_{\rm t}$ of valley-singlet and valley-triplet gaps [Eq.~\eqref{eq:VsVt}], the Stoner factor $S$ [Eq.~\eqref{eq:stoner}], the valley-singlet weight $w_{\rm s}$ of a gap [Eq.~\eqref{eq:ws}], the interaction strength $U^\ast=6.66$\,meV at which the largest singlet eigenvalue of the two-pocket model equals one at 120\,mK (Sec.~\ref{sec:methods}), and the eigenvalue $\lambda_0$ of the moir\'e band with the saddle-point states removed [Eq.~\eqref{eq:patch}].

\smpart{Part I: Results and physical arguments}

\section{The geometric window}
\label{sec:window}

The main text places the onset and the maximum of the dome in a window of fillings, $0.41<\nu<0.63$, that follows from the size of the pockets alone.
This section derives the window, compares it with the numerical solution, and shows that the dome is not caused by the approach to the Stoner instability.
Throughout, the pocket offset is $\delta=0$, so that both pockets have the same radius $\kF$.

\subsection{The two momentum transfers and their rings}

A pair can reach the point $\bk$ of a pocket from a point $\bk'$ of the same pocket, with the momentum transfer $\bk-\bk'$, or from a point of the other pocket of the valley.
Since $\bk\to-\bk$ exchanges the two pockets, we write the points of the other pocket as $-\bk'$, with $\bk'$ on the first; the transfer is then $\bk-(-\bk')=\bk+\bk'$.
A valley-singlet gap has the same value at $\bk'$ and $-\bk'$, so that the two transfers count equally.
The gap equation of the singlet, Eq.~\eqref{eq:gap} with the interaction $V_{\rm s}$ of Eq.~\eqref{eq:VsVt}, can therefore be written with the momenta of one pocket alone,
\begin{equation}
\lambda\,\Delta(\bk)=-\frac1N{\sum_{\bk'}}'\Big[V_{\rm s}(\bk-\bk')+V_{\rm s}(\bk+\bk')\Big]P_{\bk'}\,\Delta(\bk'),
\label{eq:gap_pocket}
\end{equation}
where the primed sum runs over the half of the Brillouin zone around $\kap_-$; the other half is its image under $\bk'\to-\bk'$, and $P_{-\bk'}=P_{\bk'}$ at $\delta=0$.

\begin{figure}[t]
\includegraphics[width=\textwidth]{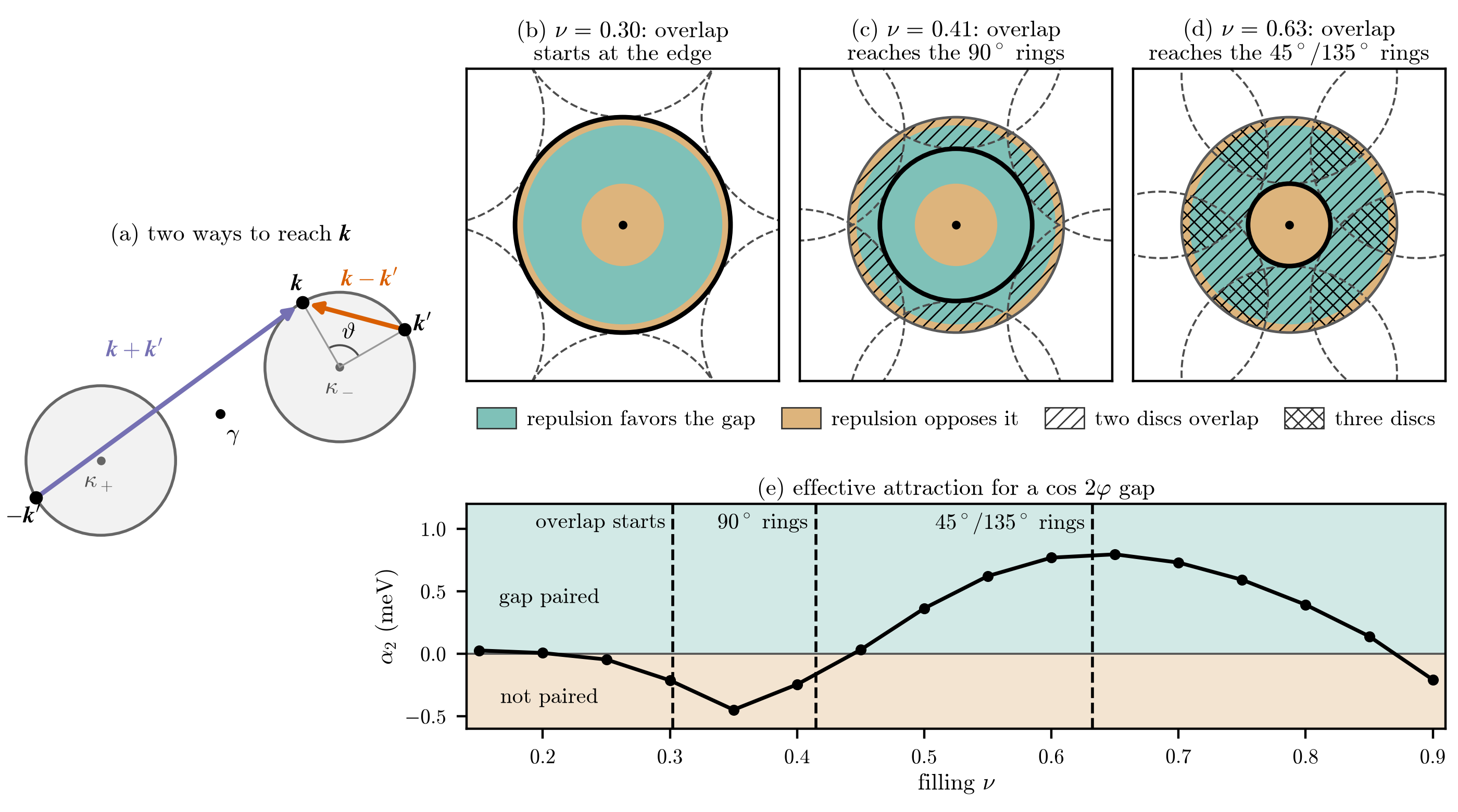}
\caption{Origin of the window.
(a) A pair reaches the point $\bk$ of the pocket at $\kap_-$ from $\bk'$ on the same pocket or from $-\bk'$ on the pocket at $\kap_+$ (schematic).
The two transfers lie at the distances $2\kF\sin(\vartheta/2)$ from $\gamma$ and $2\kF\cos(\vartheta/2)$ from $\kap_+$, the centers of two discs of $\chi$.
(b)--(d) One of these discs (solid gray circle, radius $2\kF$, drawn at the same size in each panel) and its neighbors (dashed) at three fillings.
Teal: a repulsion at this transfer favors the $d$-wave gap ($\cos2\vartheta<0$), most strongly at $\vartheta=90^\circ$; brown: it opposes the gap.
The colors are the same for the discs at $\gamma$ and at $\kap_+$.
Hatched: overlap of two discs (single lines) and of three (crossed lines), where $\chi$ and with it the repulsion are enhanced.
Black circle: the ring that the overlap has just reached; in (c) it is the ring of $\vartheta=90^\circ$, the red circles of Fig.~\ref{fig:mechanism}(b).
The brown band at the edge of the disc is narrow but contains a quarter of all angles $\vartheta$, which is why the gap is not yet favored when the overlap first enters the teal area.
(e) Effective attraction $\alpha_2$ for a $\cos2\varphi$ gap, Eq.~\eqref{eq:alpha2}, at $U=6$\,meV and 120\,mK; the gap is paired where $\alpha_2>0$.
Dashed lines: the three fillings of (b)--(d), labeled by what the overlap reaches there.}
\label{fig:transfer_sketch}
\end{figure}

The lengths of the transfers depend only on the angle $\vartheta$ between $\bk$ and $\bk'$ on the pocket [Fig.~\ref{fig:transfer_sketch}(a)].
The first lies at the distance $2\kF\sin(\vartheta/2)$ from $\gamma$.
The second, the sum of two momenta near $\kap_-$, lies near $2\kap_-=\kap_+$, at the distance $2\kF\cos(\vartheta/2)$ from it.
Both $\gamma$ and $\kap_+$ are centers of discs of $\chi$.

As the two points go around the pocket at fixed $\vartheta$, each transfer moves on a circle around its disc center, which we call a ring.
Half of the interaction in Eq.~\eqref{eq:gap_pocket}, averaged over the two rings, is
\begin{equation}
\bar V(\vartheta)=\frac12\int_0^{2\pi}\frac{d\varphi}{2\pi}\Big[V_{\rm s}(\bk-\bk')+V_{\rm s}(\bk+\bk')\Big],
\label{eq:Vbar}
\end{equation}
where $\bk$ and $\bk'$ are the points of the pocket at the angles $\varphi$ and $\varphi+\vartheta$.
Figure~\ref{fig:mechanism}(d) shows $\bar V(\vartheta)$ relative to its average over $\vartheta$ at $\nu=0.6$.

\subsection{The window of fillings}

Which angles favor the $d$-wave gap?
In the gap equation the gap at one point of the pocket is the sum of the gap at all other points, each multiplied by minus the interaction that connects the two points.
A repulsion therefore supports a gap that has opposite signs at the two points, and opposes one that has equal signs.
For a gap $\propto\cos2\varphi$, with $\varphi$ the angle on the pocket, the contributions of all angles $\vartheta$ add up to the effective attraction
\begin{equation}
\alpha_2=-\int_0^{2\pi}\frac{d\vartheta}{2\pi}\cos2\vartheta\,\bar V(\vartheta),
\label{eq:alpha2}
\end{equation}
and the gap is paired if $\alpha_2>0$.
The factor $\cos2\vartheta$ measures whether the gap has equal or opposite signs at two points separated by $\vartheta$, on average over the pocket.
It is negative between $45^\circ$ and $135^\circ$: repulsion at these angles favors the gap, and repulsion at all other angles opposes it.
A repulsion that is the same at all angles has no effect; only its variation with $\vartheta$ matters.

The repulsion is enhanced where the discs of $\chi$ overlap.
The discs have the radius $2\kF$ and their centers are a distance $a$ apart, so that a neighboring disc comes as close as $a-2\kF$ to the center of a given disc.
The overlap therefore reaches a ring if the radius of the ring is larger than
\begin{equation}
a-2\kF,\qquad\text{with}\quad\frac{2\kF}{a}=\Big(\frac{3\sqrt3\,\nu}{2\pi}\Big)^{1/2}.
\label{eq:threshold}
\end{equation}
As the pockets grow this distance shrinks, and the overlap sweeps inward across the rings [Figs.~\ref{fig:transfer_sketch}(b)--(d)].
\begin{itemize}
\item At $\nu=0.30$ it starts at the edges of the discs, radius $2\kF$. These are the rings of $\vartheta=180^\circ$ (within the pocket) and $\vartheta=0^\circ$ (to the other pocket), and the added repulsion opposes the gap.
\item At $\nu=0.41$ it reaches the two rings of $\vartheta=90^\circ$, radius $\sqrt2\,\kF$, where repulsion favors the gap most.
\item At $\nu=0.63$ it reaches the rings of radius $2\kF\sin22.5^\circ$, which belong to $\vartheta=45^\circ$ (within the pocket) and $\vartheta=135^\circ$ (to the other pocket). Beyond this filling it extends to angles at which repulsion opposes the gap.
\end{itemize}
The last two fillings are the limits of the window.

\subsection{Comparison with the numerical solution}

Figure~\ref{fig:transfer_sketch}(e) shows the effective attraction $\alpha_2$ obtained from the computed interaction, and Fig.~\ref{fig:mechanism}(d) the interaction itself at the filling of the dome.
$\alpha_2$ is negative where the discs begin to overlap, changes sign between $\nu=0.40$ and 0.45, as expected from the threshold of 0.41, and has its maximum at $\nu=0.65$.

The overlap of the discs thus explains the onset of the dome, but it does not fix the position of the maximum.
The computed $\chi$ has tails outside the discs, which the sketches leave out and which lower $\alpha_2$ at the larger fillings.
At second order in $U$, with the $T=0$ susceptibility of parabolic pockets (Sec.~\ref{sec:methods}), the discs alone give a sign change of $\alpha_2$ at $\nu=0.46$ and a maximum at $\nu=0.80$; with the tails these move to 0.39 and 0.62.
That the maximum lies close to the upper limit of the window is therefore partly a coincidence.

The shape of the gap also matters: $\alpha_2$ is largest at $\nu=0.65$, whereas the eigenvalue of the full gap equation is largest at $\nu=0.575$--$0.60$, because the gap is not a pure $\cos2\varphi$ but contains higher harmonics [Fig.~\ref{fig:gap_profile}(a)].
If the gap equation is restricted to the Fermi surface but the shape of the gap is left free, the maximum already lies at $\nu=0.55$--$0.60$ (Sec.~\ref{sec:methods}).

\subsection{The dome is not a Stoner effect}

One might suspect that the dome reflects the approach to the Stoner instability, that is, a variation of the Stoner factor of Eq.~\eqref{eq:stoner} with filling.
Two observations show that this is not the case.

First, the singlet dome is already present at second order in $U$, $V_{\rm s}\to U+U^2\chi$, where there is no Stoner enhancement.
At this order $U$ and the density of states set only the overall scale of the pairing strength on the Fermi surface.
Its variation with filling is then a matter of geometry alone, and it is largest at $\nu=0.60$ (Sec.~\ref{sec:methods}).
In the full gap equation the second-order eigenvalue has its maximum at the same fillings as that of the full vertex, which is larger by a nearly constant factor.

Second, the Stoner factor is already decreasing at the fillings where the eigenvalue still rises.
At $U=6$\,meV the largest $U\chi$ grows up to $\nu=0.43$, where it is 0.72, which contributes to the rise of the dome, and falls slowly from there.
Between $\nu=0.50$ and 0.60 the eigenvalue rises from 0.53 to 0.61 while $S$ falls from 4.6 to 4.3, so that the Stoner factor cannot produce the maximum.

\section{The pairing state}
\label{sec:state}

This section describes the leading gaps of the two-pocket model at zero offset, determines which combination of the singlet doublet forms below $\Tc$, relates the gaps to earlier work on pockets at the zone corners, and compares the valley singlet with the valley triplet at weak coupling and with the full vertex.

\subsection{Symmetry of the gap at zero offset}

\begin{figure}[t]
\centering
\includegraphics[width=0.95\textwidth]{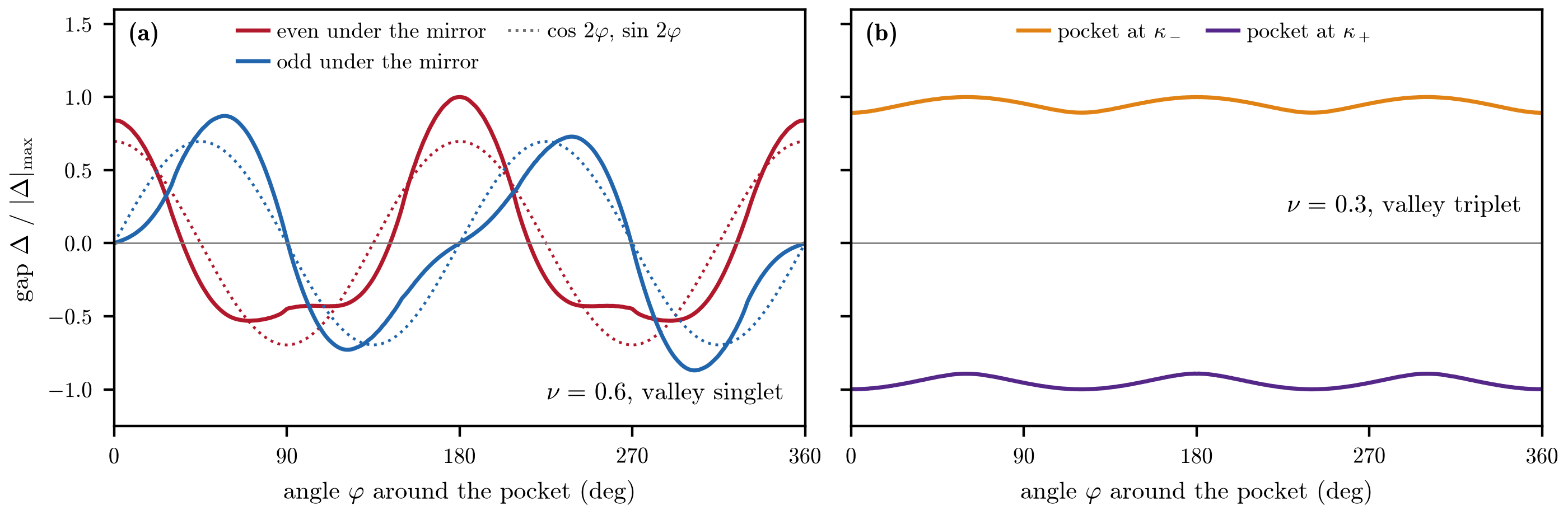}
\caption{
The leading gaps around a pocket, in the two-pocket model at $\delta=0$, $U=6$\,meV and 120\,mK.
The angle $\varphi$ around a pocket is measured from the direction from $\gamma$ to $\kap_-$, and in each panel the gap is in units of its largest magnitude on the Fermi circles.
(a) Leading valley-singlet gap at $\nu=0.6$ on the Fermi circle of the pocket at $\kap_-$.
Solid: the two members of the doublet, chosen even (red) and odd (blue) under the mirror through $\gamma$ and $\kap_-$, which maps the pocket onto itself; the even member is the gap of Fig.~\ref{fig:mechanism}(c).
Dotted: their $\cos2\varphi$ and $\sin2\varphi$ components.
(b) Leading valley-triplet gap at $\nu=0.3$, a single state of $f$-wave symmetry, on the Fermi circles of the two pockets of a valley.
}
\label{fig:gap_profile}
\end{figure}

At $\delta=0$ the band has the full hexagonal point group.
The leading valley-singlet gap is a doublet.
On the Fermi circle of a pocket its two members are close to $\cos2\varphi$ and $\sin2\varphi$, where $\varphi$ is the angle around the pocket [Fig.~\ref{fig:gap_profile}(a)].
The deviation is mainly an admixture of the harmonics $l=\mp4$ to $l=\pm2$, a change of the angular momentum by six.
The leading valley-triplet gap at low filling is nearly constant on each pocket and has opposite signs on the two pockets of a valley [Fig.~\ref{fig:gap_profile}(b)].
It is nondegenerate and has $f$-wave symmetry: it is invariant under the threefold rotation and changes sign under $\bk\to-\bk$.
Its eigenvalue lies below that of the valley-singlet gap from $\nu=0.4$ on [Fig.~\ref{fig:result}(c)], and at $U^\ast$ its transition temperature is at most 0.2\,mK, reached at the lowest filling studied, $\nu=0.15$.

\subsection{The state below the transition}

The linearized gap equation leaves the combination of the two members of the doublet open.
To determine it we solved the gap equation below $\Tc$ for the two-pocket model at $\nu=0.60$ and $\delta=0$,
\begin{equation}
\Delta(\bk)=-\frac1N\sum_{\bk'}V_{\rm s}(\bk-\bk')\,\frac{\tanh(E_{\bk'}/2T)}{2E_{\bk'}}\,\Delta(\bk'),\qquad E_{\bk}=\sqrt{\xi_{\bk}^2+|\Delta(\bk)|^2},
\label{eq:gap_nonlinear}
\end{equation}
with the susceptibility of the normal state, that is, without the feedback of the gap on the spin fluctuations.
We compared the chiral state $d\pm id$ with the two real states, $d_{x^2-y^2}$ and $d_{xy}$: each is a solution of Eq.~\eqref{eq:gap_nonlinear}, and for each we evaluated the condensation energy, the free energy of the normal state minus that of the paired state.
The chiral state has the largest condensation energy at every temperature computed: down to 0.5\,$\Tc$ for $U^\ast$, and down to 0.1\,$\Tc$ for a larger interaction, $U=7.14$\,meV ($\Tc=1$\,K), at which the gap is easier to resolve on the grid.
Near $\Tc$ it is 3/2 of that of the real states, the value expected at weak coupling for a two-dimensional representation~\cite{sigrist1991}; at 0.1\,$\Tc$ the ratio is still 1.35.
The chiral state is fully gapped: at $U^\ast$ its smallest gap on the pockets is 0.42 of its largest.
Only valley-singlet gaps, which are even in $\bk$, were compared.
The calculation confirms, for the gap functions of the model, the general weak-coupling result that a doublet of a hexagonal system condenses into the chiral state~\cite{sigrist1991,nandkishore2012,blackschaffer2014}.

The phase of the chiral gap winds twice around each of the two pockets, in the same sense on both.
For a paired state with a Fermi surface on which the gap is open, the Chern number of the quasiparticle band is the sum of these windings~\cite{read2000,volovik1997}, here $\pm4$ for the two chiralities; a direct evaluation on the $240\times240$ grid gives this value with the gap of the linearized equation at $U^\ast$ for $\nu=0.50$, 0.55, 0.60 and 0.65, and with the solutions of Eq.~\eqref{eq:gap_nonlinear} at $\nu=0.60$ at every temperature computed.
The quasiparticle band is that of the $2\times2$ Hamiltonian in the basis $(c_{K\bk},\,c^\dagger_{K'-\bk})$, which contains every state once, so that the number counts chiral Dirac (complex-fermion) edge modes; in the particle--hole doubled basis it is $\pm8$ and counts Majorana modes.
With the SU(2) symmetry of the model (Sec.~\ref{sec:limits}), the chiral state belongs to class C of the tenfold way~\cite{schnyder2008}, in which the Chern number is even; when only the valley polarization is conserved, as in the material, it belongs to class A, with the same Chern number.
As in other chiral $d$-wave superconductors, the edge modes carry heat and valley polarization but no charge, so that the thermal Hall and the valley Hall conductances are quantized~\cite{senthil1999,gruzberg1999,schnyder2008,moroz2017,blackschaffer2014,kallin2016}.

\subsection{Relation to earlier work on pockets at the zone corners}

Two pockets at the corners of a hexagonal Brillouin zone with an on-site repulsion have been studied before, for electrons with spin on the triangular and honeycomb lattices~\cite{kuroki2001,raghu2010,nandkishore2014}; the spin there corresponds to the valley here.
These works use bands with nearest-neighbor hopping, in which the pockets merge at a vHS at $\nu=0.5$ in our units on both lattices, whereas the two-pocket model has no vHS.
Pockets of the size at which we find the maximum of the dome, $\nu=0.575$--$0.60$, therefore do not occur in them.
On the pockets they find a spin-triplet $f$-wave gap, which has no nodes on the pockets and changes sign between them, both to second order in $U$~\cite{raghu2010,nandkishore2014} and in the fluctuation-exchange approximation~\cite{kuroki2001}.
This is the valley-triplet gap that leads in our model below $\nu=0.4$ [Fig.~\ref{fig:gap_profile}(b)].
A two-component $d$-wave singlet leads at weak coupling only at the vHS and on the connected Fermi surface beyond it~\cite{raghu2010,nandkishore2014}.

\subsection{Singlet against triplet at weak coupling}

\begin{figure}[t]
\centering
\includegraphics[width=0.9\textwidth]{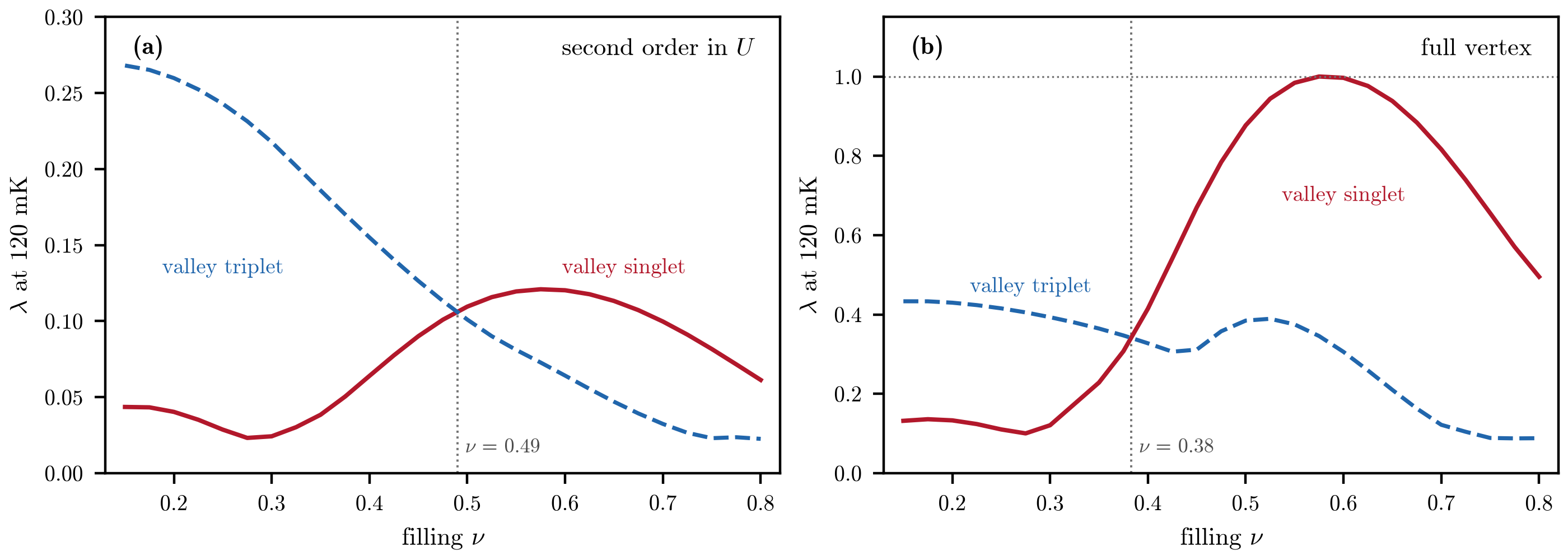}
\caption{Valley singlet against valley triplet in the two-pocket model at $\delta=0$, $T=120$\,mK and $U=U^\ast$: leading eigenvalue of the valley-singlet gap (solid) and of the valley-triplet gap (dashed).
(a) To second order in $U$, with the uniform valley-singlet gap excluded; at this order the ratio of the two eigenvalues does not depend on $U$.
(b) Full vertex of Eq.~\eqref{eq:vertex}; Fig.~\ref{fig:result}(c) shows the same eigenvalues at 30\,mK.
Dotted vertical lines: filling at which the two cross, interpolated between neighboring fillings of the grid.}
\label{fig:weak_coupling}
\end{figure}

At weak coupling the two-pocket model gives the same order of the two states.
To second order in $U$ the interactions are $V_{\rm s}=U+U^2\chi$ and $V_{\rm t}=-U^2\chi$, and the term of first order excludes the uniform valley-singlet gap.
The valley triplet then leads at low filling and the valley-singlet doublet from $\nu\approx0.49$ on [Fig.~\ref{fig:weak_coupling}(a)].
This is the filling at which the pockets of the lattice models merge, so that their separate pockets lie in the range in which the valley triplet leads here as well.
The full vertex lowers the crossing to $\nu\approx0.38$ [Fig.~\ref{fig:weak_coupling}(b)], because it enhances the singlet interaction by the additional factor $1+2U\chi$ relative to the triplet one [Eq.~\eqref{eq:VsVt}].
It also raises the singlet eigenvalue about eightfold, without moving its maximum.

\section{Symmetries and approximations of the model}
\label{sec:limits}

Both calculations of the main text, the two-pocket model of Eq.~\eqref{eq:band} and the moir\'e band of the continuum model, use the same interaction: a contact repulsion with all form factors set to one.
With it they have more symmetry than t\WSe\ itself, in two respects.
For each we state which of our results rest on it.

The first is the SU(2) rotation of the valley pseudospin.
With all form factors equal to one and $\xi_{-\bk}=\xi_{\bk}$, the model is invariant under such rotations.
Its gaps are valley singlets, even in $\bk$, or valley triplets; the triplet consists of the intervalley pair that is odd in $\bk$ and of the pairs of two holes of the same valley, which are degenerate with it.
In the material spin and valley are locked, so that only the valley polarization is conserved.
The Bloch states of the two valleys are related by time reversal, and for $\xi_{-\bk}=\xi_{\bk}$ their form factors are complex conjugates of each other, which differ in phase wherever the band has Berry curvature.
An interaction projected onto the band with its form factors therefore reduces the rotation symmetry to the conservation of the valley polarization, and the same-valley pairs are no longer degenerate with the odd intervalley pair.
Of our results, the form of Eq.~\eqref{eq:VsVt}, in which longitudinal and transverse fluctuations enter through a single function $\chi$, and the degeneracy of the same-valley pairs with the valley triplet rest on this symmetry.
The argument for the dome does not: it uses only that the repulsion between holes of opposite valleys grows with $\chi(\bq)$.
The competition of instabilities at the vHS, in contrast, is sensitive to it (Sec.~\ref{sec:rg}).

The second is inversion.
Even and odd gaps of the intervalley pair remain distinct as long as the band has an inversion symmetry.
The continuum model that retains only the lowest harmonics of the moir\'e potential and of the interlayer tunneling~\cite{wu2019,devakul2021} has one at zero displacement field, the exchange of the layers combined with $\bm r\to-\bm r$; this is the origin of $\xi_{-\bk}=\xi_{\bk}$ in the moir\'e band used here.
It is not a symmetry of the twisted bilayer, and it holds only approximately in a continuum model derived from first principles~\cite{braun2026}.
Even and odd gaps that transform alike under the remaining symmetries, such as the even doublet of Sec.~\ref{sec:state} and an odd doublet, then mix, as they do in our model for $\delta\neq0$.
For $\nu=1$ and $\theta=3.65^\circ$, Ref.~\cite{braun2026} finds an odd admixture that is negligible at zero displacement field and grows with the field.
Of our results, the decoupling of valley singlet and triplet, and with it the pure $d$-wave doublet of Sec.~\ref{sec:state}, rest on inversion.
Where it is broken the leading state is a mixture; in the model this happens for $\delta\neq0$, and within the dome the valley-singlet weight stays above 80\,\% (Sec.~\ref{sec:offset}).

Besides lowering the symmetry, the neglected form factors also change the size of the matrix elements.
They reduce those between the pockets, but only partially: on the Fermi surface at $\nu=0.55$ the layer polarization of the Bloch states is about $\pm0.5$.
This matters most at a large displacement field, which places the two pockets on opposite layers (Sec.~\ref{sec:regionA}).

\section{Further results of the two-pocket model}
\label{sec:twopocket}

\begin{figure}[t]
\includegraphics[width=0.5\textwidth]{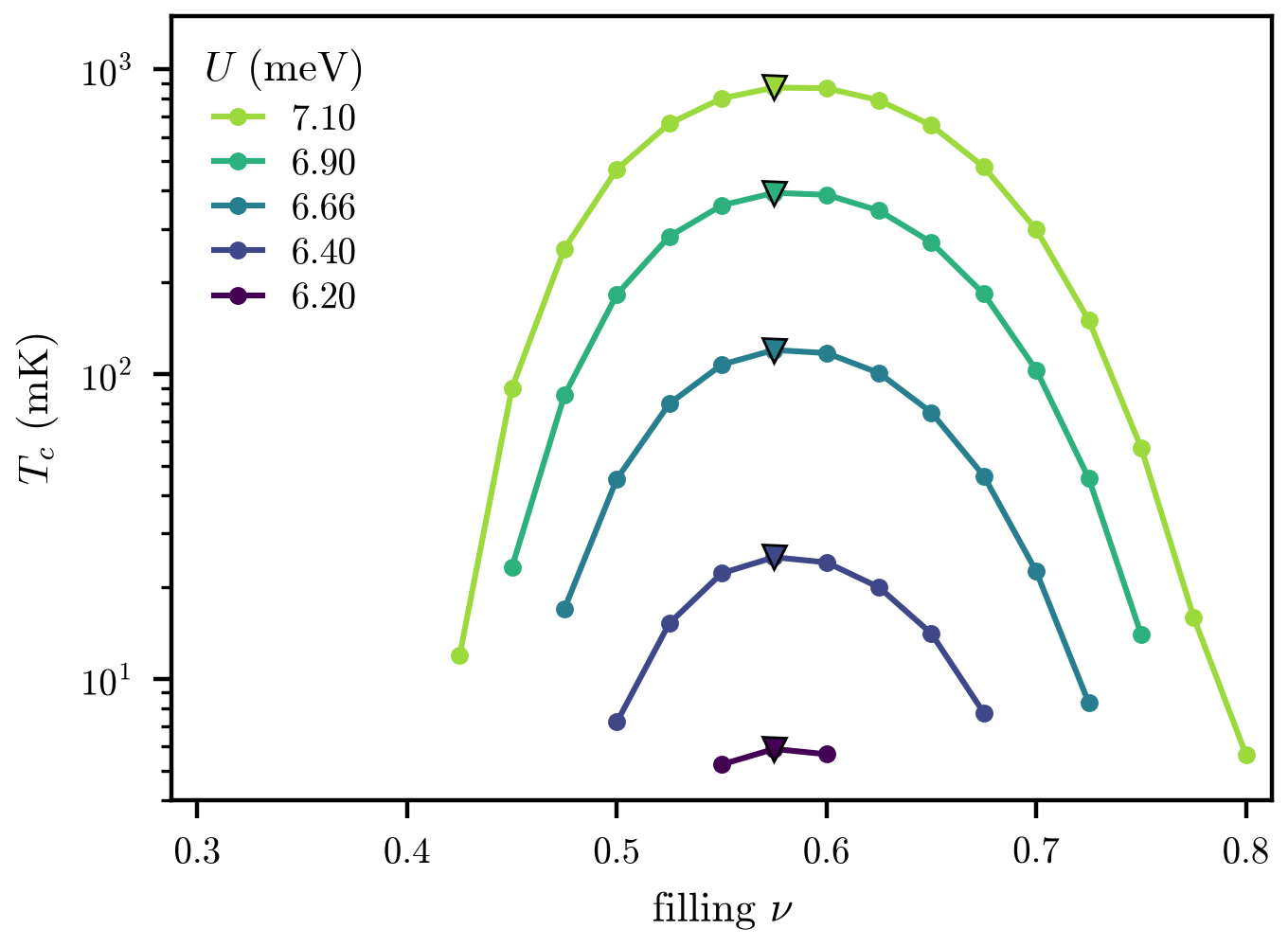}
\caption{Transition temperature of the valley singlet in the two-pocket model at $\delta=0$ against filling, for five values of $U$ (triangles: maxima; no transition above 5\,mK where no point is shown).}
\label{fig:tc_vs_U}
\end{figure}

The main text gives the transition temperature of the two-pocket model for a single interaction strength, $U^\ast$.
This section first varies $U$ at $\delta=0$ and comments on the size of the fitted value.
It then turns to the pocket offset and the comparison with the measured phase diagrams.

\subsection{Dependence on the interaction strength}
\label{sec:U}

The interaction strength sets the height of the dome but not its position.
Figure~\ref{fig:tc_vs_U} shows $\Tc(\nu)$ for five values of $U$ between 6.2 and 7.1\,meV.
The largest $\Tc$ is found at $\nu=0.575$ in every case, whereas its value changes by more than two orders of magnitude.
Over the same range the largest $U\chi$ grows only from 0.74 to 0.85.

The position of the maximum is equally insensitive to temperature: between 120\,mK and 4\,K, and for $U$ from 4 to 6\,meV, the leading eigenvalue has its maximum at $\nu=0.575$ or 0.60.

\subsection{Size of the interaction}

The fitted $U$ is about 20\,\% below the Stoner threshold $1/\chi_{\max}$ of the approximation: for the two-pocket band the threshold is 8.4\,meV, against $U^\ast=6.66$\,meV, and the moir\'e band is similar.
This proximity increases the sensitivity of $\Tc$ to $U$.
The fitted value has the size expected for a screened Coulomb repulsion: in the Thomas--Fermi limit the screened interaction is $1/\Pi$, with $\Pi=2\chi$ the density response of the two valleys~\cite{ando1982}, which is 6--7\,meV for the two bands.
This estimate does not determine $U$, since the screened interaction depends on momentum and part of the screening is already contained in the bubble chains of the vertex; we therefore regard $U^\ast$ as a fit parameter.

\subsection{The SC2 dome in a pocket offset}
\label{sec:offset}

\begin{figure}[t]
\includegraphics[width=\textwidth]{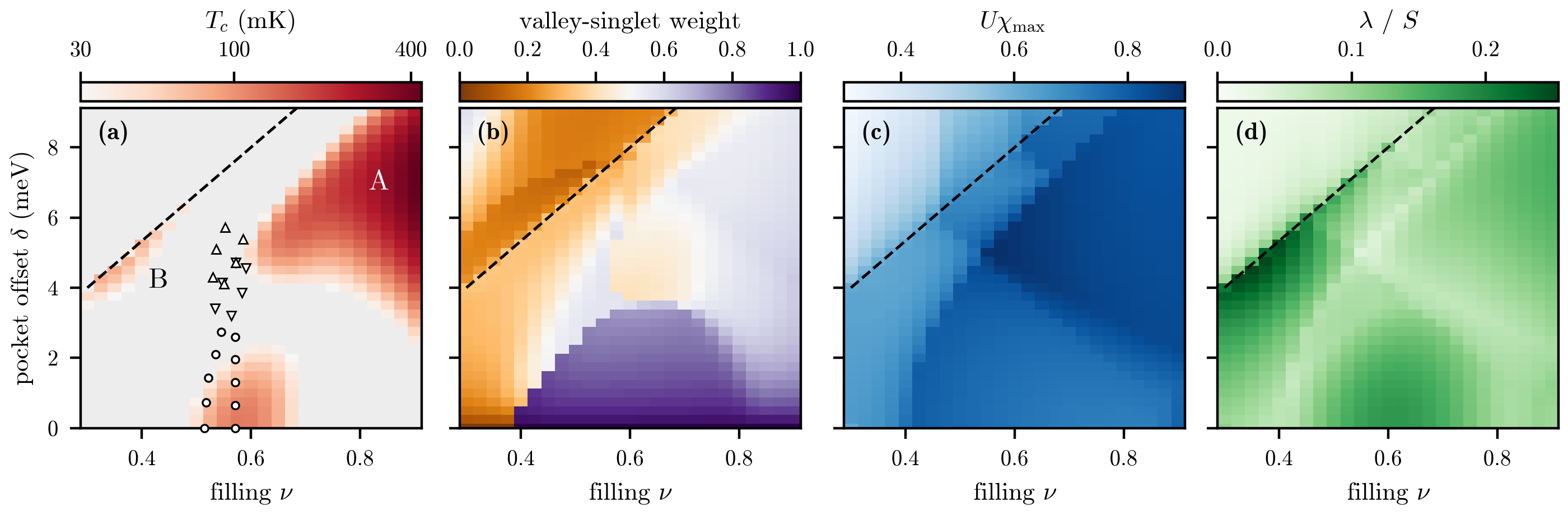}
\caption{Two-pocket model against filling and pocket offset at $U^\ast=6.66$\,meV.
(a) Transition temperature on a logarithmic color scale (light gray: no superconductivity above 30\,mK), over the whole range of the calculation; Fig.~\ref{fig:result}(e) shows the part with $\nu\le0.8$ and $\delta\le3.25$\,meV, and Fig.~\ref{fig:offset_tc} this panel alone.
A and B mark the two regions discussed in the text.
Circles and triangles: boundary of SC2 in the $3.5^\circ$ and $3.4^\circ$ devices of Ref.~\cite{xia2026esm}, mapped as in Fig.~\ref{fig:result}(e).
For the $3.4^\circ$ device both field directions are shown, with triangles pointing up for positive and down for negative displacement field; for the $3.5^\circ$ device the two directions nearly coincide and one is shown.
(b) Valley-singlet weight $w_{\rm s}$ of the leading state, Eq.~\eqref{eq:ws}.
(c) Largest $U\chi$.
(d) Eigenvalue divided by the Stoner factor $S$ of Eq.~\eqref{eq:stoner}, evaluated with the $U\chi$ of (c).
Dashed line: the minority pocket is empty above it.}
\label{fig:offset_maps}
\end{figure}

The measured phase diagrams are placed on the axes of the model by measuring the displacement field in units of the field $E_b(\nu)$ at which the holes become layer polarized; in the model this boundary is $\delta_L(\nu)=\nu/2N_0$, the offset at which the minority pocket empties (Sec.~\ref{sec:data}).
At zero field SC2 occupies $0.515<\nu<0.57$ at $3.5^\circ$ and $0.517<\nu<0.58$ at $3.65^\circ$, with optimal doping at $\nu\approx0.55$; the main text compares these fillings with the dome of the model.

Figure~\ref{fig:offset_maps}(a) shows the transition temperature over the whole range of the calculation, of which Fig.~\ref{fig:result}(e) is a part, and panels (b)--(d) show the quantities behind it.
The offset suppresses the dome from the low-filling side: it moves the low-filling edge of the region with $\Tc\ge30$\,mK up, from $\nu=0.49$ at $\delta=0$ to 0.56 at $\delta=2$\,meV, while the high-filling edge stays in place.

The state remains predominantly a valley singlet until it disappears.
The offset admixes a triplet component, but within the dome the valley-singlet weight $w_{\rm s}$ of Eq.~\eqref{eq:ws} stays above 80\,\% [Fig.~\ref{fig:offset_maps}(b)].
The pair of two holes of the same valley, which at $\delta=0$ is degenerate with the valley triplet, is strongly suppressed by the offset and is not included in Fig.~\ref{fig:result}(e).

Two further regions have $\Tc>30$\,mK at larger offsets, marked A and B in Fig.~\ref{fig:offset_maps}(a).
Region A is the larger one and is also found in the moir\'e band; it is discussed separately in Sec.~\ref{sec:regionA}.
Region B is small and is described next.

\subsection{Region B: below the emptying line}

Region B is a strip just below the emptying line at $\nu<0.5$, with $\Tc=30$--$80$\,mK.
Its gap is predominantly a valley triplet and uniform on each pocket.
This state is not Stoner driven: $U\chi$ is only 0.62 here, and $\lambda/S$ has its largest values [Fig.~\ref{fig:offset_maps}(d)].
The moir\'e band with the saddle-point states removed also has its largest $\lambda/S$ just below the emptying line, but whether $\Tc$ exceeds 30\,mK there depends on the patch radius (Fig.~\ref{fig:moire_vz_maps}): a corresponding strip with $\Tc=30$--$60$\,mK appears for $r=0.06\,b$, and none for $r=0.04\,b$.

In the phase diagrams of the two devices the fillings $\nu\lesssim0.45$ belong to the region of Wigner--Mott insulators, which there extends from zero field to the boundary of the layer-polarized region or close to it.

\subsection{The $3.4^\circ$ device}

In the $3.4^\circ$ device SC2 consists of two patches at finite field, on either side of the ferromagnetic insulator at $\nu=1/2$~\cite{xia2026esm}.
Mapped to the model they fall between the SC2 dome and region A [triangles in Fig.~\ref{fig:offset_maps}(a)], where the eigenvalue stays below one; it reaches 0.91 at 30\,mK.
The two-pocket model thus comes close to pairing at these fillings and fields but does not account for the patches.
Their position relative to region A of the moir\'e band is described in Sec.~\ref{sec:regionA}.

\section{Moir\'e band with and without the saddle-point states}
\label{sec:patch}

\begin{figure}[t]
\includegraphics[width=\textwidth]{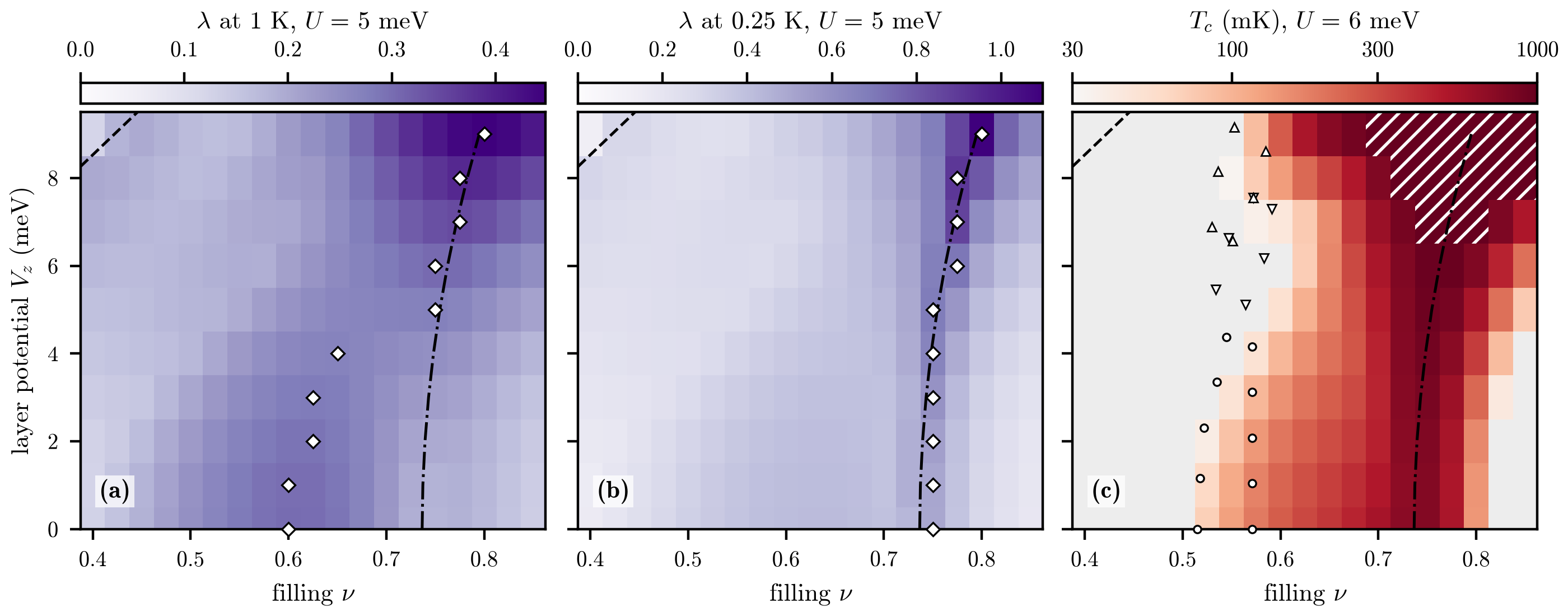}
\caption{Full moir\'e band at $3.5^\circ$, with no states removed, against filling and the potential difference $V_z$ between the layers.
(a),(b) Largest eigenvalue $\lambda$ over all gaps at 1\,K and 0.25\,K for $U=5$\,meV, the interaction of Fig.~\ref{fig:moire_lambda}; diamonds: filling of the largest $\lambda$ at each $V_z$.
At $V_z=0$ the leading gap is the singlet of Fig.~\ref{fig:moire_lambda}(a), except at $\nu=0.725$ and 0.25\,K, where a triplet leads.
(c) Transition temperature on a logarithmic color scale for $U=6$\,meV (light gray: no superconductivity above 30\,mK; hatched: $\lambda\ge1$ already at 1\,K, the highest temperature of the calculation).
Circles and triangles: boundary of SC2 in the $3.5^\circ$ and $3.4^\circ$ devices of Ref.~\cite{xia2026esm}; a measured displacement field $E$ is placed at $V_z=V_L(\nu)\,|E|/E_b(\nu)$, where $E_b$ is the measured boundary of the layer-polarized region and $V_L$ the potential above which the minority pocket is empty (dashed line).
For the $3.4^\circ$ device triangles point up for positive and down for negative field; for the $3.5^\circ$ device the two directions nearly coincide and one is shown.
Dash-dotted line: filling of the vHS.}
\label{fig:moire_full_map}
\end{figure}

\begin{figure}[t]
\includegraphics[width=\textwidth]{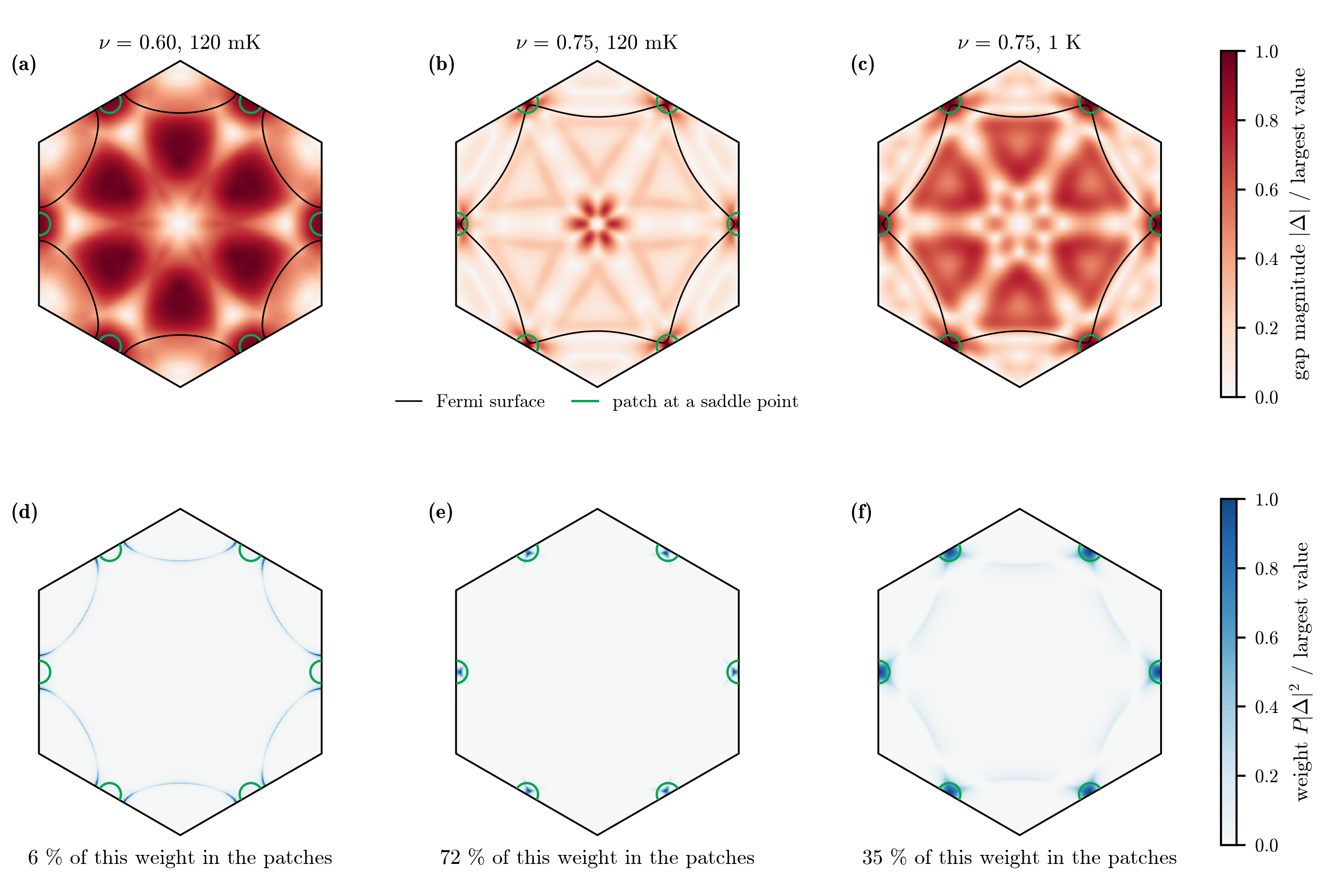}
\caption{Leading valley-singlet gap of the full moir\'e band at $3.5^\circ$ and $U=5$\,meV over the Brillouin zone of valley $K$: at the filling of the dome (left), next to the vHS (middle), and next to the vHS at 1\,K (right).
(a)--(c) Magnitude of the gap, $|\Delta_{\bk}|=(\Delta_{1\bk}^2+\Delta_{2\bk}^2)^{1/2}$ for the two members of the degenerate pair; black lines: Fermi surface.
(d)--(f) Weight $P_{\bk}|\Delta_{\bk}|^2$ of the states; the number below each panel is the share of this weight that lies within the patches.
Each panel is drawn relative to its largest value.
Green circles: the patches of radius $0.04\,b$ at the saddle points.}
\label{fig:moire_gap_maps}
\end{figure}

\begin{figure}[t]
\includegraphics[width=\textwidth]{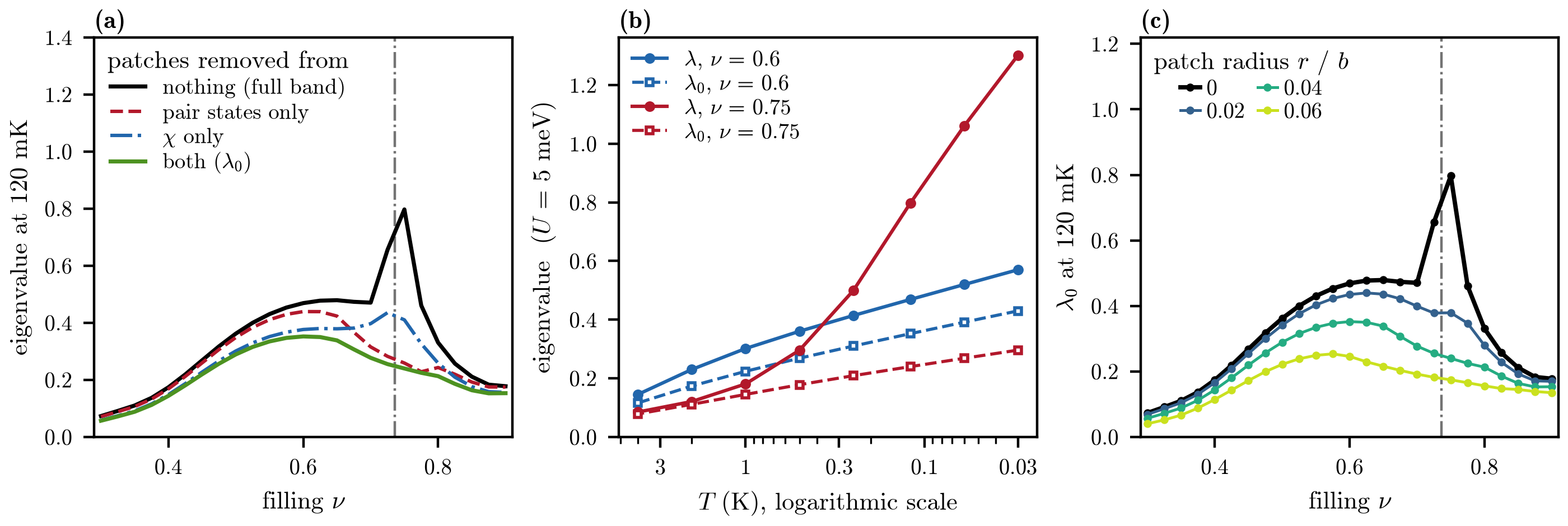}
\caption{Removal of the saddle-point states, Eq.~\eqref{eq:patch}, for the moir\'e band at $3.5^\circ$ and $U=5$\,meV (vHS dash-dotted).
(a) Eigenvalue at 120\,mK of the full band (black) and with the patches ($r=0.04\,b$) removed from the pair states only, from the susceptibility only, and from both.
(b) Eigenvalue against temperature (logarithmic scale) at the filling of the dome ($\nu=0.60$) and next to the vHS ($\nu=0.75$), for the full band ($\lambda$) and with patches of radius $0.04\,b$ removed ($\lambda_0$).
(c) $\lambda_0$ at 120\,mK for three patch radii, and the full band ($r=0$).}
\label{fig:patch_removal}
\end{figure}

\begin{figure}[t]
\includegraphics[width=\textwidth]{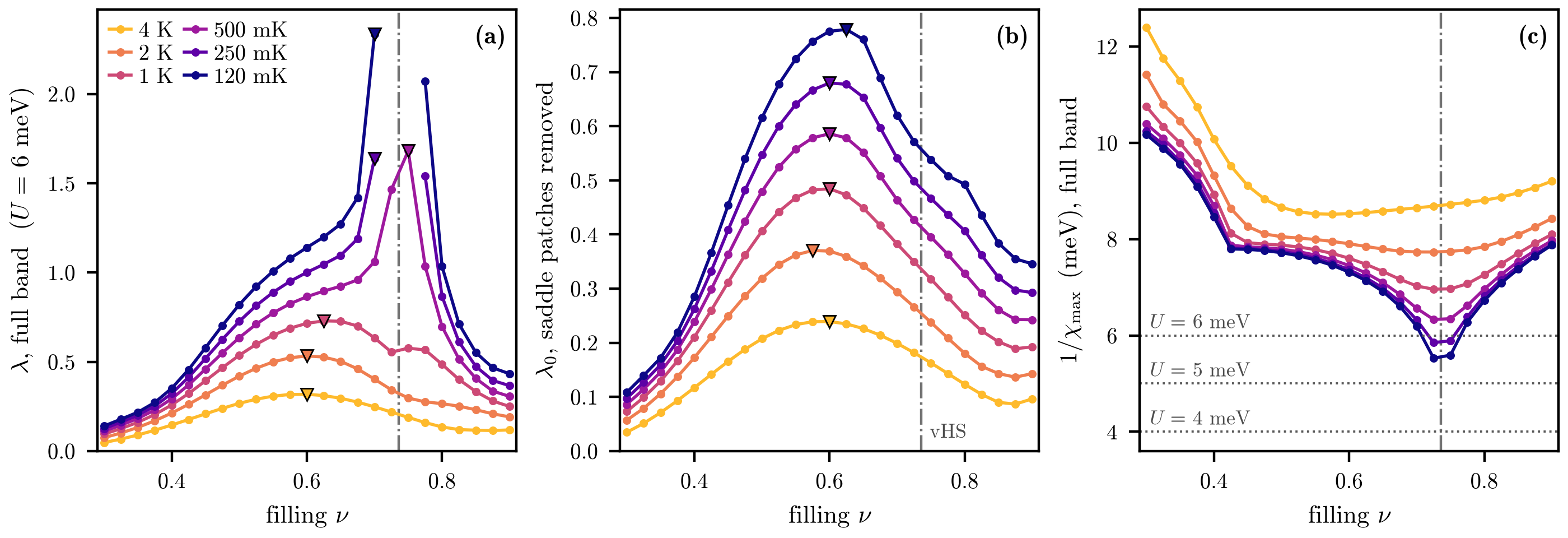}
\caption{Moir\'e band at a larger interaction, $U=6$\,meV (vHS dash-dotted).
(a) Leading singlet eigenvalue of the full band at six temperatures, as Fig.~\ref{fig:moire_lambda}(a); triangles mark the largest value shown.
No eigenvalue exists at $\nu=0.725$ and 0.75 at 250 and 120\,mK, where $U\chi_{\max}\ge1$.
(b) The same with the saddle patches ($r=0.04\,b$) removed, as Fig.~\ref{fig:moire_lambda}(b).
(c) Stoner threshold $1/\chi_{\max}$ of the full band at the same temperatures ($240\times240$ grid); dotted lines: the three values of $U$ of this section.}
\label{fig:moire_band_U6}
\end{figure}

In the moir\'e band the dome is overtaken at low temperature by a peak at the vHS.
This section shows the two in the full band and where in the Brillouin zone each of them resides, and then separates them, as in the main text, by removing the states within a distance $r$ of the saddle points.
The removal is defined in Eq.~\eqref{eq:patch} of Sec.~\ref{sec:patchmethod}, and $\lambda_0$ denotes the largest eigenvalue obtained with it; here it is examined at zero displacement field, and the results in a displacement field are in Sec.~\ref{sec:regionA}.
The section ends with the effects that can weaken the pairing at the vHS and with what the removal says about the experiment.

\subsection{Dome and van Hove peak in the full band}

Figure~\ref{fig:moire_full_map} extends Fig.~\ref{fig:moire_lambda}(a) of the main text to a displacement field, which enters the continuum model as a potential difference $V_z$ between the two layers (Sec.~\ref{sec:methods}).
At 1\,K the full band has the dome: up to $V_z=4$\,meV, $\lambda$ is largest at $\nu=0.60$--$0.65$, away from the vHS, and this largest value falls with $V_z$ from 0.30 to 0.27, as it does with the offset in the two-pocket model [Fig.~\ref{fig:moire_full_map}(a)].
On cooling, the peak at the vHS overtakes the dome at every $V_z$ [Fig.~\ref{fig:moire_full_map}(b)].
The transition temperature therefore shows no separate dome: at every $V_z$ up to 9\,meV it rises monotonically with filling until it is largest next to the vHS or exceeds 1\,K [Fig.~\ref{fig:moire_full_map}(c)].
Pairing comes first on cooling at every point of the map, but next to the vHS $U\chi$ reaches one at temperatures below the $\Tc$ shown, so that the model is close to a magnetic instability there.

\subsection{Where the gap of the full band lies}

Figure~\ref{fig:moire_gap_maps} shows the leading valley-singlet gap of the full band over the Brillouin zone, for $U=5$\,meV and $V_z=0$.
At the filling of the dome, $\nu=0.60$, the weight $P_{\bk}|\Delta_{\bk}|^2$ of the gap is spread along the Fermi surface of the two pockets [Fig.~\ref{fig:moire_gap_maps}(d)].
Next to the vHS, at $\nu=0.75$ and 120\,mK, most of it lies at the saddle points [Fig.~\ref{fig:moire_gap_maps}(e)].
The share of the weight within the patches of radius $0.04\,b$, which cover 1.7\,\% of the zone, is a few percent up to $\nu=0.60$ and most of the weight next to the vHS (numbers below the panels).
This concentration develops on cooling, together with the peak [Figs.~\ref{fig:moire_gap_maps}(c) and (f)].

\subsection{Removal of the saddle-point states}

Removing the patches from the pair states alone, the first replacement of Eq.~\eqref{eq:patch}, removes the peak [Fig.~\ref{fig:patch_removal}(a)].
Removing them from the susceptibility alone lowers the eigenvalue next to the vHS by about half, which leaves it above that of the dome.
The peak of the full band is therefore mainly due to the saddle-point states as members of the pairs.

The removal takes out the effect of the vHS at all temperatures, not only at 120\,mK [Fig.~\ref{fig:patch_removal}(b)]: in the full band the eigenvalue is nearly a straight line in $\ln(1/T)$ at the filling of the dome, as for a constant density of states, and bends strongly upward next to the vHS, whereas with the patches removed it is a straight line at both fillings.

The radius $r$ is a free parameter, and it is useful only within limits: for $r<0.04\,b$ part of the peak can survive at low temperature, and for $r>0.06\,b$ the patches cut into the Fermi surface at the fillings of the dome.
Between these limits the maximum of $\lambda_0$ lies at $\nu=0.55$--$0.625$ at all temperatures between 4\,K and 30\,mK and for $U=4$, 5 and 6\,meV.
The height of the dome, in contrast, depends on the radius [Fig.~\ref{fig:patch_removal}(c)], because the tails of the logarithmic density of states contribute to $\lambda$ well below the vHS.

\subsection{Transition temperature without the saddle-point states}

For each radius we choose $U$ such that the largest $\lambda_0$ over the fillings is one at 120\,mK, and determine $\Tc$ from $\lambda_0(\Tc)=1$ [Fig.~\ref{fig:moire_radii}(b) of the End Matter, where the values of $U$ are given].
The eigenvalue is interpolated linearly in $\ln T$ between eight temperatures from 4\,K to 30\,mK, with $\chi$ computed at each.
For $r=0.06\,b$ the maximum and the high-filling edge of the dome are lower by 0.05 in filling than for $r=0.04\,b$.

With the restricted susceptibility these values of $U$ are below the Stoner threshold on the gap grid (momenta away from this grid were not checked): the largest $U\chi$ is 0.79--0.82, close to the 0.79 of the two-pocket model at $U^\ast$.
With the full susceptibility they exceed the threshold next to the vHS at and below 0.25\,K [Fig.~\ref{fig:moire_band_U6}(c)], so that in the full band the paramagnet is unstable next to the vHS before the dome forms.

\subsection{Other interaction strengths}

Figure~\ref{fig:moire_band_U6}(a,b) shows the quantities of Fig.~\ref{fig:moire_lambda} of the main text, which is drawn for $U=5$\,meV, at $U=6$\,meV.
With the saddle-point states removed nothing changes qualitatively: for $r=0.04\,b$ the maximum of $\lambda_0$ is at $\nu=0.575$--$0.625$ for $U=4$, 5 and 6\,meV at all eight temperatures.
In the full band the Stoner threshold $1/\chi_{\max}$ keeps falling on cooling next to the vHS [Fig.~\ref{fig:moire_band_U6}(c)], so that a larger $U$ raises the temperature at which the peak overtakes the dome; for $U=6$\,meV the threshold falls below $U$ there and the vertex of Eq.~\eqref{eq:vertex} is not defined, which interrupts the curves for the two lowest temperatures in Fig.~\ref{fig:moire_band_U6}(a).
We chose $U=5$\,meV for the main text because it is the largest of our three values for which the full band has an eigenvalue at every filling and temperature of our grid; between the grid points, at the filling of the saddle points itself, this value also crosses the threshold at the lowest temperatures.

\subsection{What can weaken the pairing at the vHS}
\label{sec:fates}

The peak of the full band at the vHS requires at least two of the three saddle points of a valley to be degenerate and at the Fermi level together: the susceptibility is largest at the wave vector that connects them.
We list the effects we are aware of that can spoil this, without claiming that any one of them is realized in the devices of Ref.~\cite{xia2026esm}.

\emph{Competing order.}
In the devices a state forms at the vHS below about 150\,mK that is not a superconductor: its resistance is nonzero, and its critical current increases with magnetic field~\cite{xia2026esm}.
Its order parameter has not been identified.
One candidate is a uniform valley polarization.
In Extended Data Fig.~4a of Ref.~\cite{xia2026esm} the resistive feature of the vHS consists of two branches at the lowest fields, at $\nu\approx0.70$ and 0.86, which in a rigid band correspond to a valley splitting of 0.4--0.8\,meV.
This is our reading: Ref.~\cite{xia2026esm} attributes the splitting to the Zeeman effect with a large susceptibility, the data do not distinguish a spontaneous polarization from a strongly enhanced paramagnet, and no hysteresis or anomalous Hall effect has been reported for this state.
A rigid splitting of this size, 40--80 times the thermal energy at 120\,mK, blocks the intervalley pairs on the whole Fermi surface, not only at the saddle points, and leaves no intervalley superconductivity where it is present.
Another candidate is an order at the wave vectors that connect different saddle points, which would gap the saddle-point states instead of shifting them.
The competition between pairing and other orders is the subject of Sec.~\ref{sec:rg}.

\emph{Heterostrain.}
A relative strain of the two layers makes the three saddle points of a valley inequivalent.
In the continuum model with a uniaxial heterostrain~\cite{bi2019,fang2018} their energies split linearly in the strain, by 0.4--0.8\,meV per 0.1\,\%, so that the few tenths of a percent quoted in the End Matter give about 1\,meV or more; the strain of the transport devices themselves is not known.
We have solved the gap equation on the strained band for strains of 0.1--0.3\,\%.
When the three saddle energies are distinct, the peak at the vHS is absent already at 0.1\,\%, and at $U=5$\,meV the susceptibility stays below the Stoner threshold down to 30\,mK.
The largest eigenvalue then lies near the filling of the lowest saddle point, which these strains move into or next to the filling range of the dome.
For the strain directions that leave two saddle points degenerate, which recur every $30^\circ$, the peak survives, at the filling of the pair.
Strain also splits the $d$-wave doublet, by a factor of about two in the eigenvalue at 0.1\,\%; the leading gap keeps four nodes on each pocket.

\emph{Disorder.}
Scattering breaks pairs on the dome as well, but more strongly at the vHS (Sec.~\ref{sec:disorder}).

\subsection{Relation to the experiment}

Equation~\eqref{eq:patch} is not a model of any particular state of the material: it stands for whatever keeps the saddle-point states from pairing (Sec.~\ref{sec:fates}).
At the fillings of SC2 the saddle points are 0.8--1.1\,meV from the Fermi level and the normal state shows no order, so that no splitting of the saddle points is implied there; the removal shows only that the dome does not rely on these states.

Between the dome and the vHS, for $0.63\lesssim\nu\lesssim0.70$, the Fermi level is within 0.1--0.4\,meV of the saddle points although no order is seen, and here the two calculations differ.
In the full band at $U=6$\,meV, which gives $\Tc=125$\,mK at $\nu=0.55$, $\Tc$ rises monotonically with filling, to 0.77\,K at $\nu=0.75$ [Fig.~\ref{fig:moire_full_map}(c)].
Without the saddle-point states it does not rise, but it still exceeds 30\,mK up to $\nu\approx0.625$--$0.675$, whereas the $3.5^\circ$ device is metallic at $\nu=0.63$~\cite{xia2026esm}.
Which calculation applies in this range depends on what happens at the vHS: discounting the saddle-point states here is an assumption about the paramagnetic metal near the state at the vHS that we cannot verify.
Disorder acts in the same direction without removing any state: with a sufficient scattering rate $\Tc$ does not rise towards the vHS either (Sec.~\ref{sec:disorder}).

\section{Moir\'e band with nonmagnetic disorder}
\label{sec:disorder}

\begin{figure}[t]
\includegraphics[width=\textwidth]{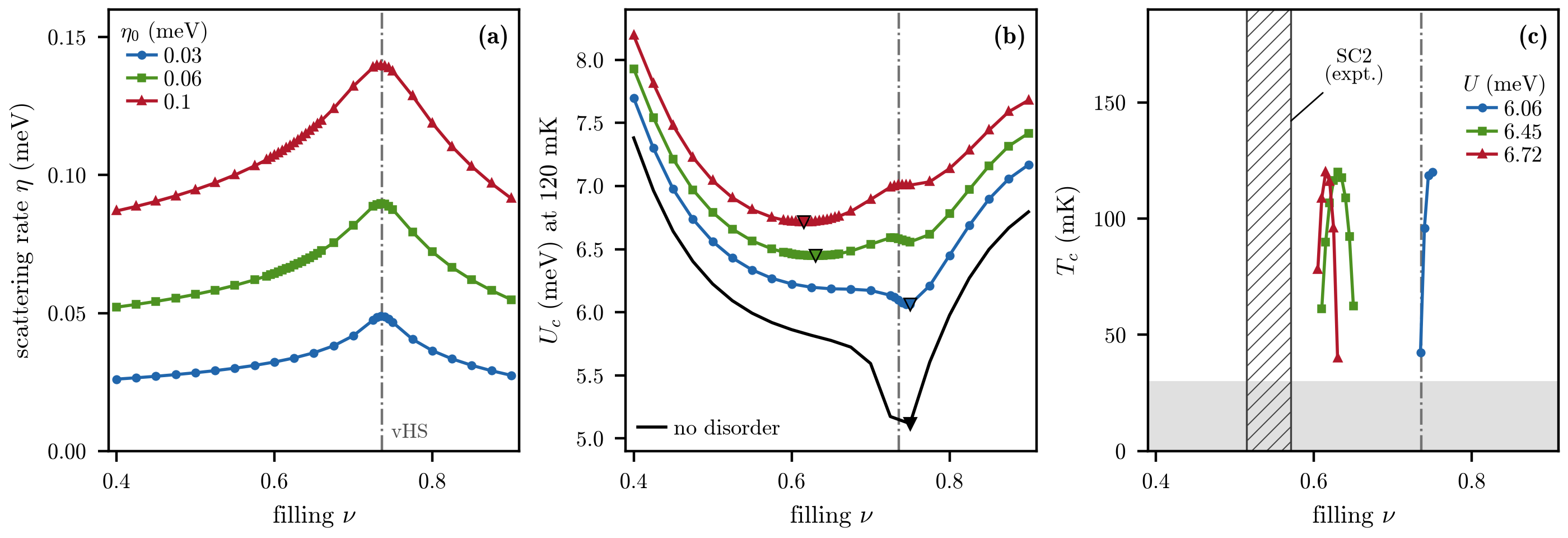}
\caption{Moir\'e band at $3.5^\circ$ with nonmagnetic disorder (vHS dash-dotted).
(a) Scattering rate $\eta$ against filling from Eqs.~\eqref{eq:eta} and \eqref{eq:doseta}, for three impurity contents labeled by $\eta_0=\eta(\nu=0.55)$.
(b) Interaction $U_c$ at which the leading singlet eigenvalue reaches one at 120\,mK, without disorder (black) and for the three rates of (a); triangles mark the minima.
(c) Transition temperature for the three rates of (a), with $U$ chosen for each of them such that the largest $\Tc$ is 120\,mK (legend); no point is shown where there is no transition above 30\,mK.
Hatched band and shading as in Fig.~\ref{fig:result}(d).}
\label{fig:disorder}
\end{figure}

Of the effects listed in Sec.~\ref{sec:fates}, disorder is the one that can be put into the calculation without an assumption about the state at the vHS.
This section does so for weak, point-like, nonmagnetic impurities.
They break pairs because both gaps change sign: the leading gap at the vHS between the saddle points, and the gap of the dome around each pocket.
The scattering rate follows the density of states and enters every Green's function of the gap equation and of the vertex (Sec.~\ref{sec:disordermethod}); it is specified by its value $\eta_0$ at $\nu=0.55$ [Fig.~\ref{fig:disorder}(a)].
This section shows that disorder weakens the pairing at the vHS two to three times as much as on the dome, so that above a certain rate the peak disappears and a dome remains.
It ends with the comparison with the experiment and with the limitations; the main ones are that the rate in the devices is not known well enough to say whether it suffices, and that the dome lies at a somewhat higher filling than SC2.

\subsection{Interaction needed for pairing}

With disorder the calculation has two parameters, $U$ and $\eta_0$, which compensate each other.
We therefore first show a quantity that involves no fit: the interaction $U_c(\nu)$ at which the leading singlet eigenvalue reaches one at 120\,mK [Fig.~\ref{fig:disorder}(b)].
The filling with the lowest $U_c$ is the one that becomes superconducting first as $U$ grows.
Without disorder this is the vHS, by a wide margin.

Disorder raises $U_c$ at every filling, but more at the vHS: for the three rates the increase is 6--14\,\% at $\nu=0.55$ and 18--36\,\% next to the vHS.
Three things add up there: the rate itself is larger, the susceptibility loses its peak, and the pair propagator loses the additional logarithm of the vHS.
The order of the two is thereby reversed [triangles in Fig.~\ref{fig:disorder}(b)].
For $\eta_0=0.03$\,meV the minimum of $U_c$ is still next to the vHS.
For $\eta_0=0.06$\,meV it lies on the dome, at $\nu=0.63$, by a margin of 0.11\,meV, and for $\eta_0=0.1$\,meV $U_c$ no longer has a minimum at the vHS.
The dependence of the rate on filling contributes to this result: with the same rate at all fillings the vHS is still clearly preferred at 0.03\,meV, and at 0.1\,meV the two are nearly equal.

\subsection{Transition temperature}

For the main text $U$ is chosen such that the largest $\Tc$ over the fillings is 120\,mK.
Figure~\ref{fig:disorder}(c) shows the result of the same choice with disorder, with $\Tc$ determined as in Sec.~\ref{sec:patch}, down to 30\,mK.
For $\eta_0=0.06$ and 0.1\,meV superconductivity occupies a narrow dome around $\nu=0.63$ and 0.615, respectively, and there is none at the vHS.
For $\eta_0=0.03$\,meV it is found only next to the vHS.
In all three cases $U\chi_{\max}$ stays below one at all fillings and temperatures down to 30\,mK (it reaches at most 0.93, next to the vHS), so that the vertex exists.

\subsection{Comparison with the experiment}

\emph{Position of the dome.}
The maximum lies at $\nu=0.615$--$0.63$, where the dome without the saddle-point states lies as well (Sec.~\ref{sec:patch}); disorder does not move it.
SC2 is observed at lower filling, by about 0.08, and the calculated domes do not overlap with it [Fig.~\ref{fig:disorder}(c)].

\emph{Width of the dome.}
The domes are narrower than SC2.
The reason is that with pair breaking the eigenvalue saturates on cooling, so that a filling that misses the threshold at 120\,mK by a little does not reach it at lower temperature.
A larger $U$ widens the dome and raises it, and $\Tc$ depends on $U$ even more strongly than in the clean case: for $\eta_0=0.06$\,meV and $U=6.5$\,meV instead of 6.45\,meV the dome covers $0.575\le\nu\le0.675$ with a maximum of 0.37\,K.
There is still no superconductivity at the vHS, which sets in at $U\approx6.55$\,meV.

\emph{Size of the scattering rate.}
The rate in the devices is known only roughly.
Reference~\cite{xia2026esm} quotes a mean free path $l\approx410$\,nm from the residual resistivity.
With $\eta=\hbar v_F/2l$ and the Fermi velocity of the pockets of our band at $\nu=0.55$ this gives $\eta\approx0.03$\,meV, three times $k_B\Tc$.
We take the number to be uncertain by a factor of two or more: $l$ is a transport length obtained from a Drude formula, and the velocity is that of the continuum model.
The peak at the vHS disappears in the calculation for $\eta_0\ge0.06$\,meV, about twice this estimate.

The measured coherence length, $\xi\approx69$\,nm or $0.17\,l$~\cite{xia2026esm}, points to a smaller rate: with the weak-coupling relations of a clean superconductor this ratio would correspond to an $\eta$ of about half of $k_B\Tc$.
These relations need not hold here and we do not rely on them, but they show that the estimate is uncertain towards smaller rates as well.
Whether the disorder of the devices suffices to remove the peak is therefore open.

\emph{Strength of the suppression.}
At the rates that remove the peak the dome is itself strongly suppressed.
For $\eta_0=0.06$\,meV the rate on the dome is 6.5 times $k_B\Tc$, and the transition at 0.12\,K is what is left of a transition at 1.35\,K of the clean band at the same $U$.
Pair breaking and the weakening of the vertex contribute about equally: either alone leaves a transition at 0.8--0.9\,K.
If disorder is what removes the peak, cleaner devices should therefore have a higher $\Tc$ at SC2, and they should superconduct at the vHS as well, where the clean band pairs at a smaller interaction [Fig.~\ref{fig:disorder}(b)].

\subsection{Limitations}
\label{sec:disorderlimits}

\emph{Weak scatterers.}
Equation~\eqref{eq:eta} holds for impurities that scatter weakly.
For strong scatterers the rate is inversely proportional to the density of states, and thus smallest at the vHS; the first of the three contributions named above then changes sign.

\emph{Range of the potential.}
For a smooth potential the diagrams that protect a uniform gap no longer vanish for a gap that changes sign, and the rate of pair breaking is smaller than the scattering rate.

\emph{Diagrams left out.}
We have checked the impurity diagrams of the particle-hole bubble only at 120\,mK and for two rates.
The change of $\chi_{\max}$ they give corresponds to a few hundredths of a meV in $U_c$ in favor of the vHS, a sizable part of the margin of 0.11\,meV by which the dome leads for $\eta_0=0.06$\,meV.
Not included either are the energy dependence of the rate in the pair propagator, and impurity lines that connect a line of the vertex to a line of the pair.

\emph{Other effects of disorder.}
The calculation treats the scattering as a broadening.
Localization, the change of the interaction by disorder, and inelastic scattering are not considered.

\section{Renormalization-group analysis at the van Hove singularity}
\label{sec:rg}

\begin{figure}[t]
    \centering
    \includegraphics[width=0.75\textwidth]{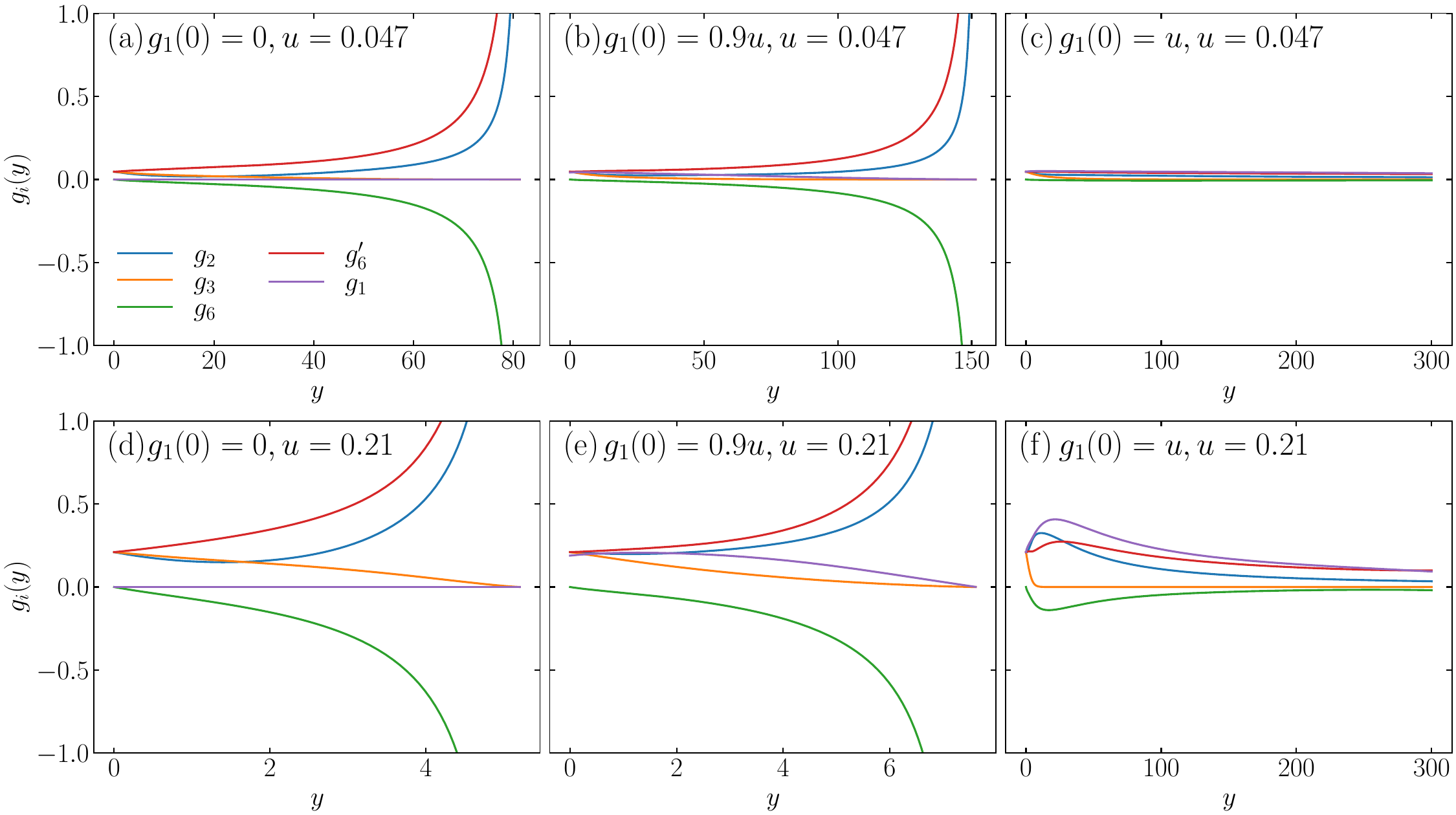}
    \caption{
    Coupling flows starting from the Hubbard initial conditions for (a–c) the critical interaction strength $U^*=6.66$ meV, corresponding to $u=0.047$ at $\theta=3.5^\circ$, 
    and (d–f) a stronger interaction $U=30$ meV, corresponding to $u=0.21$. 
    For each interaction strength, we consider three initial conditions:
    $g_1(0)=0$ at finite $V_z$ in (a,d), 
    $g_1(0)=0.9u$ at $V_z=0$ with slightly broken $SU(2)$ symmetry in (b,e), 
    and $g_1(0)=u$ at $V_z=0$ with full $SU(2)$ symmetry in (c,f). 
    In all cases with $g_1(0)<u$, the couplings flow toward similar fixed rays, with $g_2$ and $g_6'$ diverging to $+\infty$, $g_6$ diverging to $-\infty$, and the remaining couplings flowing to zero.
    In contrast, no coupling divergence is observed in the $SU(2)$-symmetric cases with $g_1(0)=u$.
    }
    \label{fig:flows}
\end{figure}

In the mean-field analysis in the main text, we find strong superconducting instabilities at the von Hove filling. 
However, it is well known that many different instabilities may compete at the van Hove filling. 
In this section, we follow the parquet renormalization group (RG) analysis of Ref.~\cite{hsu2021} to investigate the leading instabilities at van Hove filling.
We find that for the parameter regime and the Hubbard interaction we considered here, 
the valley polarization (VP) is always the leading instability.

\subsection{RG equations and leading instabilities}

We consider the momentum-conserving interactions in the six-patch model 
\begin{equation}
     H_{\rm int} = \tilde g_1\sum_{n\neq m} \psi^\dagger_m\psi^\dagger_{\bar n} \psi_{\bar m}\psi_n + 
     \tilde g_2 \sum_n \rho_n \rho_{\bar n} + \tilde g_3 \sum_{n\neq m} \psi_m^\dagger \psi_{\bar m}^\dagger \psi_{\bar n}\psi_n
    +\frac{\tilde g_6}{2}\sum_{n\neq m} (\rho_n\rho_m+\rho_{\bar n}\rho_{\bar m})
    +\tilde  g'_6\sum_{n\neq m}\rho_n\rho_{\bar m}~.
\end{equation}
Here we label the three spin-up patches in valley $K$ by $n=1,2,3$ and their time-reversal partners in valley $K'$ by $\bar n$,
$\rho_n=\psi_n^\dagger\psi_n$.
The momentum integration is implicit. 
$\tilde g_2$ describes the intervalley density-density interaction within a time-reversed patch pair $(n,\bar n)$,
while $\tilde g_3$ describes the hopping of a zero-momentum Cooper pair from $(n,\bar n)$ to $(m,\bar m)$.
The couplings $\tilde g_6$ and $\tilde g_6'$ describe the intravalley and intervalley interpatch density-density interactions, respectively.
We also retain the interpatch spin-exchange coupling $\tilde g_1$ in our derivation, which is allowed by momentum conservation only at $V_z=0$. 

We define the dimensionless couplings $g_i=\nu_0\tilde g_i$, where $\nu_0$ is the coefficient of the logarithmic divergence in the single-patch density of states.
At the VHS, the RG flow is dominated by the doubly logarithmic particle-particle bubble,
\begin{equation}
    \Pi_{\rm pp}^{n\bar n}(0) = \frac{\nu_0}{2}\log\frac{\Lambda}{\max(T,|\mu|)} \log\frac{\Lambda}{T}~.
\end{equation}
We therefore introduce the RG flow parameter
\begin{equation}
    y=\frac{\Pi_{\rm pp}^{n\bar n}(0)}{\nu_0}
    \simeq \frac{1}{2}\log^2\frac{\Lambda}{T}~.
\end{equation}

For sufficiently strong bare interactions, singly logarithmic fluctuations can also play an important role in the RG flow before the asymptotic low-temperature regime is reached.
We characterize the relative strengths of the particle-hole and particle-particle channels by
$d_i(y)=\nu_0^{-1}d\Pi_i/dy =d\Pi_i/d\Pi_{\rm pp}^{n\bar n}(0)$.
Specifically, we define 
\begin{equation}
\begin{aligned}
    d_1(y) =& \frac{1}{\nu_0} \frac{d\Pi_\ph^{nn}}{dy},\qquad
    &d_2(y) =& \frac{1}{\nu_0} \frac{d \Pi_{\ph}^{n\bar n}}{dy}, \qquad
    &d_3(y) =& \frac{1}{\nu_0} \frac{d \Pi_{\ph}^{n\bar m}}{dy}, \\
    \tilde{d}_3(y) =& \frac{1}{\nu_0} \frac{d \Pi_{\ph}^{nm}}{dy}, \qquad
    &d_5(y) =& \frac{1}{\nu_0} \frac{d\Pi_{\pp}^{nm}}{dy}, \qquad
    &\tilde{d}_5(y) =& \frac{1}{\nu_0} \frac{d \Pi_{\pp}^{n\bar m}}{dy}.
\end{aligned}
\end{equation}

The one-loop parquet RG equations are then
\begin{equation}
\begin{aligned}
    \frac{d{g}_2}{dy} &= -(g_2^2+2g_3^2) - 4d_1g_6g_6'
                  + d_2(g_2^2+2g_1^2),\\
    \frac{dg_3}{dy} &= -(2g_2g_3+g_3^2) + 2\tilde{d}_3g_3g_6
                  + 2d_3g_3g_6',\\
    \frac{dg_6}{dy} &= -d_1(2g_2g_6'+g_6^2+g_6'^2)
                  + \tilde{d}_3(g_6^2+g_3^2+g_1^2) - d_5g_6^2,\\
    \frac{d g'_6}{dy} &= -2d_1(g_2g_6+g_6g_6')
                   + d_3(g_6'^2+g_3^2)
                   - \tilde{d}_5(g_6'^2+g_1^2),\\
    \frac{dg_1}{dy} &= d_2(g_1^2+2g_1g_2) + 2\tilde{d}_3g_1g_6
                  - 2\tilde{d}_5g_1g_6'~.
\end{aligned}
\end{equation}

When the couplings diverge at a finite scale $y_c$, they approach a fixed ray of the form
\begin{equation}
    g_i(y)\simeq\frac{G_i}{y_c-y},
\end{equation}
where $G_i$ are the fixed-ray coefficients.
To identify the leading instability, we examine the susceptibility in each ordering channel $a$, whose singular contribution scales as
$\chi_a\sim(y_c-y)^{1+2\beta_a}$ for $\beta_a<-1/2$.
In particular, the exponents relevant to uniform superconductivity and spin-valley ferromagnetism are
\begin{equation}
\begin{aligned}
    \beta_{\rm SC}^{s/f}&=G_2+2G_3,\\
    \beta_{\rm SC}^{d/p}&=G_2-G_3,\\
    \beta_{\rm VP}&=d_1(y_c)(2G_6-G_2-2G'_6)~.
\end{aligned}
\end{equation}
The leading instability corresponds to the most negative exponent among the divergent susceptibilities.
All the other susceptibilities for $V_z\neq 0$ are listed in Table.~\ref{tab:orders_noG1}. 

\begin{table*}[t]
    \caption{\label{tab:orders_noG1}
    Candidate orders of the six-patch model with $g_1(0)=0$.
    The indices $n=1,2,3$ and $\bar n$ label the three patches in valleys $K$ and $K'$, respectively.
    We define $n_a=\psi^\dagger_a\psi_a$ and $\omega=e^{2\pi i/3}$, and take $m\neq n$ throughout.
    Each order couples through $H_\Delta=\Delta\mathcal{O}+\mathrm{H.c.}$
    The susceptibility exponents $\beta$ are evaluated along the fixed rays $g_i=G_i/(y_c-y)$ for $u=0.047$ and $u=0.21$, with $y_c=81.33$ and $5.21$, respectively.
    Susceptibilities diverge for $\beta<-1/2$.
    Bold numbers indicate the leading instability, while asterisks indicate subleading divergent susceptibilities.}
    \begin{ruledtabular}
    \begin{tabular}{lllcc}
        Order & Bilinear $\mathcal{O}$ & $\beta$
        & $u=0.047$ & $u=0.21$ \\
        \colrule

        SC ($s/f$)
        & $\sum_n\psi_{\bar n}\psi_n$
        & $G_2+2G_3$
        & $1.962$ & $0.711$ \\

        SC ($d/p$)
        & $\sum_n\omega^{\pm n}\psi_{\bar n}\psi_n$
        & $G_2-G_3$
        & $1.962$ & $0.711$ \\

        \colrule

        Charge
        & $\sum_n(n_n+n_{\bar n})$
        & $d_1(G_2+2G_6+2G_6')$
        & $0.299$ & $0.293$ \\

        VP (Ising FM)
        & $\sum_n(n_n-n_{\bar n})$
        & $-d_1(G_2-2G_6+2G_6')$
        & $\mathbf{-1.473}$ & $\mathbf{-1.336}$ \\

        Charge nematic
        & $\sum_n\omega^{\pm n}(n_n+n_{\bar n})$
        & $d_1(G_2-G_6-G_6')$
        & $0.081$ & $0.169$ \\

        Valley nematic
        & $\sum_n\omega^{\pm n}(n_n-n_{\bar n})$
        & $-d_1(G_2+G_6-G_6')$
        & $0.507$ & $0.353$ \\

        \colrule

        IVC 
        & $\psi^\dagger_{\bar n}\psi_n$
        & $-d_2G_2$
        & $-0.153$ & $-0.210$ \\

        Intravalley DW ($\mathcal{T}$-even)
        & $\psi^\dagger_m\psi_n+
            \psi^\dagger_{\bar n}\psi_{\bar m}$
        & $-\tilde d_3(G_6-G_3)$
        & $0.453$ & $0.381$ \\

        Intravalley DW ($\mathcal{T}$-odd)
        & $\psi^\dagger_m\psi_n-
            \psi^\dagger_{\bar n}\psi_{\bar m}$
        & $-\tilde d_3(G_6+G_3)$
        & $0.453$ & $0.381$ \\

        Transverse SDW ($\pm$)
        & $\psi^\dagger_{\bar m}\psi_n
            \pm\psi^\dagger_{\bar n}\psi_m$
        & $-d_3(G_6'\pm G_3)$
        & $-0.565^{*}$ & $-0.442$ \\

        \colrule

        Intravalley PDW
        & $\psi_m\psi_n$
        & $d_5G_6$
        & $-0.320$ & $-0.282$ \\

        Intervalley PDW
        & $\psi_{\bar m}\psi_n$
        & $\tilde d_5G_6'$
        & $0.399$ & $0.327$ \\

    \end{tabular}
    \end{ruledtabular}
\end{table*}

\subsection{Numerical results for Hubbard interaction. }

For the single-band Hubbard model considered in the main text, projecting the interaction onto the
six distinct VHS patches gives the bare couplings
\begin{equation}
    g_2=g_3=g'_6=u,\qquad g_6=0, \quad g_1 = \lambda u
\end{equation}
where $u=\nu_0 U$.
At finite $V_z$, the exchange process is forbidden by momentum conservation, giving $\lambda=0$.
At $V_z=0$, this process becomes allowed, and the limit $\lambda=1$ corresponds to an emergent SU(2) symmetry of the patch model when the corresponding bubbles are equal. 
In realistic systems, however, the exchange coupling can be suppressed by the band form factors, leading to $|\lambda|<1$. 
We take $\lambda=0.9$ as an approximation of the weakly broken $SU(2)$ symmetry at $V_z=0$. 

To avoid the divergence of $d_i(y)$ at $y=0$, we follow Ref.~\cite{hsu2021}, to approximate the $d$ factors phenomenologically by
\begin{equation}
    d_i(y)=\frac{\gamma_i}{\sqrt{\gamma_i^2+2y}}~,
\end{equation}
where $\gamma_i$ characterizes the nesting strength
in the corresponding channel.
Here, we use $\gamma$ estimated from realistic $\mathrm{tWSe}_2$ band structure at $V_z=0$ and $\theta = 3.5^\circ$, where 
$\gamma_1 = \gamma_2=1, \gamma_3=\tilde\gamma_3=1.55, \gamma_5=\tilde{\gamma_5}=1.09$, and $\nu_0=0.007\mathrm{meV}^{-1}$ . 

Some representative RG flows are shown in Fig.~\ref{fig:flows} for both the critical interaction strength $U^*=6.66$ meV ($u=0.047$) and a stronger interaction $U=30$ meV ($u=0.21$).
For finite $V_z$, we take $g_1(0)=0$. 
Despite their different divergence scales $y_c$, the flows at both interaction strengths approach similar fixed rays, characterized by $g_2,g_6'\to+\infty$, $g_6\to-\infty$, and $g_1,g_3\to0$.

Physically, the enhancement of the intervalley repulsion and the emergence of an attractive intravalley interaction favor spin-valley polarization.
This can also be read from the corresponding susceptibility exponents $\beta_{\mathrm{VP}} \propto 2G_6-G_2-2G_6' $, in which all three divergent couplings contribute constructively to the VP  instability.
By examining the susceptibility exponents of all symmetry-allowed ordering channels within the patch model as in Table~\ref{tab:orders_noG1}, we confirm that VP is indeed the dominant instability.

We note, however, that the critical interaction $U^*$ yields a rather large divergence scale of $y_c\simeq 80$, corresponding to an energy scale far below the experimentally accessible temperature range.
Although VP is the leading instability in the RG analysis, it remains unclear whether the experimentally observed regime is ferromagnetically 
ordered or simply paramagnetic.

At $V_z=0$, we also need to consider a finite initial value of $g_1$.
For weakly broken $SU(2)$ symmetry, exemplified by $g_1(0)=0.9u$, we find qualitatively similar RG flows toward the same strong-coupling regime. 
In contrast, in the fully $SU(2)$-symmetric limit with $g_1(0)=u$, no coupling divergence is observed within the range of RG flow considered, even at the larger interaction strength.
In realistic systems, however, the nontrivial Bloch-state form factors generically break the emergent spin-valley $SU(2)$ symmetry and reduce 
$g_1(0)$ below $u$.
Our results therefore suggest that VP remains the leading instability in realistic tWSe$_2$ even at zero displacement field, although its ordering scale may be extremely low.

\section{Region A: pairing at large displacement field}
\label{sec:regionA}

Beyond the offsets at which the SC2 dome has disappeared, the two-pocket model superconducts again, at fillings $\nu\ge0.6$ and offsets above 2.5--4.5\,meV, in the region marked A in Fig.~\ref{fig:offset_maps}(a).
This region is larger than the dome and has the higher $\Tc$, which rises with filling and reaches 0.4\,K at $\nu=0.9$, the largest filling of the map.
This section shows that it is not particular to the two-pocket model: the moir\'e band in a displacement field, with the saddle-point states removed, has a corresponding region with a pairing state of the same symmetry.
It then describes this state, shows that it forms next to an intervalley instability of the model, compares it with earlier calculations, and locates the region in the measured phase diagram.

\subsection{Moir\'e band in a displacement field}

In the continuum model the displacement field is the potential difference $V_z$ between the two layers (Sec.~\ref{sec:methods}).
The states at the two zone corners reside mostly on opposite layers, so that $V_z$ shifts the two pockets against each other, as the offset $\delta$ does in the two-pocket model.
We denote by $V_L(\nu)$ the potential at which the minority pocket empties, determined from the band at each $V_z$.
In the range of the calculation it is proportional to the filling to within 1\,\%, $V_L\simeq21\,{\rm meV}\times\nu$.
The two models are compared in the units $\delta_L$ and $V_L$.

\begin{figure}[t]
\includegraphics[width=\textwidth]{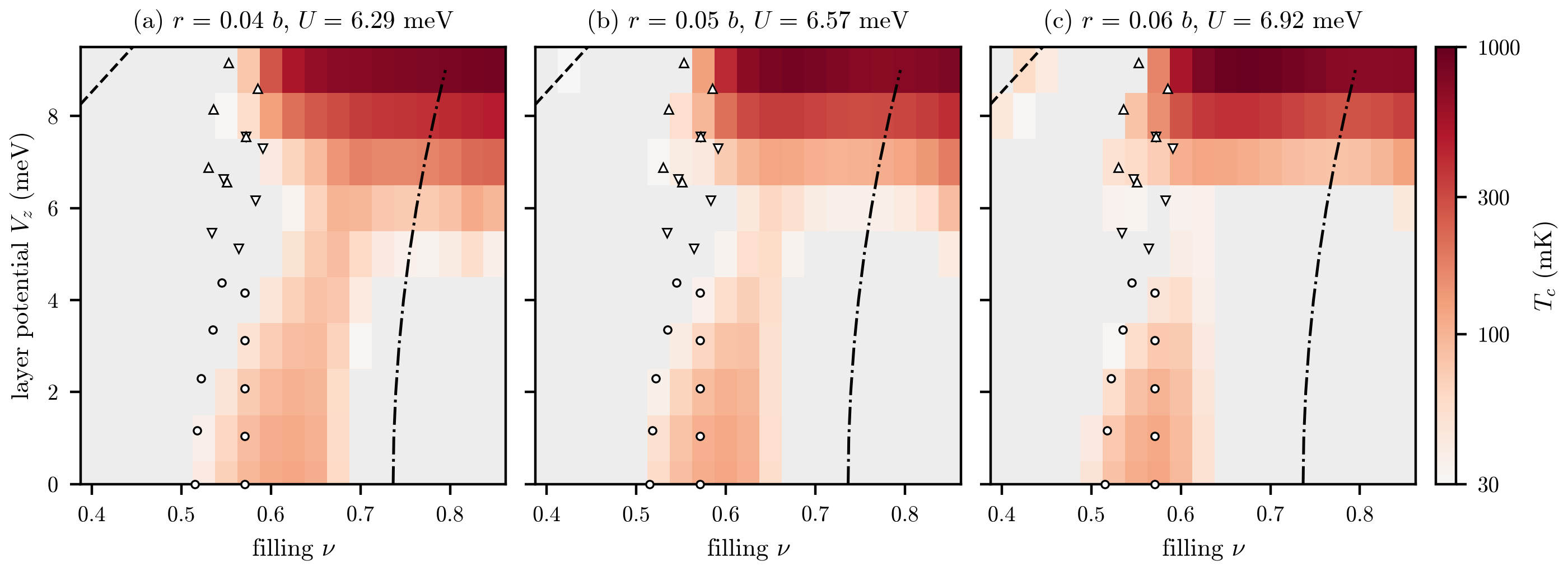}
\caption{Transition temperature of the moir\'e band at $3.5^\circ$ with the saddle-point states removed, against filling and the potential difference $V_z$ between the layers, for three patch radii $r$.
For each radius $U$ is chosen such that the largest $\Tc$ at $V_z=0$ is 120\,mK.
Color scale, lines and symbols as in Fig.~\ref{fig:moire_full_map}(c), the corresponding map of the full band.
The maps end at $V_z=9$\,meV; beyond it $U\chi$ approaches one.}
\label{fig:moire_vz_maps}
\end{figure}

We repeat the calculation of Sec.~\ref{sec:patch} for $V_z$ up to 12\,meV, with the saddle-point states removed as in Eq.~\eqref{eq:patch} and with the interaction that gives a largest $\Tc$ of 120\,mK at $V_z=0$.
Figure~\ref{fig:moire_vz_maps} shows the transition temperature for three patch radii.
The valley-singlet weight, $U\chi$ and $\lambda/S$ behave similarly to those of the two-pocket model [Fig.~\ref{fig:offset_maps}(b)--(d)] and are not shown; the main difference is that $U\chi$ does not saturate with $V_z$ (see below).

At small $V_z$ the transition temperature now has a separate dome, unlike that of the full band [Fig.~\ref{fig:moire_full_map}(c)].
On its low-filling side the SC2 dome is suppressed by $V_z$ as in the two-pocket model.
This low-filling edge hardly depends on the saddle-point states: it agrees with that of the full band to within the spacing of the fillings for all three radii.
At larger $V_z$ a second superconducting region appears at fillings $\nu\gtrsim0.6$, with a $\Tc$ that grows rapidly with $V_z$.
This is region A.

The region covers the filling of the vHS (dash-dotted in Fig.~\ref{fig:moire_vz_maps}) and has no peak there, because the saddle-point states are removed.
In the two-pocket model most of region A lies at fillings above this vHS, where the Fermi surface of the moir\'e band no longer consists of two pockets; its presence in the moir\'e band shows that the region does not rely on the two-pocket form of the Fermi surface.

Two features differ from the two-pocket model.
First, the dome and region A are connected.
Second, for $\nu\ge0.7$ region A has no upper boundary within the range of the calculation: $\Tc$ keeps growing with $V_z$.

These features are common to the three radii.
What depends on the radius is the high-filling side of the dome, as at zero field, and the field at which region A begins: it begins at a larger field for larger patches, and the smaller the patches, the broader its connection to the dome.

\subsection{Pairing state}

We characterize the leading state by its representation of the point group, which is the property that does not depend on the shape of the Fermi surface.
A pocket offset or a layer potential reduces the hexagonal point group of the band to $C_{3v}$: the threefold rotations about $\gamma$ and the mirrors through $\gamma$ and the zone corners remain, and the operations that exchange the two pockets, among them $\bk\to-\bk$, are lost.
This group has two one-dimensional representations and one two-dimensional representation, $E$.

In region A the leading state is a degenerate pair that belongs to $E$, in both models.
Since $\bk\to-\bk$ is not a symmetry, $E$ contains the even doublet of zero field as well as an odd doublet, and the state is a mixture of the two.
In region A the two parts are comparable: the valley-singlet weight is about one half in both models [Fig.~\ref{fig:offset_maps}(b) for the two-pocket model].
This weight refers to $\bk\to-\bk$, which exchanges the pockets: a gap that resides mainly on one pocket has a weight near one half whatever its form around that pocket.

\begin{figure}[t]
\centering
\includegraphics[width=0.66\textwidth]{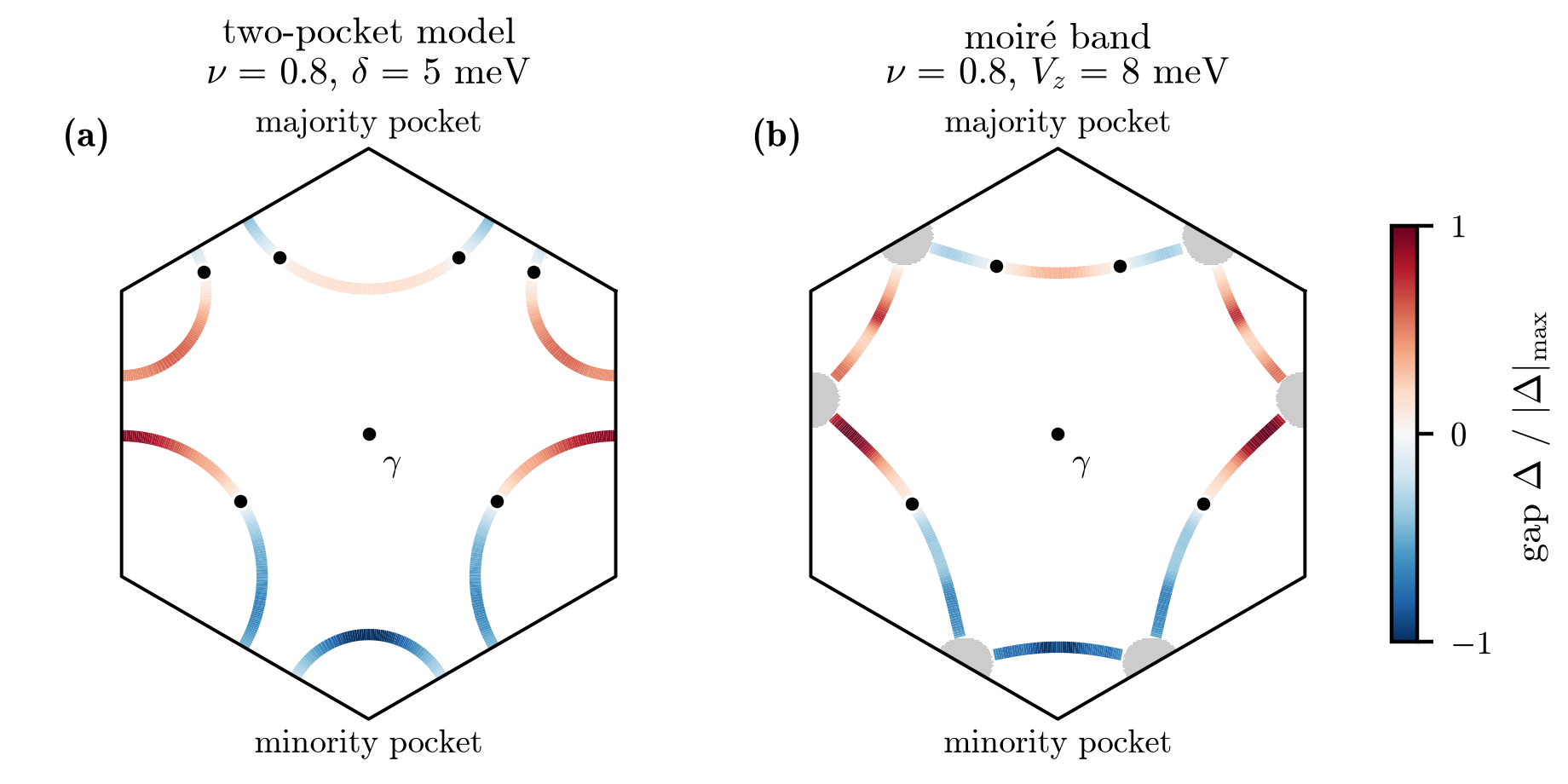}
\caption{Form of the gap in region A at $\nu=0.8$ and 120\,mK: (a) two-pocket model, with the interaction of Fig.~\ref{fig:offset_maps}; (b) moir\'e band with the saddle-point states removed, with the parameters of Fig.~\ref{fig:moire_vz_maps}(c) (gray: removed patches).
Color: the gap along the Fermi surface, for the member of the leading degenerate pair that is even under the mirror $k_x\to-k_x$.
Each pocket appears as three arcs, at the three equivalent zone corners.
Dots: nodes of the gap.
In both models the gap changes sign twice around the minority pocket and four times around the majority pocket; in (b) the two sign changes of the minority pocket fall within removed patches.}
\label{fig:regionA_gap}
\end{figure}

The two models also agree in the form of the gap (Fig.~\ref{fig:regionA_gap}).
Here and below, at fillings above the vHS of the moir\'e band a pocket means the part of the Fermi surface around the respective zone corner.
The gap has more weight on the minority pocket than on the majority pocket, in the moir\'e band throughout and in the two-pocket model at the lower fillings of the region.
Around the majority pocket it has a $d$-wave form, with four sign changes.
Around the minority pocket it has a $p$-wave form, with two sign changes, at the higher fillings of the region; towards the low-filling edge a $d$-wave form has equal or larger weight.
Both forms belong to $E$.

The SC2 state at nonzero field belongs to the same representation, but it remains predominantly a valley singlet, with a $d$-wave form on both pockets.
Region A and the SC2 dome are therefore not distinguished by symmetry.

As in the dome, weak coupling favors the chiral combination of this doublet below $\Tc$.
In the two-pocket model it winds twice around the majority pocket and once, in the opposite sense, around the minority pocket, so its Chern number is 1 instead of 4.
At the low-filling corner of the region, where the minority pocket keeps the $d$-wave form, it is still 4.

\subsection{Proximity to intervalley order}

In region A the model is close to an intervalley order: the largest $U\chi$ is $U\chi_\perp$, in the transverse (intervalley) channel.
In the two-pocket model it is 0.82--0.89, against 0.75 at the maximum of the SC2 dome [Fig.~\ref{fig:offset_maps}(c)].
In the moir\'e band it grows with $V_z$ without saturating and reaches one at 10--12\,meV, where the paramagnet becomes unstable.
The rise of $\Tc$ with $V_z$ follows from this approach: the eigenvalue scales with the Stoner factor, and the static vertex contains nothing that limits it.

\begin{figure}[t]
\includegraphics[width=\textwidth]{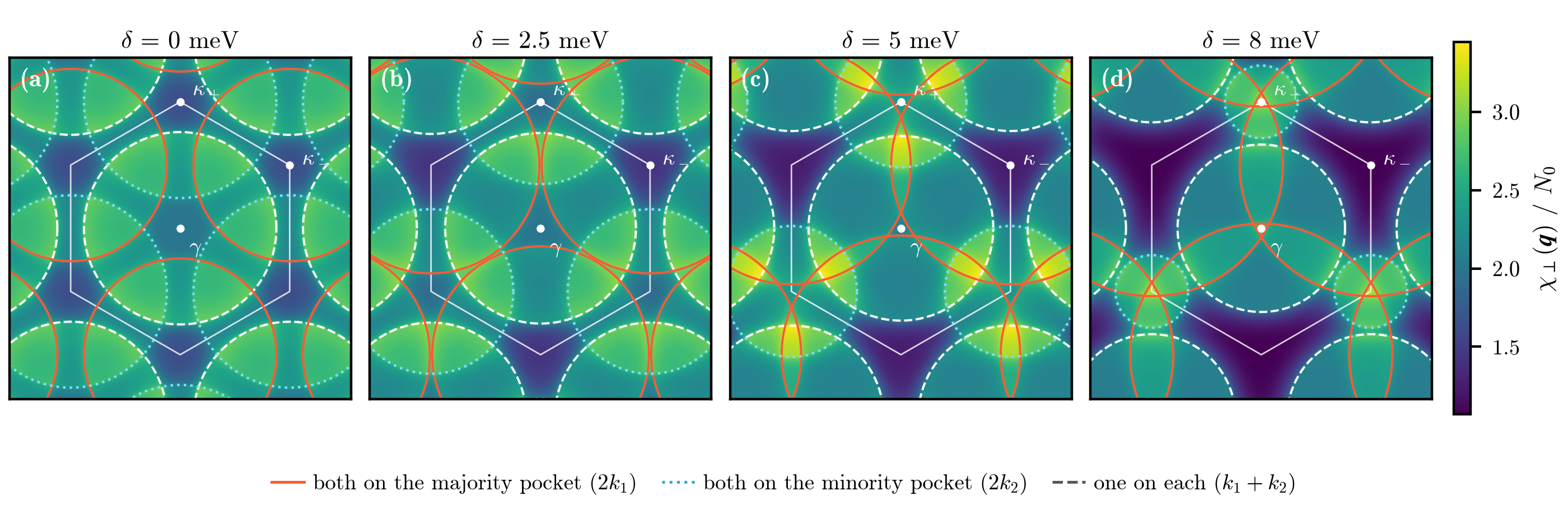}
\caption{Intervalley susceptibility $\chi_\perp(\bq)$ of the two-pocket model at $\nu=0.7$ and 120\,mK for four pocket offsets.
Circles: the discs in which the two momenta of $\chi_\perp$ in Eq.~\eqref{eq:chi} lie both on the majority pocket (radius $2k_1$, around $\kap_-$), both on the minority pocket (radius $2k_2$, around $\kap_+$), or one on each (radius $k_1+k_2$, around $\gamma$).
Here $k_1$ and $k_2$ are the Fermi radii of the majority and the minority pocket, and the majority pocket lies at $\kap_+$ as in Fig.~\ref{fig:regionA_gap}(a).
The largest $U\chi_\perp$ is 0.73, 0.77, 0.86 and 0.78 in (a)--(d).
(a) Zero offset.
(b) The discs of radius $2k_1$ are about to touch one another.
(c) They overlap, inside the disc around $\gamma$ and the disc of radius $2k_2$.
(d) The disc of radius $2k_2$ no longer reaches the disc around $\gamma$.}
\label{fig:regionA_chi}
\end{figure}

This proximity has a geometric origin of the same kind as the dome (Sec.~\ref{sec:window}), shown for the two-pocket model in Fig.~\ref{fig:regionA_chi}.
The susceptibility $\chi_\perp(\bq)$ of Eq.~\eqref{eq:chi} is large where $\bq$ is the sum of two momenta on the Fermi surface, which gives three kinds of discs.
If both momenta lie on the majority pocket, of Fermi radius $k_1$, the disc has radius $2k_1$ and is centered at the zone corner of the minority pocket; if both lie on the minority pocket, of radius $k_2$, it has radius $2k_2$ and is centered at the corner of the majority pocket; if one lies on each, it has radius $k_1+k_2$ and twice the height of the other two, and is centered at $\gamma$.
With the offset the discs of radius $2k_1$, whose centers are a distance $b$ apart, grow until they overlap one another, $4k_1>b$.
This enhances $\chi_\perp$ further where the other two discs already overlap, which they do as long as $k_1+3k_2>b/\sqrt3$.
All points of region A in Fig.~\ref{fig:offset_maps}(a) satisfy both conditions, and the largest $U\chi_\perp$ of Fig.~\ref{fig:offset_maps}(c) lies next to the point where both hold with equality.

To see how much of the eigenvalue is due to this proximity, we divide it by the Stoner factor $S$ of Eq.~\eqref{eq:stoner} [Fig.~\ref{fig:offset_maps}(d) for the two-pocket model].
In both models $\lambda/S$ is smaller in region A than at the maximum of the dome.
The Stoner factor thus more than accounts for the larger eigenvalue.

Close to the instability the static vertex we use is least reliable.
The neglect of the form factors of the Bloch states (Sec.~\ref{sec:limits}) also weighs most here, because a large $V_z$ places the two pockets on opposite layers, which reduces the matrix elements between them.
We therefore read region A as the part of the phase diagram in which the model is close to intervalley order, and not as a prediction of a transition temperature.

\subsection{Relation to earlier calculations and to the experiment}

A state of the same symmetry has been found in earlier calculations for the moir\'e band at finite displacement field.
Near the vHS at a twist angle of $5^\circ$, pairing by intervalley antiferromagnetic fluctuations, the transverse channel of our model, gives a degenerate pair in the representation $E$ of the threefold rotation group in which even and odd parity ($d$ and $p$ wave) are mixed~\cite{qin2025,fischer2025}; the same representation leads there for a screened Coulomb interaction~\cite{guerci2024}, and it competes with a one-dimensional representation in a model of fermions coupled to intervalley fluctuations~\cite{christos2025}.
The agreement is one of symmetry: these works are for a different twist angle and Fermi surface, the form of the gap is not compared, and in our calculation the state does not rely on the saddle-point states.

Region A does not overlap with a superconducting region of the $3.5^\circ$ and $3.65^\circ$ devices: in their phase diagrams [Fig.~1(e) of Ref.~\cite{xia2026esm}] its larger part, at $\nu\gtrsim0.75$ and finite field, belongs to the doped Mott insulator around $\nu=1$, and the part at $0.6\le\nu\le0.7$ to a metal in which no superconductivity is reported.
The superconductor of these devices near $\nu=1$ (SC1) lies at lower field than region A and mostly beyond the largest filling of our maps; in both models the lower edge of region A, measured against the line on which the minority pocket empties, falls with increasing filling [Figs.~\ref{fig:offset_maps}(a) and \ref{fig:moire_vz_maps}], so that region A approaches SC1 without reaching it within the maps.
The two patches of SC2 at finite field in the $3.4^\circ$ device lie between the SC2 dome and region A in the map of the two-pocket model [triangles in Fig.~\ref{fig:offset_maps}(a)] and straddle the low-filling edge of region A in the maps of the moir\'e band (Fig.~\ref{fig:moire_vz_maps}).

\section{Twisted trilayer \NoCaseChange{WSe$_2$}}
\label{sec:trilayer}

Alternating twisted trilayer \WSe\ at $3.87^\circ$ has a superconducting-like state near the filling of SC2: a drop of the resistance that does not reach zero, at $\nu\approx0.52$ and most prominent at displacement fields $D\approx\pm120$\,mV/nm~\cite{jeong2026}.
As noted in Ref.~\cite{jeong2026}, at this field the two pockets of the topmost band are degenerate and the band resembles that of the bilayer at zero field.
We therefore repeat the calculation of Sec.~\ref{sec:patch} for the trilayer band.

We use the continuum model and the parameters of Ref.~\cite{jeong2026}, in which the middle layer is twisted against the two aligned outer layers: $V=13.6$\,meV, $\psi=49.1^\circ$, $w=10$\,meV and an effective mass of $0.45\,m_e$, with the potentials $\pm V_z/2$ on the outer layers and $D=V_z/(0.26\,e\,{\rm nm})$.
The topmost band has one pocket on the middle layer and one mainly on the outer layers.
A displacement field shifts the two against each other, and they are degenerate at $D_{\rm eq}=122$\,mV/nm, where the vHS is at $\nu=0.72$.
The interaction, the vertex and the gap equation are those of the bilayer moir\'e band (Sec.~\ref{sec:methods}), with all form factors set to one.
The band is not symmetric under $\bk\to-\bk$ at any field, so that singlet and triplet gaps mix, and we show the largest eigenvalue $\lambda$ over all gaps, as in Fig.~\ref{fig:moire_full_map}.
We set $U=4.44$\,meV, for which the largest $\lambda$ at $D_{\rm eq}$ equals one at 120\,mK.

\begin{figure}[t]
\centering
\includegraphics[width=0.72\textwidth]{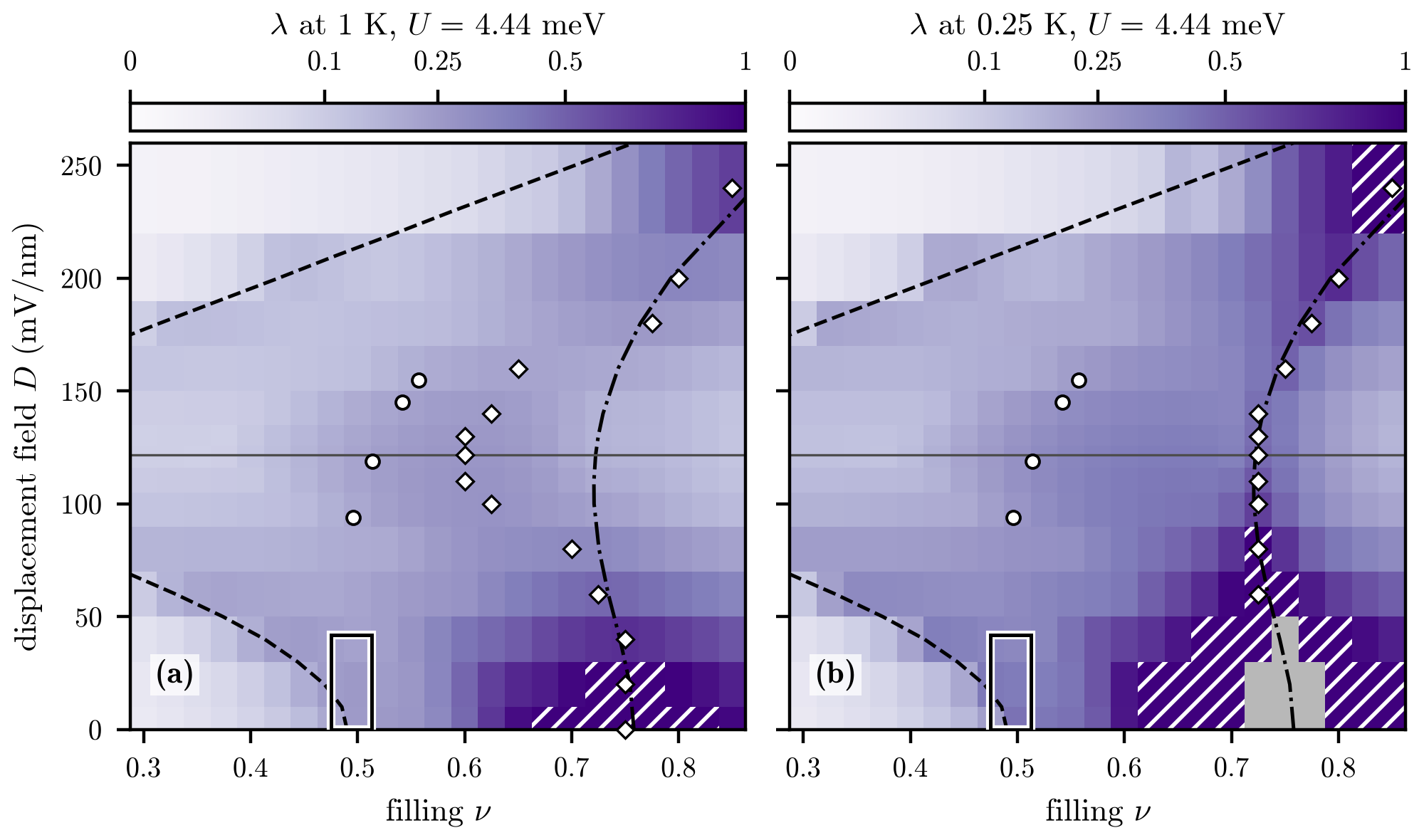}
\caption{Topmost band of alternating twisted trilayer \WSe\ at $3.87^\circ$, with no states removed, against filling and displacement field: largest eigenvalue $\lambda$ over all gaps at (a) 1\,K and (b) 0.25\,K for $U=4.44$\,meV, on a square-root color scale.
Diamonds: filling of the largest $\lambda$ at each field.
Hatched: $\lambda\ge1$; gray: the Stoner factor reaches one (no diamonds at these fields).
Horizontal line: the field $D_{\rm eq}$ at which the two pockets are degenerate.
Dash-dotted line: filling of the vHS; dashed lines: filling at which the second pocket starts to fill.
Circles: center of the SC2 streak of Ref.~\cite{jeong2026}, read from its Fig.~4(a).
Box: the insulator at $\nu=1/2$ in the same figure.}
\label{fig:trilayer_map}
\end{figure}

At $D_{\rm eq}$ the trilayer band behaves as the bilayer band at zero field (Fig.~\ref{fig:trilayer_map}).
At 1\,K the largest $\lambda$ is at $\nu=0.60$, away from the vHS, and at 0.25\,K the peak at the vHS has overtaken it.
With the saddle-point states removed and $U$ refitted as in Sec.~\ref{sec:patch}, $\Tc$ at $D_{\rm eq}$ is a dome with its maximum at $\nu=0.625$ for $r=0.04\,b$ and at $\nu=0.575$ for $r=0.06\,b$, the same fillings as in the bilayer.
As there, the maximum lies above the measured filling.
Above $D_{\rm eq}$ the dome weakens and moves to higher filling, as the measured state does.

Away from $D_{\rm eq}$ the calculation agrees less well with the experiment.
The measured state weakens on both sides of $\pm120$\,mV/nm and is absent near $D=0$, where Ref.~\cite{jeong2026} finds a fragile insulator at $\nu=1/2$ (box in Fig.~\ref{fig:trilayer_map}).
In the calculation the pairing grows towards zero field instead.
This is the counterpart of region A of the bilayer (Sec.~\ref{sec:regionA}): a field that shifts the two pockets against each other brings the model close to an intervalley instability.
In the bilayer that region is separated in field from the superconducting region around zero field; in the trilayer it adjoins the one around $D_{\rm eq}$, so the difference between the two systems is one of degree.

\smpart{Part II: Definitions, methods and checks}

\section{Model, susceptibilities and pairing vertex}
\label{sec:model}

This section collects the definitions behind Eqs.~\eqref{eq:band}--\eqref{eq:gap} of the main text: the band, the two susceptibilities and the diagrams of the vertex.

\subsection{Band}

The reciprocal vectors $\bm b_1,\bm b_2$ of the moir\'e lattice have length $b$ and enclose $60^\circ$ (Fig.~\ref{fig:zone}).
The zone center is $\gamma$ and the zone corners are $\kap_-=(\bm b_1+\bm b_2)/3$ and $\kap_+=2\kap_-$.
Since $3\kap_-=\bm b_1+\bm b_2$ is a reciprocal vector, $\kap_+$ is equivalent to $-\kap_-$, so that $\bk\to-\bk$ exchanges the two corners and with them the two pockets.
The corners and the reciprocal lattice points together form a triangular lattice of spacing $a=b/\sqrt3$.
This lattice returns in Sec.~\ref{sec:window}, as the lattice of the disc centers of the susceptibility.

\begin{figure}[t]
\centering
\begin{tikzpicture}[x=3.1cm,y=3.1cm,font=\small,>={Stealth[length=5pt]}]
\definecolor{kminus}{RGB}{33,102,172}
\definecolor{kplus}{RGB}{178,24,43}
\foreach \x/\y in {0.5/0.2887,-0.5/0.2887,0/-0.5774} \draw[kminus,thick,fill=kminus!22] (\x,\y) circle[radius=0.195];
\foreach \x/\y in {0/0.5774,-0.5/-0.2887,0.5/-0.2887} \draw[kplus,thick,fill=kplus!22] (\x,\y) circle[radius=0.195];
\draw[thick] (30:0.5774) -- (90:0.5774) -- (150:0.5774) -- (210:0.5774) -- (270:0.5774) -- (330:0.5774) -- cycle;
\foreach \t in {0,60,...,300} \fill (\t:0.5) +(-1.5pt,-1.5pt) rectangle +(1.5pt,1.5pt);
\node at (-0.33,0.57) {$m$};
\draw[->,thick] (0,0) -- (1,0) node[right] {$\bm b_1$};
\draw[->,thick] (0,0) -- (0.5,0.866) node[above] {$\bm b_2$};
\fill (0,0) circle[radius=1.6pt] node[below left] {$\gamma$};
\foreach \x/\y in {0.5/0.2887,-0.5/0.2887,0/-0.5774} \fill[kminus] (\x,\y) circle[radius=1.6pt];
\foreach \x/\y in {0/0.5774,-0.5/-0.2887,0.5/-0.2887} \fill[kplus] (\x,\y) circle[radius=1.6pt];
\node[kminus] at (0.80,0.21) {$\kap_-$};
\node[kplus] at (0,0.87) {$\kap_+$};
\draw[<->] (-0.80,-0.2887) -- (-0.80,0.2887) node[midway,left] {$a=b/\sqrt3$};
\draw (0,-0.5774) -- ++(-40:0.195);
\node at (0.27,-0.76) {$\kF$};
\end{tikzpicture}
\caption{Brillouin zone and notation.
The reciprocal vectors $\bm b_1$ and $\bm b_2$ have length $b$ and enclose $60^\circ$; the hexagon is the first Brillouin zone, with center $\gamma$.
The zone corners are of two kinds, equivalent to $\kap_-=(\bm b_1+\bm b_2)/3$ (blue) and to $\kap_+=2\kap_-$ (red); corners of the same color differ by reciprocal vectors.
Zone centers and corners together form a triangular lattice of spacing $a$.
Squares: the midpoints $m$ of the zone edges.
Circles: Fermi surfaces of the two pockets of a valley, of radius $\kF$, drawn for $\nu=0.55$ and $\delta=0$.}
\label{fig:zone}
\end{figure}

Hole energies are given by Eq.~\eqref{eq:band} of the main text, and $\xi_{\bk}=\varepsilon_K(\bk)-\mu$ is the energy measured from the chemical potential.
The filling $\nu$ counts holes of both valleys per moir\'e cell.
The energy scale of the band is $E_0=\hbar^2b^2/2m^\ast=96.7$\,meV, and the density of states of one pocket is $N_0=2\pi/(\sqrt3E_0)=0.0375$\,meV$^{-1}$ per cell.

The second valley follows from time reversal, $\varepsilon_{K'}(\bk)=\varepsilon_K(-\bk)$.
Since $\bk\to-\bk$ exchanges the two corners, its pockets are interchanged: the pocket of valley $K'$ at $\kap_+$ is the copy of the pocket of valley $K$ at $\kap_-$.
For $\delta\neq0$ the two pockets of valley $K$ hold $\nu/4\pm N_0\delta/2$ holes (as long as both are occupied, $\delta<\nu/2N_0$), so that $\varepsilon_K(\bk)\neq\varepsilon_K(-\bk)$, while time reversal is preserved.

In units of $E_0$ and $b$ the model has four dimensionless parameters: $\nu$, $UN_0$, $T/E_0$ and $\delta/E_0$.

\subsection{Susceptibilities}

The vertex is built from two static susceptibilities.
With the Fermi function $f$,
\begin{equation}
\chi_\parallel(\bq)=-\frac1N\sum_{\bk}\frac{f(\xi_{\bk})-f(\xi_{\bk+\bq})}{\xi_{\bk}-\xi_{\bk+\bq}},\qquad
\chi_\perp(\bq)=-\frac1N\sum_{\bk}\frac{f(\xi_{\bk})-f(\xi_{\bq-\bk})}{\xi_{\bk}-\xi_{\bq-\bk}} .
\label{eq:chi}
\end{equation}
The sums run over the band of one valley, with no factor for the two valleys, and $N$ is the number of moir\'e cells.
The sign is chosen such that both susceptibilities are positive.
With this normalization the product $U\chi$ is dimensionless, and at low temperature $\chi_\parallel(\bq\to0)$ is the density of states of one valley per cell, $2N_0$ for the two pockets.

$\chi_\parallel$ is the density response of one valley; it is even in $\bq$ and the same for both valleys.
$\chi_\perp$ is the response to an operator that transfers a hole from valley $K'$ to valley $K$ with momentum transfer $\bq$.
(In its definition the state $\bq-\bk$ of valley $K$ stands for the state $\bk-\bq$ of valley $K'$.)
For $\delta=0$ the two pockets are degenerate, so that $\xi_{-\bk}=\xi_{\bk}$ and the two susceptibilities are equal: the model then has the full SU(2) symmetry of the Hubbard model, with the valley as spin.

\subsection{Vertex}

The contact interaction $U n_{\bm RK}n_{\bm RK'}$ has no exchange counterpart between equal valleys.
The vertex of Eq.~\eqref{eq:vertex} is the sum of two families of diagrams, drawn in Fig.~\ref{fig:diagrams} of the main text.
The first family consists of the chains of bubbles that connect a hole of valley $K$ to one of valley $K'$.
These chains contain an even number of bubbles and sum to $U/(1-U^2\chi_\parallel^2)$ at the momentum transfer $\bk-\bk'$.
The second family consists of the ladders in the crossed (exchange) channel, built from one line of each valley, which sum to $U/(1-U\chi_\perp)$ at $\bk+\bk'$.
The bare $U$ is the first term of both series and is subtracted once.

These are the diagrams of Berk and Schrieffer~\cite{berk1966}.

At $\delta=0$ the two susceptibilities are equal, $\chi_\parallel=\chi_\perp\equiv\chi$, and even and odd gaps decouple.
Under the sum of Eq.~\eqref{eq:gap} one substitutes $\bk'\to-\bk'$ in the term of the vertex that depends on $\bk+\bk'$, which gives a factor $+1$ for an even gap (valley singlet) and $-1$ for an odd one (valley triplet); for an odd gap a constant interaction sums to zero and is dropped.
The two kinds of gap then feel the interactions
\begin{equation}
V_{\rm s}(\bq)=U+\frac{U^2\chi\,(1+2U\chi)}{1-U^2\chi^2},\qquad
V_{\rm t}(\bq)=-\frac{U^2\chi}{1-U^2\chi^2},
\label{eq:VsVt}
\end{equation}
with $\bq=\bk-\bk'$ and $\chi=\chi(\bq)$.
The singlet interaction is repulsive and increases monotonically with $\chi$ for $0\le U\chi<1$; the triplet interaction is attractive.
With the spin and charge susceptibilities $\chi_{s,c}=\chi/(1\mp U\chi)$ they read $V_{\rm s}=U+\tfrac32U^2\chi_s-\tfrac12U^2\chi_c$ and $V_{\rm t}=-\tfrac12U^2\chi_s-\tfrac12U^2\chi_c$~\cite{scalapino1986}.

\begin{figure}[b]
\centering
\begin{tikzpicture}[scale=0.75,font=\small,
  f/.style={thick,postaction={decorate},decoration={markings,mark=at position 0.58 with {\arrow{Stealth[length=4.5pt]}}}},
  fa/.style={thick,postaction={decorate},decoration={markings,mark=at position #1 with {\arrow{Stealth[length=4.5pt]}}}},
  u/.style={thick,dashed},
  vtx/.style={circle,fill=black,inner sep=1.1pt}]
\begin{scope}
\node[anchor=east] at (-2.3,0) {$V_{KK}(\bk,\bk')\;=$};
\draw[f] (0,1.2) -- (1,1.2); \draw[f] (1,1.2) -- (2,1.2);
\draw[f] (0,-1.2) -- (1,-1.2); \draw[f] (1,-1.2) -- (2,-1.2);
\draw[u] (1,1.2) -- (1,0.425);
\draw[f] (1,0.425) .. controls (1.45,0.225) and (1.45,-0.225) .. (1,-0.425);
\draw[f] (1,-0.425) .. controls (0.55,-0.225) and (0.55,0.225) .. (1,0.425);
\draw[u] (1,-0.425) -- (1,-1.2);
\foreach \y in {1.2,0.425,-0.425,-1.2} \node[vtx] at (1,\y) {};
\node[right] at (1.4,0) {$K'$};
\node[left] at (0,1.2) {$K,\bk'$}; \node[right] at (2,1.2) {$K,\bk$};
\node[left] at (0,-1.2) {$K,-\bk'$}; \node[right] at (2,-1.2) {$K,-\bk$};
\node at (4.75,0) {$+\;\cdots$};
\draw[decorate,decoration={brace,amplitude=5pt}] (5.7,1.4) -- (5.7,-1.4);
\node[anchor=west] at (6.1,0) {$-\dfrac{U^2\chi_\parallel(\bk-\bk')}{1-U^2\chi_\parallel^2(\bk-\bk')}$};
\end{scope}
\end{tikzpicture}
\caption{Diagrams of the vertex for two holes of the same valley, drawn as in Fig.~\ref{fig:diagrams} of the main text (solid lines: holes; dashed lines: the contact interaction $U$).
$U$ connects only lines of opposite valleys and therefore contributes neither a bare term nor ladders, so that only the chains with an odd number of bubbles remain (the diagrams with the two outgoing lines exchanged are accounted for by the antisymmetry of the gap).}
\label{fig:same_valley_vertex}
\end{figure}
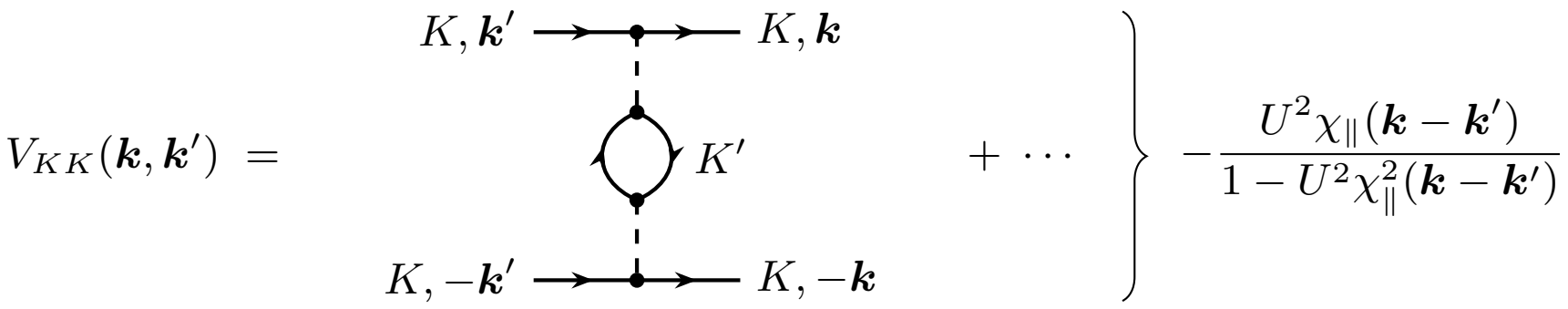

Two holes of the same valley interact only through the bubble chains with an odd number of bubbles (Fig.~\ref{fig:same_valley_vertex}), which sum to $V_{KK}=-U^2\chi_\parallel/(1-U^2\chi_\parallel^2)$.
At $\delta=0$ this pair is degenerate with the valley triplet of Eq.~\eqref{eq:VsVt}.
(With the valley as spin, the intervalley pair of Eq.~\eqref{eq:VsVt} is the $S_z=0$ component of the triplet, and the pairs within valley $K$ and within valley $K'$ are its components $S_z=\pm1$.)
For $\delta\neq0$ the eigenvalue of the same-valley pair is always the smaller one.

The vertex exists for $U\chi_{\max}<1$, where $\chi_{\max}$ is the largest of $\chi_\parallel$ and $\chi_\perp$ over the zone.
At $U\chi_{\max}=1$ the paramagnet has a Stoner instability.

Close to this instability the vertex is large for every pairing state.
Several sections of Part~I separate this enhancement from the rest of the eigenvalue, and for this we define the Stoner factor
\begin{equation}
S(x)=\frac{1+2x}{1-x^2},\qquad x=U\chi_{\max}.
\label{eq:stoner}
\end{equation}
It is the ratio of the part of the singlet interaction that depends on $\chi$, $V_{\rm s}-U$ in Eq.~\eqref{eq:VsVt}, to its leading order $U^2\chi$.
It equals one for a weak interaction and diverges at the Stoner instability.

\section{Numerical methods}
\label{sec:methods}

All results are obtained with the gap equation solved on a grid of $240\times240$ momenta.

\subsection{Two-pocket model at zero offset}

$\chi(\bq)$ is computed by direct summation over a $1440\times1440$ grid of the zone and stored on the $240\times240$ grid on which the gap equation is solved.
The pair propagator $P_{\bk}$ is sharply peaked at the Fermi surface, and at low temperature the width of the peak in momentum is smaller than the spacing of the grid.
In the gap equation we therefore replace $P_{\bk}$ at each grid point by its average over the cell of the grid around that point, as in the two-step discretization of Ref.~\cite{qin2025},
\begin{equation}
P_{\bk}\to\frac{1}{A_{\rm c}}\int_{\mathcal{C}(\bk)}d^2p\,\frac{\tanh(\xi_{\bm{p}}/2T)}{2\xi_{\bm{p}}},
\label{eq:Pcell}
\end{equation}
where $\mathcal{C}(\bk)$ is the cell centered on $\bk$ and $A_{\rm c}$ is its area.
The integral is computed from the analytic dispersion, by subdividing the cell until the peak is resolved.

The kernel of Eq.~\eqref{eq:gap} is a convolution in $\bk-\bk'$ and $\bk+\bk'$.
The symmetrized operator $-\sqrt{P}\,V\sqrt{P}/N$ is therefore applied with fast Fourier transforms, and its leading eigenvalues are found by the Lanczos method in each parity sector.
The method reproduces dense diagonalization on $30\times30$ and $60\times60$ grids to machine precision.
At $\nu=0.55$, $U=6$\,meV and 120\,mK the eigenvalue on a $60\times60$ grid differs from the $240\times240$ value by 0.2\,\%, and a $480\times480$ grid changes it by 0.1\,\%.
The difference between the $60\times60$ and $240\times240$ grids depends on the filling: it is 1.6\,\% at $\nu=0.575$ and 0.5\,\% at $\nu=0.60$.

Several statements of Sec.~\ref{sec:window} refer to the gap equation restricted to the Fermi circles of the pockets, which controls the growth of the eigenvalue on cooling.
Near the maximum of the dome it accounts for 0.82--0.86 of the full eigenvalue at 120\,mK.
At second order in $U$ we solve it for pockets with unbounded parabolic dispersion.
Then $\chi$ is a sum of Lindhard functions, $N_0[1-\mathrm{Re}\sqrt{1-(2\kF/q)^2}]$ with $q$ the distance from each center; the terms of the centers at $\gamma$ count twice, because both pockets contribute to them.
The sum over the centers is defined up to a constant independent of $\bq$, which does not affect a gap that averages to zero on the pocket.
Apart from the prefactor $U^2N_0$ the restricted equation then contains no parameter but $\nu$.

\subsection{Transition temperature}

To find $\Tc$ we evaluate $\chi$, $\mu$ and $P_{\bk}$ at the same temperature $T$ and solve the condition $\lambda(\Tc)=1$ by Brent's method in $\ln T$.
This is a standard root-finding method: it starts from two temperatures at which $\lambda-1$ has opposite signs and narrows the interval between them by interpolation, with bisection as a fallback, so that it always converges.
We stop when $\ln\Tc$ is determined to $10^{-3}$.
In the curves of $\Tc$ against filling, for the two-pocket model and for the moir\'e band, the fillings are 0.025 apart.

The interaction strength $U^\ast=6.659$\,meV is defined by the condition that the largest singlet eigenvalue over all fillings equals one at 120\,mK.

\subsection{Pocket offset}

For $\delta\neq0$ the gap has no parity, and we solve the gap equation for all intervalley gaps on the same $240\times240$ grid and with the same method, with $\chi_\parallel$ and $\chi_\perp$ from the $1440\times1440$ grid.
The interaction strength is the $U^\ast$ defined above.

We characterize the leading state by its valley-singlet weight
\begin{equation}
w_{\rm s}=\frac{1}{4N}\sum_{\bk}\Bigl(\sqrt{P_{\bk}}\,\Delta_{\bk}+\sqrt{P_{-\bk}}\,\Delta_{-\bk}\Bigr)^2,
\label{eq:ws}
\end{equation}
with the gap normalized to $N^{-1}\sum_{\bk}P_{\bk}\Delta_{\bk}^2=1$.
It is one for a gap that is even in $\bk$ (valley singlet), zero for an odd gap (valley triplet), and between the two when the offset mixes them.

\subsection{Moir\'e band}

We use the continuum model of Ref.~\cite{wu2019} with the parameters of Ref.~\cite{devakul2021} at $\theta=3.5^\circ$: $V=9$\,meV, $\psi=128^\circ$, $w=18$\,meV, an effective mass of $0.43\,m_e$ and a lattice constant of 3.317\,\AA.
A displacement field enters as a potential difference $V_z$ between the two layers, $\pm V_z/2$ on the layers; $V_z=0$ unless stated otherwise.
We keep the topmost valence band of each valley and set all Bloch-state form factors to one, so that the only difference from the two-pocket model is the dispersion.
What this leaves out is discussed in Sec.~\ref{sec:limits}.

The results of Figs.~\ref{fig:moire_lambda} and \ref{fig:moire_radii} and of Secs.~\ref{sec:patch} and~\ref{sec:regionA} are obtained on a $240\times240$ gap grid with the solver described above, with $\chi$ and the cell-averaged $P_{\bk}$ from a $1440\times1440$ grid.
For this band the average of Eq.~\eqref{eq:Pcell} is a sum over the points of the $1440\times1440$ grid in the cell, each divided into $2\times2$ sub-points with linearly interpolated energies; with $8\times8$ sub-points the eigenvalues change by at most 0.01\,\% at 30\,mK, the lowest temperature of these calculations, and by less at higher temperatures.

\section{Experimental data}
\label{sec:data}

This section describes how the data of Ref.~\cite{xia2026esm} were read and placed on the axes of the model.

We digitized the phase diagrams of Fig.~1e of Ref.~\cite{xia2026esm} for each twist angle: the outline of SC2, and the dashed boundary $E_b(\nu)$ between the layer-hybridized and layer-polarized regions.
In the model the corresponding boundary is $\delta_L(\nu)=\nu/2N_0$, the offset at which the minority pocket empties.
A point $(\nu,E)$ of the experiment is placed at $\delta=\delta_L(\nu)\,|E|/E_b(\nu)$.
The outline of SC2 is folded about its midpoint in field and the two sides are averaged.
The field is thus measured in units of the boundary field, and no conversion between displacement field and layer potential is used.
We estimate the accuracy of the digitized outlines as 0.005 in $\nu$ and 1\,mV/nm.

The mapping assumes that the pocket offset is proportional to the field and that the measured boundary is where one pocket empties.
The assumption is imperfect.
The measured $E_b(\nu)$ extrapolates to zero near $\nu\approx0.3$, whereas $\delta_L$ vanishes at $\nu=0$, so the implied conversion factor varies by about 20\,\% across the dome.

\section{Removal of the saddle-point states: definition and checks}
\label{sec:patchmethod}

\subsection{Definition of the removal}

We define the removal for a general potential difference $V_z$ between the layers.
The results of Sec.~\ref{sec:patch} with the states removed are for $V_z=0$; those for $V_z\neq0$ are in Sec.~\ref{sec:regionA}.

The band of valley $K$ has three saddle points, related by the threefold rotation.
At $V_z=0$ they are the midpoints $m$ of the zone edges, and the Fermi level reaches them at $\nu=0.736$.
At $V_z\neq0$ they move away from $m$ along the zone edges, by $0.07\,b$ at $V_z=8$\,meV, and we locate them numerically for each $V_z$.
Let $\Theta_{\bk}=0$ for the states of valley $K$ within a distance $r$ of one of its saddle points and $\Theta_{\bk}=1$ otherwise.
By time reversal, the state $-\bk$ of valley $K'$ is removed together with the state $\bk$ of valley $K$.
The removal described in the main text is the replacement
\begin{equation}
\begin{aligned}
P_{\bk}&\to\Theta_{\bk}P_{\bk},\\
\chi_\parallel(\bq)&\to\frac1N\sum_{\bk}\Theta_{\bk}\Theta_{\bk+\bq}\,\ell_{\bk,\bk+\bq},\\
\chi_\perp(\bq)&\to\frac1N\sum_{\bk}\Theta_{\bk}\Theta_{\bq-\bk}\,\ell_{\bk,\bq-\bk},
\end{aligned}
\label{eq:patch}
\end{equation}
in the gap equation~\eqref{eq:gap} and in the vertex~\eqref{eq:vertex}.
Here $\ell_{\bk,\bk'}=-[f(\xi_{\bk})-f(\xi_{\bk'})]/(\xi_{\bk}-\xi_{\bk'})$ is the summand of the two susceptibilities of Eq.~\eqref{eq:chi}.

The first replacement removes the states as members of a pair; the two members, $\bk$ in valley $K$ and $-\bk$ in valley $K'$, are removed together.
The other two remove them as intermediate states: a particle-hole term is dropped if either of its two states lies in a patch.
We denote by $\lambda_0$ the largest eigenvalue of the gap equation after these replacements.
The chemical potential is that of the full band at the given filling.

The patch consists of three discs, which cover the fraction $2\sqrt3\,\pi r^2/b^2$ of the zone, 1.7\,\% for $r=0.04\,b$.
At $V_z=0$ the energies in it lie within about $\pm0.25$\,meV of the saddle-point energy.

At $V_z=0$ the band is even in $\bk$, and the two susceptibilities and their replacements coincide; we then write $\chi$ for both.
The patch is then invariant under the point group and under $\bk\to-\bk$, so that even and odd gaps still decouple and $\lambda_0$ is the leading even (valley-singlet) eigenvalue.
At $V_z\neq0$ neither the band nor the patch is even in $\bk$, and $\lambda_0$ is the largest eigenvalue over all intervalley gaps, as for the two-pocket model with an offset (Sec.~\ref{sec:methods}).

Numerically, $\Theta_{\bk}$ is applied on the $1440\times1440$ grid, before the average of $P_{\bk}$ over the cells of the gap grid and inside the sums for the susceptibilities.
The boundary of the patch is thereby resolved well below the spacing of the gap grid.

\subsection{Gap grid}

The results of Sec.~\ref{sec:patch} are obtained on a $240\times240$ gap grid.
With the saddle-point states removed, coarser grids give nearly the same result: for $r=0.04\,b$ and $U=5$\,meV, $\lambda_0$ on a $60\times60$ grid differs by less than 0.01 at all fillings at 1\,K, 120\,mK and 30\,mK, and the transition temperatures of Fig.~\ref{fig:moire_radii}(b) hardly change.
The eigenvalue of the full band next to the vHS converges more slowly: the singular contribution of the saddle points is hard to resolve, and it is absent from $\lambda_0$.

\section{Gap equation with disorder}
\label{sec:disordermethod}

This section gives the formalism behind the results of Sec.~\ref{sec:disorder}.

\subsection{Scattering rate}

Impurities give the holes a finite lifetime $\tau$.
After the average over the impurity positions the Green's function is
\begin{equation}
G(\bk,i\omega_n)=\frac{1}{i\omega_n+i\eta\,\mathrm{sgn}\,\omega_n-\xi_{\bk}},\qquad\eta=\frac{\hbar}{2\tau},
\label{eq:Geta}
\end{equation}
with the Matsubara frequencies $\omega_n$.
For impurities of areal density $n_{\rm i}$ that each scatter weakly, with a potential of strength $u$ (its integral over space) and of short range, the rate is given by the golden rule,
\begin{equation}
\eta(\nu)=\pi\,n_{\rm i}u^2\,N_\eta(\nu),
\label{eq:eta}
\end{equation}
where $N_\eta$ is the density of states at the Fermi level per area and valley.

The density of states in Eq.~\eqref{eq:eta} is that of the disordered band, in which every level is broadened into a Lorentzian of half width $\eta$,
\begin{equation}
N_\eta(\nu)=\int\!\frac{d^2k}{(2\pi)^2}\,\frac{\eta/\pi}{\xi_{\bk}^2+\eta^2}.
\label{eq:doseta}
\end{equation}
Without the broadening it would diverge at the vHS.
We solve Eqs.~\eqref{eq:eta} and \eqref{eq:doseta} together at each filling, with the chemical potential of the broadened band.

One number, $n_{\rm i}u^2$, then fixes the curve $\eta(\nu)$.
We specify it by the rate at the filling of SC2, $\eta_0=\eta(\nu=0.55)$, and use $\eta_0=0.03$, 0.06 and 0.1\,meV.
The rate has its maximum at the vHS, where it is about one and a half times $\eta_0$ [Fig.~\ref{fig:disorder}(a)].

\subsection{Gap equation with disorder}

At a given filling we use the Green's function of Eq.~\eqref{eq:Geta} for every line of the gap equation~\eqref{eq:gap} and of the vertex~\eqref{eq:vertex}.
The frequency sums can still be carried out, and the result is that the Fermi function is replaced by a broadened one,
\begin{equation}
f_\eta(\xi)=\frac12-\frac1\pi\,\mathrm{Im}\,\psi\!\left(\frac12+\frac{\eta+i\xi}{2\pi T}\right),
\end{equation}
where $\psi$ is the digamma function: the susceptibility is Eq.~\eqref{eq:chi} with $f\to f_\eta$, and the pair propagator becomes $P_{\bk}=[1-2f_\eta(\xi_{\bk})]/2\xi_{\bk}$.
Everything else is as for the clean band, including the grids.

The rate acts differently in the two places.

\emph{Susceptibility.}
The Fermi step is smeared over a width $\eta$.
This lowers $\chi$ where it relies on a sharp feature of the band, which is above all the peak of the density of states at the vHS, and with it the vertex.

\emph{Pair propagator.}
The logarithm that drives the pairing instability stops growing once the temperature falls below about $\eta$.
This is pair breaking, and it acts at every filling.

\emph{Why the pairs are broken.}
Nonmagnetic impurities do not break the pairs of a uniform gap~\cite{anderson1959}.
The protection comes from the diagrams in which both members of a pair scatter from the same impurity, and for point-like impurities these diagrams are proportional to the average of the gap over the pair states.
For the leading valley-singlet gap this average vanishes by symmetry.
The dressed lines of Eq.~\eqref{eq:Geta} are then the complete result for the pair propagator, and the gap is suppressed in the same way as a uniform gap by magnetic impurities~\cite{ag1960,balatsky2006}: for a constant density of states and a fixed vertex, $\Tc$ vanishes when $\eta$ reaches $0.88\,k_B\Tc$ of the clean system.

\emph{Vertex.}
The corresponding diagrams of the particle-hole bubble do not vanish.
In a check at 120\,mK for two of the rates they lower the largest $\chi$ by about 1\,\% or less, least next to the vHS, and we neglect them (Sec.~\ref{sec:disorderlimits}).

\end{document}